\documentclass[11pt,a4paper]{article}
\usepackage[margin=26mm,top=27mm,bottom=28mm,headheight=15pt]{geometry}
\usepackage{lmodern}
\usepackage{amsmath,amssymb,amsthm,mathtools}
\usepackage{graphicx,xcolor,booktabs,float,fancyhdr,microtype}
\usepackage[labelsep=period,hypcap=false]{caption}
\usepackage{thm-restate}
\usepackage{needspace}
\usepackage{tikz}
\usepackage{hyperref}
\usepackage{orcidlink}
\usepackage[nameinlink,noabbrev]{cleveref}

\definecolor{linkblue}{RGB}{19,67,111}
\hypersetup{colorlinks=true,allcolors=linkblue,bookmarksnumbered=true,
  pdfauthor={Benedikt Kolbe and Sukanya Pandey},
  pdftitle={Testing Hyperbolic Metrics Optimally},
  pdfkeywords={Gromov hyperbolicity, property testing, tree metrics, ultrametrics, distance queries}}
\graphicspath{{figures/}}
\newcommand{\eps}{\varepsilon}
\newcommand{\cH}{\mathcal H}
\newcommand{\E}{\mathbb E}
\newcommand{\distH}{\operatorname{dist}_{\mathrm H}}
\DeclareMathOperator{\supp}{supp}
\newcommand{\Prb}{\Pr}
\DeclareMathOperator{\ord}{ord}
\definecolor{definitionpurple}{RGB}{116,37,145}
\newcommand{\defi}[1]{\textcolor{definitionpurple}{\textup{#1}}}
\newcommand{\zeropart}{Part~\ref{part:zero}}
\newcommand{\positivepart}{Part~\ref{part:positive}}

\newtheorem{theorem}{Theorem}
\newtheorem{lemma}[theorem]{Lemma}
\newtheorem{corollary}[theorem]{Corollary}
\newtheorem{proposition}[theorem]{Proposition}
\newtheorem{observation}[theorem]{Observation}
\theoremstyle{definition}
\newtheorem{definition}[theorem]{Definition}
\theoremstyle{remark}
\newtheorem{remark}[theorem]{Remark}
\crefname{observation}{observation}{observations}
\Crefname{observation}{Observation}{Observations}

\newcommand{\statementspace}{\needspace{3.5\baselineskip}}
\AddToHook{env/definition/before}{\statementspace}
\AddToHook{env/lemma/before}{\statementspace}
\AddToHook{env/observation/before}{\statementspace}
\AddToHook{env/theorem/before}{\statementspace}
\AddToHook{env/corollary/before}{\statementspace}
\AddToHook{env/proposition/before}{\statementspace}

\newcommand{\emailicon}[1]{%
  \href{mailto:#1}{\XeTeXLinkBox{\tikz[baseline=-.05ex,x=1ex,y=1ex]{%
    \draw[linkblue,line width=.105ex,line join=round]
      (0,0) rectangle (1.55,1) (0,1) -- (.775,.38) -- (1.55,1);}}}}
\newcommand{\authorinfo}[3]{%
  \thanks{#1\quad\href{mailto:#2}{\texttt{#2}}}%
  \hspace{.35em}\orcidlink{#3}\hspace{.50em}\emailicon{#2}}

\title{\bfseries Testing Hyperbolic Metrics Optimally}
\author{%
  Benedikt Kolbe\authorinfo
    {Institute of Computer Science, Hausdorff Center for Mathematics,
     Lamarr Institute for Machine Learning and Artificial Intelligence, University of Bonn, Germany.}
    {bkolbe@uni-bonn.de}{0009-0005-0440-4912}%
  \and Sukanya Pandey\authorinfo
    {Department of Computer Science, Durham University, UK.}
    {sukanya.pandey@durham.ac.uk}{0000-0001-5728-1120}%
}
\date{}

\begin{document}
\maketitle
\vspace{-\baselineskip}
\begin{abstract}
How many distances must we inspect to tell whether a metric is tree-like?
We give nonadaptive, one-sided testers for Gromov hyperbolicity on finite metric spaces,
where farness is measured by the fraction of distances that must change.
At threshold zero the target is a tree metric. We first give an ultrametric tester
using $O(\eps^{-4/3})$ queries on $O(\eps^{-1})$ points. For strict tree metrics on
$n$ points, we obtain $O(\eps^{-4/3}+\sqrt n\,\eps^{-3/4})$ queries on
$O(\min\{n,\sqrt{n/\eps}\})$ points. The sample bound is tight even for adaptive
testers. The query bound is tight for nonadaptive testers when $n\ge1/\eps$.
For $n<1/\eps$ the nonadaptive query complexity is
$\Theta(\min\{n^2,(n/\eps)^{2/3}\})$. The lower bounds allow
two-sided error and hold for sufficiently small $\eps$ and sufficiently
large $n$.

At a positive threshold $\tau$, a query bound independent of $n$ requires a relaxation
factor greater than one for one-sided testers.
For $\eps=1/30$, every one-sided tester for the exact threshold needs
$\Omega(n^{1/3})$ queries, even if it is adaptive.
Below a relaxation factor of $3/2$, even two-sided testers require superpolynomially
many queries in $1/\eps$. We give two testers for positive thresholds, a
\emph{subspace tester} and a \emph{sparse tester}. Both use $O(\eps^{-1})$
points and succeed with arbitrarily high constant probability. The subspace
tester queries all distances in the sample. With $O(\eps^{-2})$ queries
it distinguishes metrics of hyperbolicity at most $\tau$ from those
$\eps$-far from every metric of hyperbolicity at most $9\tau$. The sparse tester achieves a relaxation factor of
$30$ with $O(\eps^{-4/3})$ queries. The query exponents are optimal among
testers that query all distances in the sample and among nonadaptive
testers, respectively.
\end{abstract}

\section{Introduction}\label{sec:intro}
\begin{figure}[!b]
\centering\includegraphics[width=.6\linewidth]{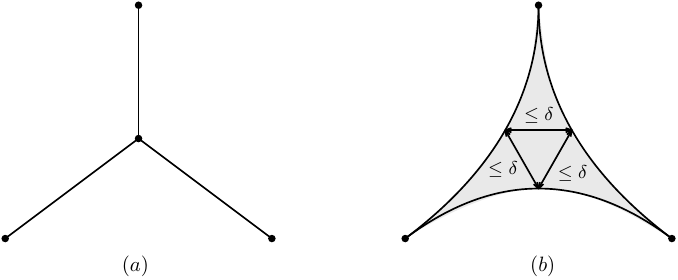}
\caption{Figure~(a) shows a geodesic triangle in a tree. In the geodesic
triangle in~(b), each side lies within distance $\delta$ of the union of
the other two sides. Here $\delta$ bounds the thinness of the triangle
and can differ by a constant factor from the four-point hyperbolicity.}
\label{fig:thin-triangles}
\end{figure}

Metric spaces are incredibly useful, but they vary in complexity and their effective use
requires exploring and understanding their structure. Arguably the simplest metric
spaces are those where distances can be measured along unique paths between points in a
tree, which naturally leads to the question of how far a given metric space is from
metrically behaving like a tree. A measure for this distance that is moreover useful for
metric algorithms is \defi{Gromov hyperbolicity}, which was originally introduced in the
context of hyperbolic groups. Each of the three ways of pairing up four points gives a
sum of two distances.
In a tree the two largest sums agree, which is the four-point condition.
For a finite metric, the hyperbolicity is half the largest gap between these
two sums over all quadruples. Although defined in terms of only four points at a time,
hyperbolicity controls the global geometry of the space. In a geodesic space of small
hyperbolicity, geodesic triangles are thin, or tree-like (see
\Cref{fig:thin-triangles}),
and
every finite set of points can be approximated by a tree, up to an additive
error that is proportional to the hyperbolicity and logarithmic in the number
of points~\cite{GhysH90,BridsonH99}. A finite metric has hyperbolicity zero precisely if
it is a tree metric~\cite{Buneman74}.

The definition applies to any metric space and has found uses well beyond geometric group theory.
Several real-world networks, among them the internet, have been found to be
tree-like in this sense at large scales, which has motivated models of complex
networks based on hyperbolic
geometry~\cite{KrioukovPKVB10,NarayanS11,JonckheereLB08,AdcockSM13,AbuAtaD16}.
The tree-likeness of spaces of small hyperbolicity can also be exploited
algorithmically, for instance for routing, for distance labeling, and for
approximating centers and diameters~\cite{ChepoiDEHV08,GavoilleL05,KrauthgamerL06,Kleinberg07}.
In phylogenetics, the common ancestry of a set of species is often represented
by a tree, with the evolutionary distance between two species given by the length
of the path joining them. If the observed distances violate the four-point
condition for even one quadruple of species, no single tree can realize all
these distances exactly~\cite{SempleS03,FarachKW95}. In machine learning,
embeddings into hyperbolic space have been proposed for data with hierarchical
structure~\cite{NickelK17,SalaDGR18,ChamiYRL19,welz-etal-2025-multi}, and the
hyperbolicity of a data set serves as an indicator of whether such an embedding
is suitable~\cite{KhrulkovMUOL20}.

For large data sets, computing the hyperbolicity of the underlying metric
space can be prohibitively expensive. Checking every quadruple of points
takes $\Theta(n^4)$ time on $n$ points, and the fastest known exact algorithm,
due to Fournier, Ismail and Vigneron~\cite{FournierIV15}, still takes
$O(n^{(5+\omega)/2})$ time, where $\omega$ is an admissible exponent for
matrix multiplication. The hyperbolicity with respect to a fixed base point
gives a $2$-approximation~\cite{Gromov87}. Computing it reduces to a
$(\max,\min)$ matrix product and takes $O(n^{(3+\omega)/2})$ time.
A faster algorithm for computing
hyperbolicity at a fixed base point would also speed up the computation
of this product via the reverse reduction in~\cite{FournierIV15}. Other trade-offs
between approximation and running time are known~\cite{Duan14,ChalopinCDDMV21},
but these algorithms still read the full distance matrix when given a metric
by its distances.

A second, more fundamental difficulty is that we take the maximum over
all quadruples, so that a single wrong distance can change the hyperbolicity
arbitrarily. For example, take four points at pairwise
distance $D>0$ and increase one of the six distances to $2D$. The result
is still a metric, but its hyperbolicity increases from zero to $D/2$.

In many applications, what matters is neither the exact nor approximate value of the
hyperbolicity, but instead whether the data are
tree-like up to a few errors, and answering this should not require reading
every distance. The question at the heart of this paper addresses the problems of
recognition, computation and robustness at the same time.
\begin{quote}\itshape
Can we decide whether an $n$-point metric space is $\tau$-hyperbolic or far from every
$\tau$-hyperbolic metric by inspecting a number of distances that does not
depend on $n$?
\end{quote}
This type of question is a natural part of property testing~\cite{GoldreichGR98}. A tester has
query access to the distance matrix of the underlying $n$-point metric space. The
setting we investigate is more specifically that of one-sided testers.
For a relaxation factor $\rho\ge1$, such a tester must always accept every
$\tau$-hyperbolic metric and reject, with probability at least $2/3$, every
metric that differs from all $\rho\tau$-hyperbolic metrics on at least an
$\eps$-fraction of the unordered pairs of distinct points. A tester whose query
complexity is independent of $n$ would allow the tree-likeness of an arbitrarily large
data set to be checked using a number of distance queries depending only on $\eps$ for
fixed $\tau$ and $\rho$. A learning algorithm could use this test to rule out the class
of $\tau$-hyperbolic models before attempting to fit one. The relationship between
property testing and learning theory has been long known and well
established~\cite{GoldreichGR98,Ron2008}.

In the Hamming distance model, we measure farness by counting the entries in which two
distance matrices differ, regardless of the
size of the differences. This model is well established as the standard model for testing metric
properties~\cite{ParnasR03,BKW}. An alternative we do not pursue here is that of the edit distance on graphs. A
single edge insertion or deletion can change many distances at once, so graph
edits measure something different from the reliability of individual
distances, and many of the inputs that motivate us, such as embeddings and
estimated distances, are not given as graphs in the first place. We also note that the
graph edit distance version appears to
favor inserting shortcuts to reduce the diameter of the graph and thereby
bound its hyperbolicity.

\paragraph*{Previous and related work.}
Parnas and Ron~\cite{ParnasR03} initiated the study of metric properties of
distance matrices in the Hamming distance model, including ultrametrics and tree metrics. They
distinguished \defi{tree pseudometrics}, which may place several labels at one vertex,
from \defi{strict tree metrics},
which place distinct labels at distinct vertices. Bao, Kannan and Waingarten~\cite{BKW} test metricity in
$O(n^{2/3}\eps^{-4/3})$ queries and show that dependence on $n$ is necessary. For ultrametrics and tree
pseudometrics they give nearly tight $\widetilde O(\eps^{-1})$ sample bounds and an $\Omega(\eps^{-4/3})$
query lower bound for one-sided nonadaptive testers. In concurrent and independent
work, Tan and Teske~\cite{TanT26} give a general framework for one-sided testing of metric properties.

Computing the minimum number $k$ of repairs, that is, the minimum number
of entries that must change to obtain a metric, is hard~\cite{FanRV18}.
The best known published approximation factors are
$O(\log n)$ for metrics and constant for ultrametrics~\cite{CohenAddadFLM22} (see
also~\cite{GilbertJ17,FanGRSV20}). Metric repair is FPT in the number of
repairs~\cite{FanGRSV20}, and ultrametric repair
admits a single-exponential algorithm and a quadratic kernel~\cite{FominGM26}. Subsequent work gives
$2^{O(k)}n^{O(1)}$-time algorithms and linear solution-lifting kernels for both problems, and an FPT
algorithm for tree metric repair~\cite{BLLSSSX26}.

\paragraph*{The problem naturally splits into two regimes.}
The answer to our question depends on the threshold. We treat
the two fundamentally different regimes in two parts. In \zeropart{}, we consider $\tau=0$, that
is, we study what is by now the classic question of testing whether a metric is a tree metric. We observe that the
Farris transform~\cite{DressHHKMW05} allows us to reduce testing for a tree
pseudometric to testing the ultrametric inequality. In a tree realizing
a pseudometric, however, distinct labels may occupy the same vertex.
We show that separating these labels has a cost of its own. In \positivepart{}, we
consider $\tau>0$. Here, there is no associated rigid structure to reconstruct (a
$\tau$-hyperbolic metric is only approximately a tree), and the error of the
best approximating tree can grow logarithmically with the number of
points~\cite{Gromov87}. This raises a second natural question of whether the threshold
$\tau$ has to be relaxed, and if so,
by what factor.

All four of our testers are surprisingly simple. They sample points uniformly at
random, query a fixed pattern of distances among them, and reject only if
they find a violation of the target property. In particular, they are
nonadaptive, and they never reject an input that has the property. The
difficulty lies entirely in the analysis, which shows that if the tester is
unlikely to find a violation, we can repair the input by changing fewer
than $\eps\binom n2$ entries. We also exhibit matching lower bounds for our testers in
both regimes, showing that their complexity is optimal in the respective models
specified below.

\section{Our Contributions}\label{sec:contribution}
We initiate the study of property testing for Gromov hyperbolicity under the metric promise.
Table~\ref{results} summarizes the query and sample bounds we prove.

\paragraph*{The testing problem.}
We query distances of a strict metric on a known set of $n$ points and always accept for
$n\le1$. For $n\ge2$ and $0<\eps\le1$, an input is $\eps$-far from a class if it
differs from every member on at least $\eps\binom n2$ unordered pairs of distinct points. Write $\cH_t$
for the strict metrics of hyperbolicity at most $t$. A randomized \defi{tester} with
\defi{relaxation factor} $\rho\ge1$
accepts inputs in $\cH_\tau$ and rejects inputs $\eps$-far from $\cH_{\rho\tau}$, each with probability at
least $2/3$. Our testers are \defi{one-sided} (acceptance on $\cH_\tau$ is certain) and
\defi{nonadaptive} (we choose all
pairs to query before we see any answers). The \defi{query complexity} is the number of distance queries,
and the \defi{sample complexity} is the number of distinct points occurring in them.

\paragraph*{Threshold zero.}
The class $\cH_0$ consists of the strict tree metrics. Such a metric can be realized
by distinct vertices of a tree with positive edge lengths.

\par\penalty0\relax
\ifdim\dimexpr\pagegoal-\pagetotal\relax<6\baselineskip\newpage\fi
\begin{restatable}[Strict tree-metric tester]{theorem}{treetester}\label{sec3:thm:main}
There is a one-sided nonadaptive $\eps$-tester for $\cH_0$ on strict metric inputs using
\[
 O(\min\{n^2,\eps^{-4/3}+\sqrt n\,\eps^{-3/4}\})\text{ queries on }
 O(\min\{n,\sqrt{n/\eps}\})\text{ points.}
\]
\end{restatable}
To the best of our knowledge, this is the first subquadratic tester for strict
tree metrics. For every sufficiently small fixed $\eps$, the $O(\sqrt n)$ query
bound is optimal for nonadaptive testers, and the $O(\sqrt n)$ sample bound
is optimal even for adaptive testers (\Cref{thm:tree-lower}).

The distinction between tree metrics and tree pseudometrics explains the
apparent discrepancy between~\cite{ParnasR03} and~\cite{BKW}. The tester
of~\cite[Lemma~5.7]{BKW} uses $\widetilde O(\eps^{-1})$ points and queries
all distances among them. Its analysis allows distinct labels to occupy the
same vertex. The $\Omega(\sqrt n)$ query
lower bound of~\cite{ParnasR03} is for strict tree metrics in a model that
allows zero distances between distinct input points.
We show that the dependence on $n$ persists
even when the input is promised to be a strict metric.

Our tester has two branches. We fix a point $o$ as the root. The ultrametric
branch checks the ultrametric inequality on the Farris transform $U$ of the input metric $d$.
Since $U_{xy}=d(x,y)-d(o,x)-d(o,y)$, each query to $U$ requires at most
three distance queries. We show that if changing $k$ entries of $U$ suffices
to enforce the ultrametric inequality, then changing at most $k$ distances
in $d$ suffices to obtain a tree pseudometric.

The collision branch looks for two distinct labels that the queried
distances would place at the same point on the path from $o$ to a label
$a$. In each trial it queries the distances from $o$ and $a$ to
$O(\sqrt n\,\eps^{-1/4})$ labels. We draw these labels from a single
random set of size $O(\sqrt{n/\eps})$ shared by all the trials.
The tester never has to construct the tree.

For the ultrametric branch we need a tester for the ultrametric inequality.
We improve upon the query and sample complexities of the existing tester for ultrametrics
in~\cite{BKW}, removing the logarithmic factor in the sample complexity.

\begin{restatable}[Ultrametric tester]{theorem}{ultrametrictester}\label{thm:ultrametric-tester}
There is a one-sided nonadaptive $\eps$-tester for the ultrametric inequality on symmetric
real arrays with $n$ indices. It uses $O(\min\{n^2,\eps^{-4/3}\})$ queries on
$O(\min\{n,\eps^{-1}\})$ indices.
\end{restatable}

Both bounds in \Cref{thm:ultrametric-tester} match the one-sided nonadaptive
lower bounds of~\cite{BKW} for sufficiently large $n$. We show that the
bounds remain optimal for nonadaptive testers with two-sided error
(\Cref{sec:positive-lower}). The following
result strengthens the lower bound of~\cite{ParnasR03} for constant $\eps$.

\begin{restatable}[Strict tree-metric lower bounds]{theorem}{treelowerbound}\label{thm:tree-lower}
There is an absolute constant $\eps_0>0$ such that, for all sufficiently
large $n$ and $0<\eps\le\eps_0$, every $\eps$-tester for $\cH_0$ must
sample $\Omega(\min\{n,\sqrt{n/\eps}\})$ distinct points, even if it is
adaptive. Every nonadaptive tester requires
$\Omega(\min\{n^2,\sqrt n\,\eps^{-3/4}\})$ distance queries.
Both bounds hold for testers with two-sided error and success probability
at least $2/3$, even when the input is promised to be a strict metric.
\end{restatable}

In the range of \Cref{thm:tree-lower}, the sample bound in \Cref{sec3:thm:main} is tight. The query
lower bound matches the number of queries used by the collision
branch. For $n\ge\eps^{-7/6}$ this term dominates $\eps^{-4/3}$.
In \Cref{sec:tree-small} we give a second lower bound and refine
the ultrametric branch for smaller inputs. Together these show that
the nonadaptive query bound in \Cref{sec3:thm:main} is tight for
$n\ge1/\eps$. For $n\le1/\eps$ the nonadaptive query complexity is
$\Theta(\min\{n^2,(n/\eps)^{2/3}\})$ (\Cref{cor:tree-sharp}).

\paragraph*{Positive thresholds.}
For $\tau>0$ we give two testers, both
one-sided and nonadaptive, that sample $O(\min\{n,\eps^{-1}\})$ points. The
\defi{subspace tester} samples uniformly with replacement, queries all
distances among the distinct points sampled and computes the hyperbolicity
of the induced submetric.

\begin{theorem}[Subspace tester]\label{thm:subspace}
For every $\tau>0$, the subspace tester tests $\cH_\tau$ with relaxation factor $9$
using $O(\min\{n^2,\eps^{-2}\})$ distance queries.
\end{theorem}

The \defi{sparse tester} trades a larger relaxation factor for fewer queries.
It fixes a root $o$ and checks the four-point condition with threshold
$\tau$ only on selected quadruples containing $o$.

\begin{theorem}[Sparse tester]\label{thm:sparse}
For every $\tau>0$, the sparse tester tests $\cH_\tau$ with relaxation factor $30$
using $O(\min\{n^2,\eps^{-4/3}\})$ distance queries.
\end{theorem}

In the analysis of the subspace tester, we use distances to one part
of the sample to predict distances between points outside it. We show
that, with probability at least $5/6$, either these predictions allow a repair
into $\cH_{9\tau}$ changing fewer than $\eps\binom n2$ entries or
the sample contains a $\tau$-bad quadruple.
The sparse tester queries all distances in a smaller sample. To check
quadruples formed by $o$, two points of this sample and a further point
$x$, it suffices to query the distances from $x$ to $o$ and to the points
used in these pairs. We use the same pairs for all such $x$.

The subspace and sparse testers run in time $(1/\eps)^{29/8+o(1)}$ and
$(1/\eps)^{7/4+o(1)}$, respectively, using the algorithms
of~\cite{FournierIV15} with the $s^{9/4+o(1)}$ bound of~\cite{MMNineFourths26}
for multiplying two $s\times s$ matrices \mbox{(see \Cref{sec:computing})}.

\begin{table}[!htbp]
\centering
\caption{All upper bounds are capped by $n$ points and $\binom n2$ queries.
The lower bounds hold for small $\eps$ and arbitrarily large $n$, even
with two-sided error. The sample lower bounds hold for adaptive testers.
Except for the marked bound, the query lower bounds are for
nonadaptive testers.
For the strict tree bounds when $n<1/\eps$, see \Cref{cor:tree-sharp}.}
\label{results}
\smallskip
\small\setlength{\tabcolsep}{4pt}\renewcommand{\arraystretch}{1.12}
\begin{tabular*}{\linewidth}{@{\extracolsep{\fill}}lcccc@{}}
\toprule
Tester & Strict tree & Ultrametric & Subspace & Sparse\\
 & Thm.~\ref{sec3:thm:main} & Thm.~\ref{thm:ultrametric-tester} &
 Thm.~\ref{thm:subspace} & Thm.~\ref{thm:sparse}\\
\midrule
Relaxation factor & --- & --- & $9$ & $30$\\
Sample size & $O(\sqrt{n/\eps})$ & $O(\eps^{-1})$ & $O(\eps^{-1})$ & $O(\eps^{-1})$\\
Queries used & $O(\eps^{-4/3}+\sqrt n\,\eps^{-3/4})$ & $O(\eps^{-4/3})$ & $O(\eps^{-2})$ & $O(\eps^{-4/3})$\\
\midrule
Points required & $\Omega(\sqrt{n/\eps})$ & $\Omega(\eps^{-1})$ & $\Omega(\eps^{-1})$ & $\Omega(\eps^{-1})$\\
Queries required & $\Omega(\eps^{-4/3}+\sqrt n\,\eps^{-3/4})$ & $\Omega(\eps^{-4/3})$ & $\Omega(\eps^{-2})$\textsuperscript{$\ast$} & $\Omega(\eps^{-4/3})$\\
\bottomrule
\end{tabular*}
\par\smallskip
\begin{minipage}{\linewidth}
\small \textsuperscript{$\ast$}\,This bound applies only to testers that query all
$\binom{s}{2}$ distances on a sample of $s$ points.
\end{minipage}
\end{table}

How close can the relaxation factor $1+\gamma$ be to one? To answer this
question, we construct a metric that is $1/30$-far from $\cH_{(1+\gamma)\tau}$,
although only an $O(\gamma+1/n)$-fraction of its quadruples are $\tau$-bad.
We add a set of roots to a line with logarithmic distances in such a way
that every three-term arithmetic progression on the line forms a quadruple
of defect greater than $(1+\gamma)\tau$ with each root. These quadruples
alone suffice to prove farness.

\begin{theorem}[One-sided query lower bound for relaxation factor $1+\gamma$]\label{thm:relax-one}
Fix $\tau>0$, $\eps=1/30$ and $0\le\gamma\le1/8$. On $n\ge40$ points,
testing $\cH_\tau$ with relaxation factor $1+\gamma$ requires
$\Omega(\min\{n,1/\gamma\}^{1/4})$ queries even for adaptive one-sided testers,
where $1/0=\infty$.
\end{theorem}

At the exact threshold ($\gamma=0$), a finer count gives
$\Omega(n^{1/3})$ queries under the same assumptions
(\Cref{cor:exact-third}).

How large must the relaxation factor be for the query complexity to be
polynomial in $1/\eps$? To obtain a lower bound, we
encode triangles of a graph as four-point violations and show that,
for $1\le\rho<3/2$, the minimum number of entries we have to change to
obtain a metric in $\cH_{\rho\tau}$ equals the minimum number of edges
we have to delete to make the graph triangle-free.

\begin{theorem}[A relaxation factor of at least $3/2$ is necessary for polynomial query complexity]\label{thm:relax-two}
Fix $\tau>0$ and $1\le\rho<3/2$. For all sufficiently small $\eps$ and arbitrarily
large $n$, testing $\cH_\tau$ with relaxation factor $\rho$ requires
$(1/\eps)^{\Omega(\log(1/\eps))}$ queries, even for adaptive two-sided testers.
\end{theorem}

Finally, we show that the query and sample complexities of the subspace and sparse
testers are optimal in the respective models below.
The lower bound constructions of~\cite{ParnasR03,BKW} also give the following bounds
after rescaling the distances and counting the quadruples of defect greater than
$\rho\tau$.

\begin{corollary}[Query and sample lower bounds for a fixed relaxation factor]\label{cor:transfer}
At any fixed $\tau>0$ and relaxation factor $\rho\ge1$, for sufficiently small $\eps$
and arbitrarily large $n$, nonadaptive testers require $\Omega(\eps^{-4/3})$
queries and even adaptive testers must sample $\Omega(\eps^{-1})$ distinct points.
Both lower bounds allow two-sided error.
\end{corollary}

The sample lower bound makes the subspace tester optimal among testers reading the
entire induced submetric. The query lower bound makes the sparse tester
optimal among nonadaptive testers. For one-sided nonadaptive testers with
a relaxation factor below two, the query lower bound strengthens to
$\Omega(\eps^{-3/2})$ (\Cref{prop:small-gap-query}).

\paragraph*{Organization.}
In \Cref{sec:prelims} we review the four-point definition of
hyperbolicity, Gromov products, the Farris transform and Gromov's
base-point lemma. We also specify how we measure the distance to
a class of metrics. In \zeropart{} we give the ultrametric tester
(\Cref{sec:Ultrametric}) and the upper and lower bounds for strict
tree metrics (\Cref{sec:TreeMetric}). In \positivepart{} we first
show how to repair a metric while preserving specified distances
(\Cref{sec:completion}). We then give the subspace and sparse testers
(\Cref{sec:scaffold,sec:sparse}), discuss consequences of the repair
arguments, nonuniform sampling and running times (\Cref{sec:extensions}) and prove the lower bounds for positive
thresholds (\Cref{sec:lower-bounds}).

\section{Preliminaries}\label{sec:prelims}

\subsection{Metrics and Hyperbolicity}
A \defi{pseudometric} $d$ on $W$ is symmetric and nonnegative, satisfies
the triangle inequality and assigns each point distance zero from itself.
It is \defi{strict} if $d(x,y)>0$ for all distinct $x,y\in W$. We use
the term metric for a strict metric unless otherwise specified. We index the \defi{entries} of the
distance matrix by unordered pairs $xy$ of distinct points. We write $d|_S$ for the
restriction of $d$ to $S\subseteq W$.

The three \defi{matching sums} on $w,x,y,z$ are
\[
 d(w,x)+d(y,z),\qquad d(w,y)+d(x,z),\qquad d(w,z)+d(x,y).
\]
Write $S_1\ge S_2\ge S_3$ for these sums in decreasing order. The
\defi{four-point defect} of the quadruple is $(S_1-S_2)/2$.
For $t\ge0$, a quadruple is \defi{$t$-bad} if its defect exceeds $t$ and
\defi{$t$-good} otherwise. The largest defect is the \defi{Gromov
hyperbolicity} $\delta(d)$. We call $d$ \defi{$t$-hyperbolic} if $\delta(d)\le t$. We
maximize over distinct points and
take the maximum to be zero when there are fewer than four points.
For a pseudometric, a quadruple with a repeated point has defect
zero by the triangle inequality. A metric is a tree metric if and
only if $S_1=S_2$ on every quadruple. It is an \defi{ultrametric} if and
only if $d(x,y)\le\max\{d(x,z),d(y,z)\}$ on every triple.

\par\penalty0\relax
\ifdim\dimexpr\pagegoal-\pagetotal\relax<8\baselineskip\newpage\fi
\subsection{Distance queries and repairs}\label{sec:repairs}
A \defi{query} specifies two distinct points $x,y$ and returns their distance
$d(x,y)$. We can answer repeated queries to the same pair from the
first response.

Let $\mathcal A$ be a nonempty class of arrays on $W$. To \defi{repair}
$d$ into $\mathcal A$, we change entries of $d$ so that the resulting
array $D$ belongs to $\mathcal A$. Write
$\supp(D-d)=\{xy\in\binom W2:D(x,y)\ne d(x,y)\}$ for the set of
changed entries. For $N=|W|\ge2$, we say that $d$ is
\defi{$\eps$-far} from $\mathcal A$ if its normalized \defi{Hamming distance}
to $\mathcal A$ satisfies
\[
 \distH(d,\mathcal A)
   =\frac{1}{\binom N2}\min_{D\in\mathcal A}|\supp(D-d)|\ge\eps,
\]
that is, if every repair into $\mathcal A$ changes at least an
$\eps$-fraction of all entries. For $N<2$ we set the distance to zero.

In the testing problem of \Cref{sec:contribution}, $\mathcal A=\cH_{\rho\tau}$
is the target of the repair, while the tester must accept every member
of $\cH_\tau$. There is no requirement on inputs between the two cases.

\subsection{Gromov products and the base-point lemma}\label{sec:gromov}
\begin{figure}[H]
\centering
\includegraphics{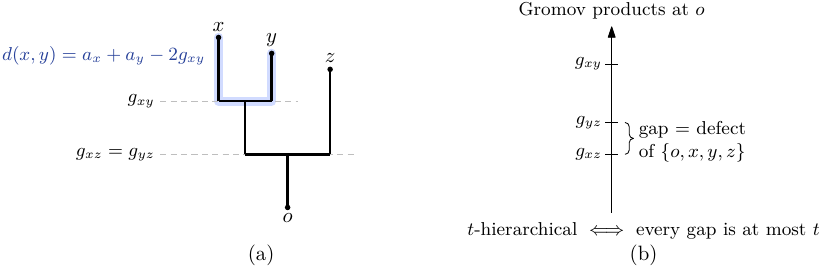}
\caption{In (a) the tree is rooted at $o$ and drawn so
that the height of every vertex is its distance from $o$. The Gromov product
$g_{xy}$ is the height at which $x$ and $y$ separate, and
$d(x,y)=a_x+a_y-2g_{xy}$ is the length of the path down to this height and
back up. Of the three products of $x,y,z$, the two smallest coincide.
In (b), for a general metric, the two smallest products of a triangle may differ,
and their gap is the four-point defect of the quadruple that the triangle forms
with the root. A similarity is $t$-hierarchical if no gap exceeds $t$.}
\label{fig:gromov-products}
\end{figure}

Let $d$ be a pseudometric on $W$. Fix a \defi{root} $o\in W$ and put
$V=W\setminus\{o\}$. The \defi{rooted hyperbolicity} $\delta_o(d)$
is the largest defect of a quadruple containing $o$, or zero if $|W|<4$.
We call
$a_x=d(o,x)$ the \defi{height} of $x\in V$. The \defi{Gromov product} of
$x,y\in V$ at $o$ is
\[
 g_{xy}=\frac{a_x+a_y-d(x,y)}2\quad(x\ne y),
 \qquad g_{xx}=a_x.
\]
If $d$ is the metric of a weighted tree rooted at $o$, then $g_{xy}$ is the
depth of the last common ancestor of $x$ and $y$
(\Cref{fig:gromov-products}(a)). Given the \defi{root distances} $d(o,x)=a_x$,
we can invert the transformation by $d(x,y)=a_x+a_y-2g_{xy}$ for $x\ne y$.
We call any symmetric array $g$ on $V$ a \defi{similarity}. For a
similarity with diagonal $g_{xx}=a_x$, the same formula, together with
the prescribed root distances and zero diagonal, defines its
\defi{inverse distance array}.

In a rooted tree, consider the paths from $o$ to three distinct vertices $x,y,z$.
At the last vertex common to all three paths, at most two of them
continue along the same edge. Thus at least two of the three pairs
have this vertex as their last common ancestor. In particular, the
two smallest of $g_{xy},g_{xz},g_{yz}$ coincide. For the
\defi{Farris transform} $U$ of $d$ at $o$ we have
\[
 U_{xy}=d(x,y)-d(o,x)-d(o,y)=-2g_{xy}\qquad(x\ne y),
\]
so the two largest entries of $U$ on the triple coincide. This is
precisely the ultrametric inequality for $U$. Allowing the two
smallest products to differ by at most $t$ gives the ultrametric
inequality with additive error $2t$ for $U$.

\begin{definition}[Hierarchical similarities and bad triangles]\label{def:hierarchical}
Let $t\ge0$. A similarity $g$ is \defi{\mbox{$t$-hierarchical}} if
\begin{equation}\label{eq:additive}
 g_{xy}\ge\min\{g_{xz},g_{zy}\}-t
 \qquad(x,y,z\text{ distinct}).
\end{equation}
A triangle $xyz$ of distinct points is \defi{$t$-bad} if the two smallest of
its three similarities differ by more than $t$, and \defi{$t$-good}
otherwise.
\end{definition}

Note that $g$ is $t$-hierarchical precisely when all its triangles are $t$-good.
Writing $A=a_x+a_y+a_z$, the three matching sums of $\{o,x,y,z\}$ are
$A-2g_{yz}$, $A-2g_{xz}$ and $A-2g_{xy}$. The gap
between the two smallest similarities of $xyz$ is therefore exactly the
four-point defect of $\{o,x,y,z\}$ (\Cref{fig:gromov-products}(b)). In
particular, $\delta_o(d)\le t$ holds if
and only if the Gromov products of $d$ are $t$-hierarchical, which is how
Gromov phrased hyperbolicity relative to a base point~\cite{Gromov87}.

Consequently, $\delta(d)\le t$ is equivalent to this condition holding
at \emph{every} root. At a single root the following bound holds.

\begin{lemma}[Gromov's base-point lemma~{\cite[Section~1.1]{Gromov87}, \cite[Chapitre~1]{CoornaertDP90}}]\label{lem:rootcompare}
For every finite pseudometric $d$ and every root $o$,
$\delta_o(d)\le\delta(d)\le2\delta_o(d)$.
\end{lemma}
The pseudometric case follows by identifying points at distance zero.
This preserves both maxima, since a quadruple with a repeated point
has defect zero.

The algorithm of~\cite{FournierIV15} uses the base-point
lemma to approximate $\delta(d)$ within a factor of two. The same
lemma accounts for the factor of two between the rooted and global
bounds of our sparse tester (\Cref{sec:sparse}).

\clearpage
\part{Testing at threshold zero}\label{part:zero}
\section{Testing Ultrametrics}\label{sec:Ultrametric}
Our input is a symmetric function $d:[n]\times[n]\to\mathbb R$. A query on an unordered
pair $\{i,j\}\in\binom{[n]}2$ returns $d(i,j)$. We refer to $d(i,j)$ as the length of
the edge $ij$.

\begin{definition}\label{def:ultrametric-array}
An \defi{ultrametric array} is a symmetric array $d$ satisfying
\[
 d(i,j)\le\max\{d(i,k),d(j,k)\}
 \qquad\text{for all distinct }i,j,k\in[n].
\]
\end{definition}

A triangle $\{i,j,k\}$ is a \defi{bad triangle} if the maximum of its three entries
is unique, and \defi{good} otherwise. Let $\mathcal U_n$ denote the class
of ultrametric arrays on $[n]$.

If $d(i,i)=0$ for all $i$ and $d(i,j)>0$ for $i\ne j$, this is the usual
ultrametric condition. We allow arbitrary real entries because the
Farris transform used in \Cref{sec:TreeMetric} can take negative values.
For $n<3$, every input is an ultrametric array and we accept without queries.
Henceforth, let $n\ge3$ and $0<\eps\le1$.

\ultrametrictester*

The tester rejects only when it has queried all three entries of a bad
triangle.
The following lower bounds match the dependence on $\eps$ for one-sided nonadaptive
testers when the number of indices is sufficiently large.
\begin{theorem}[{\cite[Theorem~1.4]{BKW}}]\label{thm:ultrametric-lower-bound}
For every sufficiently small $\eps>0$ and sufficiently large
$n$ depending on $\eps$, any one-sided nonadaptive tester
that distinguishes ultrametric distance matrices on $[n]$ from
matrices that are $\eps$-far from ultrametricity, with success
probability at least $2/3$, has sample complexity
$\Omega(\eps^{-1})$ and query complexity
$\Omega(\eps^{-4/3})$.
\end{theorem}

Suppose $d(i,j)>0$ for $i\ne j$ and let $m=\min_{i\ne j}d(i,j)$. Given a repair $U$ of
$d$ into an ultrametric array, we replace $U(i,j)$ by $\max\{U(i,j),m\}$ for $i\ne j$
and set $U(i,i)=0$. This preserves the ultrametric inequalities and every unchanged
pair, so allowing real values in the repair does not affect farness.

For arbitrarily large $n$, the lower bounds of \Cref{thm:ultrametric-lower-bound} hold
even with two-sided error, as follows from the constructions in
\Cref{sec:positive-lower} at $\tau=0$. In both constructions the inputs to be accepted
are ultrametrics and the inputs to be rejected are, with high probability, $\eps$-far
even from the class of strict tree metrics. We give a sharper query bound for smaller
inputs in \Cref{sec:tree-small}.

We first show that a far input contains a large family $\mathcal F$ of edge-disjoint bad triangles.
Two distinct triangles in $\mathcal F$ share at most one label. If they share a label,
they force at least one other bad triangle using labels from both. We use this property
to distinguish three cases, according to how many triangles in $\mathcal F$ contain each label.

\subsection{From farness to edge-disjoint bad triangles}
Let $\mathcal F$ be an inclusion-maximal family of edge-disjoint bad triangles.
Deleting the entries on their edges leaves a partial array in which every fully
specified triangle is good. We show that we can complete the array by changing at most
three further entries for each entry deleted.

For $R\subseteq[n]$ with $|R|\ge2$, let $\ell$ be the largest entry $d(i,j)$ with
$i,j\in R$ distinct. In an ultrametric array the relation $i=j$ or $d(i,j)<\ell$ is an
equivalence relation by the ultrametric inequality. Entries across classes equal $\ell$.
We apply this partition recursively with a new threshold in each class.

Let $S\subseteq\binom{[n]}2$ be the set of specified entries in a partial array $d$ in
which every fully specified triangle is good.

\begin{lemma}\label{lem:ultra-partial-completion}
 Let $H_0 = \binom{[n]}{2}\setminus S$ be the set of unspecified entries in $d$. We can
 complete $d$ to an ultrametric array after changing at most $3|H_0|$ entries in $S$.
\end{lemma}
\begin{proof}

We start with $R=[n]$. If no entry is specified on a block $R$, we give all its pairs
the same value below its parent threshold (any common value at the top level). Otherwise
let $\ell$ be the maximum specified entry on $R$. We partition the unordered pairs into
three sets
\begin{equation*}\begin{aligned}
    L&=\left\{ij\in S\cap \binom{R}{2}: d(i,j)<\ell\right\},\\
    H&=\left\{ij\in S\cap \binom{R}{2}: d(i,j)=\ell\right\},\\
    J&= H_0 \cap \binom R 2.
\end{aligned}\end{equation*}

We wish to partition the vertex set $R$ into parts which do not contain both endpoints
of any edge in $H$. Assigning the value $\ell$ across parts and smaller values within
each part ensures that triangles whose labels are split across parts either have all
edges of equal length or have two longest edges of equal length. At the current
threshold we first separate the endpoints of every edge in $H$, then recurse on the
resulting parts.

A connected component of $G_L=(R,L)$ needs no further separation at this threshold
unless it contains both endpoints of some $uv\in H$. Suppose $u$ and $v$ lie in the same
component. The shortest path in $G_L$ between $u$ and $v$ has at least three edges,
since a triangle with two edges in $L$ and one in $H$ is a bad triangle. Let
$p_0=u,p_1,p_2,p_3$ be the first four vertices of a shortest path to $v$. Then,
$p_0p_1p_2p_3$ is itself a shortest path. Let $N=\bigcup_{i=0}^3 N(p_i)$ be the
neighborhood of this path. Notice that if $p_0$ and $p_3$ had a common neighbor, then
there would be a shorter path connecting them, contradicting our assumption. Therefore,
$\deg{p_0}+\deg{p_3}=|N(p_0)|+| N(p_3)|=|N(p_0)\cup N(p_3)|\le |N|$. Clearly,
$|N(p_1)|\le |N|$ and $|N(p_2)|\le |N|$. Therefore, $\sum_{i=0}^3 \deg(p_i)\le 3|N|$.

\begin{figure}[!htb]
 \centering
 \includegraphics[width=.91\linewidth]{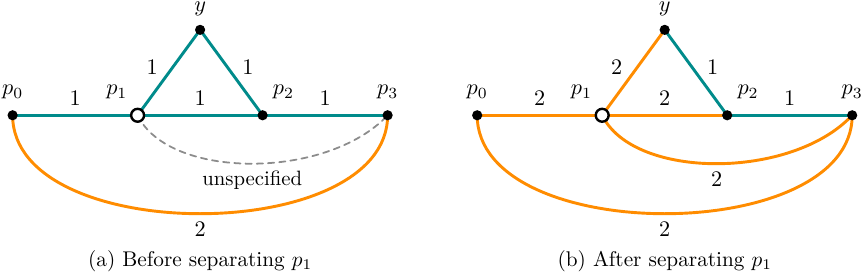}
 \caption{The solid edges in (a) give the specified entries at threshold $\ell=2$.
 Only $p_3$ is at distance two from $p_1$ in $G_L$.
 Making $p_1$ a singleton in (b) changes three entries from $1$ to $2$
 and assigns the value $2$ to the unspecified entry $p_1p_3$.}
 \label{fig:ultra-completion}
\end{figure}

Let $N^2(x)$ be the set of vertices at distance exactly two from $x$ in the current
graph $G_L$. For $y\in N$, one path vertex has distance one from $y$, and at least one
of $p_0,p_3$ has distance at least two since their mutual distance is three. Consecutive
distances along the path differ by at most one, so some $p_i$ is at distance exactly two
from $y$. A pair at graph distance two cannot be in $L$, and if it were in $H$ its
two-edge path would give a fully specified bad triangle. Hence
$\{p_iy: y\in N^2(p_i)\}\subseteq J$. So, $N\subseteq \bigcup_{i=0}^3 N^2(p_i)$.
Together, these imply that $\sum_{i=0}^3 \deg(p_i)\le 3\sum_{i=0}^3 |N^2(p_i)|$.
Consequently, there exists an $i$ such that $\deg(p_i)\le 3|N^2(p_i)|$. We make $p_i$ a
singleton component and assign length $\ell$ to all still-unassigned pairs in $R$
containing $p_i$ (see \Cref{fig:ultra-completion}). This changes at most $3|N^2(p_i)|$
entries of $S$ and assigns a value to at least $|N^2(p_i)|$ unspecified entries. We then
delete $p_i$ from the graph, recompute its connected components and repeat until no edge
of $H$ has both endpoints in a single component. Every still-unassigned pair between
distinct components is assigned length $\ell$. Any such pair in $S$ already has value
$\ell$, since an edge in $L$ would connect them.

We now recurse on each component of size at least two. Let $R'$ be the label set of such
a component. It contains at least one edge in $L$, since it is connected in $G_L$, and
no edge in $H$. Its maximum specified entry is therefore strictly smaller than $\ell$.
The new threshold is $\ell'=\max\{d(i,j): \{i,j\}\in L\cap \binom {R'}{2}, i\ne j\}$.
All recursive thresholds are values of specified entries. Since the threshold is
strictly smaller at each recursive step, the process terminates. Each time we separate a
vertex, we change at most three entries in $S$ for each entry in $H_0$ to which we
assign a value. Since each entry in $H_0$ is assigned a value only once, we change at
most $3|H_0|$ entries in $S$. Within a child all assigned values are below the parent
threshold, so every triple meeting multiple children has a repeated maximum.
\end{proof}

\begin{corollary}\label{cor:ultra-packing}
If $d$ is $\eps$-far from $\mathcal U_n$, then it contains a family
$\mathcal F$ of $m\ge\eps n^2/48$ edge-disjoint bad triangles.
\end{corollary}
\begin{proof}
Let $\mathcal F$ be an inclusion-maximal family of $m$ edge-disjoint
bad triangles. We delete the entries on their $3m$ edges. Every triangle
none of whose three edges are deleted is good, since otherwise we
could add it to $\mathcal F$.
By \Cref{lem:ultra-partial-completion}, we can assign values to the $3m$ deleted
entries and obtain an ultrametric array by changing at most $9m$ further entries.
Farness therefore gives
\[
 12m\ge\eps\binom n2\ge\frac{\eps n^2}{4}.
\]
\end{proof}

Let $\mathcal F$ be a family of $m$ edge-disjoint bad triangles. For a label $v \in [n]$, let
$d_v=|\{T\in\mathcal F:v\in T\}|$. Then
$\sum_v d_v=3m$ and $d_v\le(n-1)/2$, since the triangles containing $v$
have disjoint sets of other labels. We refer to $d_v$ as the \defi{triangle-degree} of
$v$ in $\mathcal F$.

\subsection{Bad triangles beget bad triangles}
\begin{figure}[!htb]
\centering\includegraphics[width=.73\linewidth]{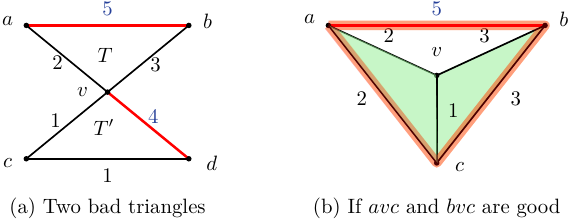}
\caption{Two edge-disjoint bad triangles share $v$. If $avc$ and $bvc$ are
good, the entries on $ac$ and $bc$ must equal $2$ and $3$, respectively. Then $abc$
has a unique largest entry, of value $5$.}
\label{fig:mixed-triangles}
\end{figure}

We prove that two intersecting triangles in $\mathcal F$ give rise to another bad
triangle sharing an edge with one of them (\Cref{fig:mixed-triangles}). We bound the
number of distinct bad triangles obtained this way in terms of the number of
intersecting pairs in $\mathcal F$.

\begin{lemma}\label{lem:ultra-mixing}
Let $T,T'$ be two bad triangles sharing exactly one label, ordered so that the
largest entry in $T$ is at least the largest entry in $T'$.
There is a bad triangle consisting of an edge of $T$ and a label of
$T'\setminus T$.
\end{lemma}
\begin{proof}
Let $T=\{a,b,c\}$, with $ab$ as its unique longest edge, and let $h=d(a,b)$. Let $v$ be
the common label of $T$ and $T'$.
Since $T'$ is bad, it has an edge $vw$ shorter than its longest edge.
Hence $d(v,w)<h$.
We show that one of the three triangles with apex $w$ and an edge of
$T$ is bad.

Suppose all three are good. If $v=c$, both edges $ac,cw$ are shorter
than $h$, so goodness of $acw$ forces $aw$ to be shorter than $h$.
Similarly, goodness of $bcw$ forces $bw$ to be shorter than $h$.
Then $ab$ is the unique longest edge of $abw$, a contradiction.

If $v=a$, the edge $ab$ has length $h$, while $d(a,w)<h$.
Goodness of $abw$ therefore forces $d(b,w)=h$. Since $bc$ is shorter
than $h$, goodness of $bcw$ next forces $d(c,w)=h$. But $ac$ and $aw$
are both shorter than $h$, making $acw$ bad. The case $v=b$ is similar.
\end{proof}

We call a pair of intersecting triangles in $\mathcal F$ a \defi{generating pair}.
To count the distinct bad triangles obtained from \Cref{lem:ultra-mixing},
we need to bound the number of generating pairs that can give the same triangle.

\begin{corollary}\label{cor:ultra-mixed-count}
Let $\mathcal F$ be a family of edge-disjoint bad triangles, and let $d_v$ be the
triangle-degree of $v$ in $\mathcal F$. There are at least
\[
 \frac19\sum_v\binom{d_v}{2}
\]
distinct bad triangles outside $\mathcal F$, each sharing an edge with some member of $\mathcal F$.
\end{corollary}
\begin{proof}
Two distinct triangles in $\mathcal F$ share at most one label, so there are exactly
$\sum_v\binom{d_v}{2}$ generating pairs. However, some of these pairs may create the
same bad triangle.

We assign one bad triangle from \Cref{lem:ultra-mixing} to each generating pair.
This triangle lies outside $\mathcal F$ because it shares an edge with a triangle in
$\mathcal F$ and has a different third vertex. Let $Q$ be such a triangle. For each of
its three edges $e$ there is at most one triangle $T\in\mathcal F$ containing
$e$. Let $w$ be the remaining point of $Q$. For each of the three possible
intersection points $v\in T$, the edge $vw$ belongs to at most one triangle
$T'\in\mathcal F$. Hence at most nine generating pairs can produce $Q$, proving the bound.
\end{proof}

We next use \Cref{lem:ultra-mixing} to find edges that belong to triangles in
$\mathcal F$ and form bad triangles with many distinct labels. We bound the number of
such edges in terms of the triangle-degrees.

\begin{lemma}\label{lem:ultra-bases}
Let $\mathcal F$ be a family of edge-disjoint bad triangles and $V_0$ be a set of labels
with $d_v\ge D_0\ge 7$ for every $v\in V_0$.
There is a set $E$ of distinct edges of triangles in $\mathcal F$ such that
\[
 |E|\ge\frac16\sum_{v\in V_0}d_v,
\]
and every $e\in E$ has at least $D_0/7$ distinct labels $w$ for which
$e\cup\{w\}$ is bad. Moreover, the graph $([n],E)$ has maximum degree
at most $2\max_v d_v$.
\end{lemma}
\begin{proof}
For each $v\in V_0$ we arrange its $d_v$ triangles in non-decreasing order of the length of their longest edge,
breaking ties arbitrarily. The last $\lceil d_v/2\rceil$ triangles have at least
$\lfloor d_v/2\rfloor$ earlier triangles to which
\Cref{lem:ultra-mixing} applies. For each fixed triangle in the latter half, the earlier
triangles have disjoint labels outside $v$, so they supply distinct third labels $w$.
One of the three edges of this fixed triangle therefore has at least
$\lfloor d_v/2\rfloor/3\ge d_v/7\ge D_0/7$ such labels that can form bad triangles with it.

For each $v\in V_0$ we select one such edge from each triangle in
the latter half. This gives at least
$\frac12\sum_{v\in V_0}d_v$ selections. Each selected edge belongs to a unique
triangle in $\mathcal F$, so we select it at most three times, once for each label
of this triangle. This gives at least
$\frac16\sum_{v\in V_0}d_v$ distinct selected edges, proving the stated bound. Finally,
exactly $2d_v$ edges of triangles in $\mathcal F$ are incident on $v$, two from each
triangle containing $v$.
\end{proof}

Next, suppose that no label belongs to too many triangles in $\mathcal F$.
To estimate the probability of sampling a bad triangle obtained from
a generating pair, we bound how many of these triangles can contain
a given label or a given pair of labels.

\begin{lemma}\label{lem:ultra-mixed-degrees}
Let $\mathcal F$ be a family of $m$ edge-disjoint bad triangles, and suppose that
each label belongs to at most $D$ triangles in $\mathcal F$. Let
$\Sigma_2=\sum_v d_v^2$. There is a set $\mathcal Q$
of distinct bad triangles of $d$ such that
\[
 |\mathcal Q|\ge\frac{\Sigma_2-3m}{18},\qquad
 \max_x|\{Q\in\mathcal Q:x\in Q\}|\le3D^2,\qquad
 \max_{xy}|\{Q\in\mathcal Q:x,y\in Q\}|\le5D.
\]
\end{lemma}
\begin{proof}
Two distinct triangles in $\mathcal F$ share at most one label. There are therefore
$\sum_v\binom{d_v}{2}=\frac 12 \sum_v d_v^2-\frac 12\sum_v d_v = (\Sigma_2-3m)/2$ intersecting pairs.
By \Cref{lem:ultra-mixing} each pair creates another bad triangle. We choose one such
triangle per generating pair and let $\mathcal Q$ be the set of chosen triangles. The
multiplicity bound of nine in the proof of \Cref{cor:ultra-mixed-count} gives the first
inequality.

If a triangle in $\mathcal Q$ contains $x$, one of the two triangles that generated it
contains $x$. There are at most $D$ choices for this triangle in $\mathcal F$, and each
intersects at most $3D$ other triangles in $\mathcal F$. Hence at most $3D^2$ triangles
in $\mathcal Q$ contain $x$.

Next, let $xy$ be an edge. At most one triangle in $\mathcal F$ contains
both $x$ and $y$, and it intersects at most $3D$ other triangles in $\mathcal F$.
In any other generating pair producing a triangle containing $xy$, the two
triangles contain $x$ and $y$ separately and intersect at some $v\notin\{x,y\}$.
Since $x$ belongs to at most $D$ triangles in $\mathcal F$, there are at most
$2D$ choices for $v$. The edges $xv$ and $yv$ uniquely determine the two triangles.
Hence at most $5D$ triangles in $\mathcal Q$ contain $xy$.
\end{proof}

\subsection{The ultrametric tester and its soundness}
In the graph formed by the triangles of $\mathcal F$, the degree of each label is twice
its triangle-degree. We distinguish three cases according to how many triangles contain
a label of high triangle-degree and how many of the remaining triangles contain a label
of intermediate triangle-degree. The tester uses the same sampling procedure in all
three cases.

\begin{figure}[!t]
 \centering
 \includegraphics[width=.96\linewidth]{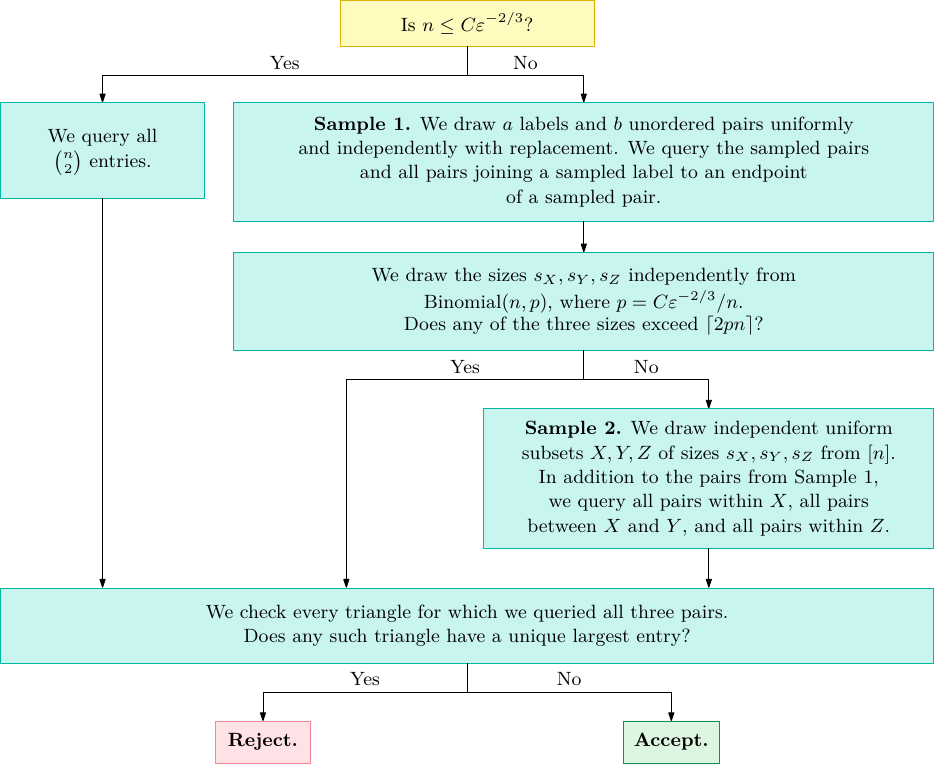}
 \caption{The flowchart shows how the ultrametric tester works. If any of the three
 sizes exceeds $\lceil 2pn\rceil$, we use only the pairs from Sample~1. We check every
 triangle for which we queried all three pairs. On an $\eps$-far input we find a bad
 triangle with probability at least $2/3$.}
 \label{fig:ultra-tester}
\end{figure}

The tester is shown in \Cref{fig:ultra-tester}. We specify $a,b,p$ and the constant $C$ at the end of the analysis.
For $n\le C\eps^{-2/3}$ we query all pairs. Otherwise we choose the pairs to be queried as follows.

\par\penalty0\relax
\ifdim\dimexpr\pagegoal-\pagetotal\relax<11\baselineskip\newpage\fi
\noindent\textbf{Sample 1.} We draw $a$ labels and $b$ unordered pairs uniformly and
independently with replacement. We query the sampled pairs and the pairs joining their
endpoints to the sampled labels.

\noindent\textbf{Sample 2.} We independently draw three sizes $s_X,s_Y,s_Z$ from $\operatorname{Binomial}(n,p)$.
If any of them exceeds $\lceil 2pn\rceil$, we skip Sample~2 and use only the pairs from Sample~1.
Otherwise, we draw independent uniform subsets $X,Y,Z$ of $[n]$ of these sizes.
In addition to the pairs from Sample~1, we query all pairs within $X$, all pairs between
$X$ and $Y$, and all pairs within $Z$.

We choose all pairs before reading any entry and query each pair of distinct labels at most once.
We \textbf{reject} if we find a bad triangle for which we queried all three pairs and \textbf{accept} otherwise.

\begin{proof}[Proof of \Cref{thm:ultrametric-tester}]
An ultrametric array has no bad triangle and is always accepted. For $n\le C\eps^{-2/3}$
we check every triangle. Suppose $n>C\eps^{-2/3}$ and $d$ is $\eps$-far.
By \Cref{cor:ultra-packing}, $d$ contains a family $\mathcal F$ of $m\ge\eps n^2/48$ edge-disjoint bad triangles.
We first analyze the experiment without the cutoff, so each label belongs to each of $X,Y,Z$
independently with probability $p$. Let $H\ge L\ge7$ be thresholds for the triangle-degrees.

\noindent\textbf{Case 1. Labels of high triangle-degree cover
at least $m/4$ triangles in $\mathcal F$.}
Let $\mathcal F_H$ consist of the triangles of $\mathcal F$ containing
at least one label $v$ with $d_v\ge H$. Clearly,
\[
 \sum_{v:d_v\ge H}d_v\ge |\mathcal F_H|\ge m/4.
\]
By \Cref{lem:ultra-bases}, there are at least $m/24$ edges, each creating a bad triangle with
at least $H/7$ distinct labels. A uniformly
sampled edge belongs to this set with probability at least
$c_1\eps$, for an absolute constant $c_1>0$.
The $b$ independent edge samples therefore miss this set with
probability at most $(1-c_1\eps)^b\le e^{-c_1\eps b}$.

If we sample such an edge, let $e$ be the first one sampled. The probability
that none of the $a$ independently sampled labels forms a bad triangle
with $e$ is at most $(1-H/(7n))^a\le e^{-aH/(7n)}$.
The tester queries $e$ and the edges joining its endpoints to
every sampled label. Its probability of failing to detect a bad
triangle is therefore at most
\begin{equation}\label{eq:ultra-high-failure}
  e^{-c_1\eps b}+e^{-aH/(7n)}.
\end{equation}

Suppose Case 1 does not apply. Deleting $\mathcal F_H$ from $\mathcal F$ leaves a family $\mathcal F'$ of size
$m'\ge3m/4$ and maximum triangle-degree less than $H$. Let $d'_v$ be the triangle-degree of $v$ in $\mathcal F'$
and let $\mathcal F'_L$ consist of its triangles containing at least one label $v$ with $d'_v\ge L$.

\noindent\textbf{Case 2a. Labels of intermediate triangle-degree cover at least $m'/4$ triangles in $\mathcal F'$.}
Here $|\mathcal F'_L|\ge m'/4$, so
\[
 \sum_{v:d'_v\ge L}d'_v\ge |\mathcal F'_L|\ge m'/4.
\]
By \Cref{lem:ultra-bases}, there is a set $E$ of at least
$m'/24\ge c_2\eps n^2$ edges, for an absolute constant $c_2>0$. Each edge has at least $L/7$ possible
third labels with which it can form a bad triangle. Querying all pairs inside $X$ and
between $X$ and $Y$ tests every triangle with an edge in $X$ and a third label in $Y$.
Let $X_E$ be the number of edges of $E$ contained in $X$.
Let $I_e=\mathbf1_{\{e\subseteq X\}}$. Then $\mu_E:=\E[X_E]=|E|p^2$. To bound the
variance of $X_E$, we need to account for pairs of edges sharing a label.
Each vertex has degree at most $2H$ in $([n],E)$, so there
are at most $4H|E|$ ordered pairs of distinct edges sharing a label.
Both edges of such a pair lie in $X$ with probability $p^3$.
Two label-disjoint edges are sampled independently, so both are sampled with probability $p^4$. Hence,
\[\begin{array}{rl}
     \operatorname{Var}(X_E)& =\E[X^2_E]-(\E[X_E])^2 \\
    &= \mu_E
    +\displaystyle\sum_{\substack{e,f\in E\\e\ne f}}\E[I_eI_f]-\mu^2_E\\
    & \le\mu_E+ 4H|E|p^3.
\end{array}\]
Therefore, by Chebyshev's inequality,
\[
\begin{aligned}
 \Pr(X_E=0)&\le\Pr(|X_E-\mu_E|\ge\mu_E)\le \frac{\operatorname{Var}(X_E)}{\mu^2_E}\\
 &\le \frac{1}{|E|p^2}+\frac{4H}{|E|p}
 \le \frac{1}{c_2\eps n^2p^2}+\frac{4H}{c_2\eps n^2p}.
\end{aligned}
\]

Suppose $X$ contains an edge of $E$. We choose one such edge $e$ using only $X$.
Since $Y$ is independent of $X$, the probability that $Y$ contains none of the possible third labels for $e$ is
at most $(1-p)^{L/7}\le e^{-pL/7}$. Combining the two estimates gives the following bound in Case~2a.
\begin{align}\label{eq:ultra-middle-failure}
 \Pr(\text{no bad triangle detected})
    & \le \frac{1}{|E|p^2}
     +\frac{4H}{|E|p}
     +e^{-pL/7}\notag\\
     & \le \frac{1}{c_2 \eps n^2 p^2}
     +\frac{4H}{c_2 \eps n^2 p}
     +e^{-pL/7}.
\end{align}

\noindent\textbf{Case 2b. More than $3m'/4$ triangles in $\mathcal F'$ contain only labels of low triangle-degree.}
Suppose neither of the first two cases applies. Removing
$\mathcal F'_L$ from $\mathcal F'$ leaves at least $3m'/4$ triangles. Write
$\mathcal F^{\prime\prime}=\mathcal F^\prime\setminus\mathcal F'_L$. Let
$m'':=|\mathcal F''|$. Then
\[
 m''\ge\frac34m'\ge\frac9{16}m\ge c_*\eps n^2
\]
for an absolute constant $c_*>0$. The maximum triangle-degree $D$ in $\mathcal F''$ is less than $L$.
For $m''<n$ we count the triangles of $\mathcal F''$ contained in $Z$.
For $m''\ge n$, many pairs of triangles in $\mathcal F''$ share a label.
We use \Cref{lem:ultra-mixed-degrees} to count the distinct bad triangles
obtained from these pairs and estimate the probability that $Z$ contains one of them.

Suppose that $m''<n$. Let $Z_0$ be the number of triangles of
$\mathcal F''$ contained in $Z$, so
$\mu_0:=\E[Z_0]=m''p^3$. Distinct triangles in $\mathcal F''$ share at most
one label. Writing $d''_v$ for the triangle-degrees in $\mathcal F''$, the
number of ordered intersecting pairs of triangles is at most
$\sum_v d''_v(d''_v-1)\le(D-1)\sum_v d''_v\le3m''D$. Each such pair has all five labels in
$Z$ with probability $p^5$. Label-disjoint triangles are sampled independently. Chebyshev's inequality gives
\begin{equation}\label{eq:ultra-small-failure}
 \Pr(Z_0=0)
 \le\frac{\operatorname{Var}(Z_0)}{\mu_0^2}
 \le\frac1{m''p^3}+\frac{3D}{m''p}
 \le \frac1{c_* \eps n^2p^3}+\frac{3L}{c_* \eps n^2p}.
\end{equation}

Suppose now that $m''\ge n$. By Cauchy--Schwarz,
\[
 \Sigma_2:=\sum_v(d''_v)^2\ge\frac{(\sum_v d''_v)^2}{n}=\frac{9(m'')^2}{n}.
\]

Applying \Cref{lem:ultra-mixed-degrees} to $\mathcal F''$ gives a
family $\mathcal Q$ of distinct bad triangles satisfying
\[
 q:=|\mathcal Q|\ge\frac{\Sigma_2-3m''}{18}
 \ge\frac{(m'')^2}{3n}\ge c_3\eps^2n^3,\qquad c_3=c_*^2/3.
\]
Here $m''\ge n$ ensures that $3m''\le3(m'')^2/n$, which justifies the
second inequality. Each label belongs to at most $3D^2$ triangles of
$\mathcal Q$, and each edge belongs to at most $5D$ of them.

Let $Z_1$ be the number of triangles of $\mathcal Q$ contained in $Z$, so
$\mu_1=\E[Z_1]=qp^3$. There are at most $9qD^2$ ordered pairs
of triangles sharing exactly one label, and at most $15qD$ sharing
an edge. Their unions have five and four labels, respectively.
Label-disjoint triangles are sampled independently of each other. Therefore,
\[
 \operatorname{Var}(Z_1)\le\mu_1+9qD^2p^5+15qDp^4.
\]
Using $D<L$ and Chebyshev's inequality, we obtain
\begin{equation}\label{eq:ultra-q-failure}
 \Pr(Z_1=0)
 \le\frac1{qp^3}+\frac{9D^2}{qp}+\frac{15D}{qp^2}
\le \frac{1}{c_3\eps^2n^3p^3}+\frac{9L^2}{c_3\eps^2n^3p}+\frac{15L}{c_3\eps^2n^3p^2}.
\end{equation}

In either case, the tester queries all three entries of every triangle in $Z$.

\noindent\textbf{Choosing the parameters.}
To bound the probability in \cref{eq:ultra-high-failure},
$\eps b$ and $aH/n$ should be large enough. In \cref{eq:ultra-middle-failure}, we require $pL$
to be large enough and both $1/(\eps n^2p^2)$ and $H/(\eps n^2p)$ to be small enough.
In \cref{eq:ultra-q-failure}, the term $1/(\eps^2n^3p^3)$ suggests sampling on
the scale $np=\eps^{-2/3}$. For sufficiently large absolute constants $A,B,C$, we set
\[
 \begin{gathered}
    a=\lceil A\eps^{-1/3}\rceil,\qquad
    b=\lceil B\eps^{-1}\rceil,\qquad
    p=\frac{C\eps^{-2/3}}n,\\
 H=\eps^{1/3}n,\qquad L=\eps^{2/3}n.
 \end{gathered}
\]

For $n\le C \eps^{-2/3}$, the tester queries the entire array. Otherwise,
$p<1$ and $H\ge L>C$. From
\cref{eq:ultra-high-failure,eq:ultra-middle-failure,eq:ultra-small-failure,eq:ultra-q-failure}
the failure probability before the cutoff is bounded by
\[
 \begin{aligned}
 \max\biggl\{& e^{-c_1B}+e^{-A/7},\quad
 \frac{\eps^{1/3}}{c_2C^2}+\frac4{c_2C}+e^{-C/7},\\
 &\frac1{c_*^2C^3}+\frac{3\eps^{1/3}}{c_*C},\quad
 \frac1{c_3C^3}+\frac9{c_3C}+\frac{15}{c_3C^2}\biggr\}.
 \end{aligned}
\]
For $m''<n$, we used $c_*\eps n^2\le m''<n$, hence $n<1/(c_*\eps)$. The preceding counts allow us to take
\[
c_1=\frac{1}{576},\qquad
c_2=\frac{1}{1536},\qquad
c_*=\frac{3}{256},\qquad
c_3=\frac{c_*^2}{3}.
\]
Since $0<\eps\le1$, we can fix $A,B,C$ so that all four failure bounds are at most
$1/10$. The experiment without the cutoff therefore
detects a bad triangle with probability at least $9/10$.

\noindent\textbf{Sample-size cutoff and query complexity.}
Each of the three proposed sample sizes has expectation $pn=C\eps^{-2/3}$.
Chebyshev's inequality along with the union bound gives
\[
 \Pr\bigl(\max\{s_X,s_Y,s_Z\}>\lceil2pn\rceil\bigr)
 \le\frac{3}{np}\le\frac{3}{C}.
\]
For $C\ge60$, the cutoff increases the failure probability by at most $1/20$, so the
rejection probability on a far input is at least $9/10-1/20=17/20>2/3$.

The tester makes at most $b+2ab=O(\eps^{-4/3})$ queries in Sample~1 and
$O((pn)^2)=O(\eps^{-4/3})$ queries in Sample~2.
For $n\le C\eps^{-2/3}$ we query all $\binom n2=O(\eps^{-4/3})$ pairs.
Since we query each pair at most once, the query complexity is $O(\min\{n^2,\eps^{-4/3}\})$.

The number of distinct sampled labels is at most $2b+a+3\lceil2pn\rceil=O(\eps^{-1})$, and at most $n$.
When we query the entire array, $n\le C\eps^{-2/3}\le C\eps^{-1}$, so the sample
complexity is $O(\min\{n,\eps^{-1}\})$.
Finally, every query is planned before any entry is read, so the tester is nonadaptive.
\end{proof}

\section{Testing Tree Metrics}\label{sec:TreeMetric}
Let $W=[n]$ be the set of labeled points and let $d:W\times W\to\mathbb R_{\ge0}$ be a strict metric.

\begin{definition}\label{def:TreeMetric}
A strict metric $d$ is a \defi{tree metric} if a tree $T$ with positive edge lengths
admits an injection $\phi:W\to V(T)$ with $d(i,j)=d_T(\phi(i),\phi(j))$ for all
$i,j\in W$.
\end{definition}

\noindent Equivalently, by the four-point characterization~\cite{Buneman74}, $d$ is a
tree metric if and only if for any four distinct labels $i,j,k,l\in[n]$, the maximum
appears at least twice among the matching sums
\[d(i,j)+d(k,l),\, d(i,k)+d(j,l),\, d(i,l)+d(j,k).\]

\treetester*

Our tester has two branches. The \defi{ultrametric branch} tests the
Farris transform of $d$ for ultrametricity. We show how to obtain a tree
pseudometric from a repair of the transformed array without increasing
the number of changed entries. Several labels may then occupy the same vertex.

The \defi{collision branch} looks for two distinct labels that the queried
distances would force to coincide in any tree realizing these distances.
If $d$ is $\eps$-far from every strict tree metric but the transformed array
can be repaired by changing few entries, we show that this branch finds
a four-point violation with probability at least $2/3$.

\par\penalty0\relax
\ifdim\dimexpr\pagegoal-\pagetotal\relax<9\baselineskip\newpage\fi
\subsection{Lifting an ultrametric repair to a tree pseudometric}
\noindent\textbf{Ultrametric branch.}
\begin{enumerate}
    \item We fix a root $o\in [n]$ and let $U$ be the Farris transform of $d$ at $o$
    on $V=W\setminus\{o\}$.
    \item We run the ultrametric tester on $U$ with parameter $c\eps$, where $c=1/100$.
    For each queried pair $xy$, we compute $U_{xy}=d(x,y)-d(x,o)-d(o,y)$.
    We \textbf{reject} if the tester finds a bad triangle in $U$.
\end{enumerate}

\noindent As in \Cref{sec:gromov}, write $a_i=d(o,i)$ and let $g_{ij}$ be
the Gromov product of $i,j$ at $o$, so $U_{ij}=-2g_{ij}$ for distinct
$i,j\in V$. We set $U_{ii}=0$.

\begin{proposition}\label{prop:Uismetric}
  For distinct $i,j\ne o$, we have $0\le g_{ij}\le\min\{a_i,a_j\}$.
\end{proposition}
\begin{proof}
The triangle inequalities $|a_i-a_j|\le d(i,j)\le a_i+a_j$ give both bounds.
\end{proof}

\begin{proposition}\label{prop:Uisultrametric}
   If $d$ is a tree metric, then $U_{ij}\le\max\{U_{ik},U_{jk}\}$ for all distinct $i,j,k\ne o$.
\end{proposition}
\begin{proof}

For the quadruple $\{o,i,j,k\}$, the four-point condition for tree metrics gives
\[
 d(i,j)+d(o,k) \le \max\{d(i,o)+d(j,k), d(j,o)+d(i,k)\}.
\]
Subtracting $a_i+a_j+a_k$ from each of the three sums gives $U_{ij}\le\max\{U_{ik},U_{jk}\}$.
\end{proof}

Suppose there exists an ultrametric array $U^\prime$ on $V$ differing from $U$ on at
most $c\eps\binom{n-1}{2}$ pairs. We want to turn this repair of $U$ into a tree
pseudometric $d^\prime$ without changing any additional distances. We keep the distances
from the root and set the diagonal to zero. For distinct $i,j\in V$, let
$q_{ij}=\max(0,-U^\prime_{ij}/2)$ and $h_{ij}=\min(a_i,a_j,q_{ij})$. The ultrametric
inequality for $U^\prime$ gives $q_{ij}\ge\min(q_{ik},q_{jk})$. Hence
$\min(h_{ik},h_{jk})$ is bounded by each of $a_i,a_j,q_{ij}$ and therefore by $h_{ij}$.
We extend the definition by $a_o=0$, $h_{oi}=h_{io}=0$ and $h_{ii}=a_i$.

For every pair we define $d'(i,j)=a_i+a_j-2h_{ij}$.
On unchanged pairs \Cref{prop:Uismetric} gives $h_{ij}=g_{ij}$ and
$d^\prime(i,j)=d(i,j)$. Since $0\le h_{ij}\le\min\{a_i,a_j\}$, we have
$|a_i-a_j|\le d^\prime(i,j)\le a_i+a_j$. If $a_i=a_j=h_{ij}$ for distinct labels $i,j$,
the two labels have distance zero.

\begin{proposition}\label{prop:lift-repair}
    The function $d'$ is a tree pseudometric.
\end{proposition}
\begin{proof}
By construction, $d'$ is symmetric and nonnegative and has zero diagonal.
We show that $d'$ satisfies the triangle inequality.
Since $h_{ik},h_{jk}\le a_k$, the inequality for $h$ proved above gives
$h_{ij}\ge \min\{h_{ik}, h_{jk}\} \ge h_{ik}+h_{jk}-a_k$. Multiplying both sides by $-2$
and then adding $a_i+a_j$ gives $d'(i,j)\le d'(i,k)+d'(j,k)$.

Next, we shall prove that $d'$ satisfies the four-point condition for tree metrics.
Consider distinct $i,j,k,\ell \in [n]$. Let $H=a_i+a_j+a_k+a_\ell$. The three sums are
\[ \begin{array}{rll}
    P_1 &= d'(i,k) + d'(j,\ell)&= H -2h_{ik}-2h_{j,\ell} \\
    P_2 &=  d'(i,j)+d'(k,\ell)&= H-2h_{ij}-2h_{k,\ell}\\
    P_3&= d'(i,\ell)+d'(j,k)&= H-2h_{i,\ell}-2h_{j,k}.
\end{array}
 \]
We may label the four points so that $h_{ij}$ is largest. For $z\in\{k,\ell\}$ we have
$h_{iz}\ge\min(h_{ij},h_{jz})=h_{jz}$, and interchanging $i,j$ gives equality. Put
$a=h_{ik}=h_{jk}$ and $b=h_{i\ell}=h_{j\ell}$. Then $h_{ij}\ge\max(a,b)$ and
$h_{k\ell}\ge\min(a,b)$, so $h_{ij}+h_{k\ell}\ge a+b$. Thus $P_1=P_3\ge P_2$.
Identifying points at distance zero gives a metric satisfying the four-point condition.
Its tree realization, composed with the quotient map, realizes the pseudometric.
\end{proof}

Consequently, if $d$ is $\eps$-far from every tree pseudometric,
then $U$ is $\eps$-far from the ultrametric arrays. Indeed, any repair
of $U$ gives a tree pseudometric by the same construction, changing at most one
distance for each changed array entry, and
$\binom{n-1}{2}\le\binom n2$. The ultrametric branch alone tests
for a tree pseudometric using $O(\eps^{-4/3})$ queries on $O(\eps^{-1})$
labels. For the strict target we still have to separate coincident labels.

\subsection{Separating coincident labels}
Let $(T',\phi)$ realize $d'$. Several points may occupy the same vertex, which we then
call a \defi{collision vertex}. We bound the number of additional entries we need to
change to separate these points, then show how a large repair cost supplies four-point
violations in $d$.

At each collision vertex $t$ we move all but one label towards the component of $T'-t$ containing the most labels.

Write $n_t=|\phi^{-1}(t)|$. At each collision vertex $t$, we index the components of
$T^\prime-t$ by $C_{t,i}$, with $C_{t,0}$ carrying the most labels. Let $N_t$ be its
number of labels. Let $\Delta=\{\{i,j\}\in\binom{[n]}2:d(i,j)\ne d'(i,j)\}$.

\begin{lemma}\label{lem:collisionremoval}
   There exists a tree metric $D$ that differs from $d$ on at most
   $|\Delta| + \sum_{t:n_t\ge2} (n_t -1)(n-n_t-N_t)$ pairs.
\end{lemma}
\begin{proof}
    Let $x, y$ be two distinct labels of $[n]$ mapped to $t\in T'$. Notice that
    $\{x,y\}\in \Delta$ as $d(x,y)>0$ whereas $d'(x,y)=0$. Therefore, the pair is
    already counted, regardless of the new distance between $x$ and $y$. All root
    distances in $d'$ agree with $d$. Any root distance changed by moving a label is
    included in the count below.

At each collision vertex $t$ we keep one label in place. For each other label $x$, we
subdivide the edge $e$ towards $C_{t,0}$ at a distinct offset $0<d_x<w(e)/3$ from $t$,
where $w(e)$ denotes the edge length. We attach $x$ there by a pendant edge of length
$d_x$ (see \Cref{fig:tree-separation}). For a label $z$ with $\phi(z)\in C_{t,0}$, the
distance from the new position of $x$ to the original position of $z$ is
$d_x+d_{T^\prime}(t,\phi(z))-d_x=d_{T^\prime}(t,\phi(z))$. For a label originally in any
other component it increases by $2d_x$. For each moved label $x$, we count the
$n-n_t-N_t$ pairs joining $x$ to labels originally in components other than $C_{t,0}$.
This includes labels that may themselves move.

\begin{figure}[!htb]
 \centering
 \includegraphics[width=.96\linewidth]{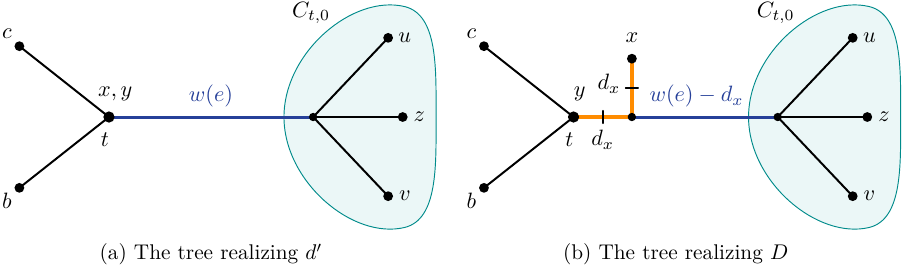}
 \caption{In (a) the labels $x$ and $y$ occupy the same vertex $t$.
 In (b) we move $x$ towards the largest component $C_{t,0}$ of $T'-t$.
 The distance from $x$ to $z$ is unchanged, whereas its distance to $b$ increases by $2d_x$.}
 \label{fig:tree-separation}
\end{figure}

    Finally, we account for the change in distance between two moved labels. Let $x$ and
    $y$ be two labels that move away from $t_1=\phi(x)$ and $t_2=\phi(y)$, respectively.
    Also assume that $\{x,y\}\notin \Delta$, so that $t_1\ne t_2$. If $y$ does not lie
    in the largest component of $T'-t_1$, then the pair $\{x,y\}$ was already counted
    above. The same holds if $t_1\notin C_{t_2,0}$. It remains to consider the case
    $t_1 \in C_{t_2,0}$ and $t_2\in C_{t_1,0}$. If $e_1$ is the edge that connects $t_1$
    to $C_{t_1,0}$ and $e_2$ is the edge that connects $t_2$ to $C_{t_2,0}$, then the
    subdivision vertices to which $x$ and $y$ attach lie on the original $t_1-t_2$ path.
    If $e_1=e_2$, the offsets of less than $w(e_1)/3$ keep the two subdivision vertices
    in their original endpoint order. The pendant lengths compensate exactly for the
    shortening of the path, so the distance is preserved.

    After subdividing the edges and moving the labels, we have created a tree with
    positive edge lengths. Also, at most one label is mapped to each vertex of the tree.
    Let the metric realized by this tree be denoted by $D$. Then the number of pairs on
    which $D$ and $d$ differ is at most
    \[
     |\Delta|+ \sum_{t\in T': n_t\ge 2} (n_t-1)(n-n_t-N_t).
    \]
\end{proof}

Denote the second term in the bound of \Cref{lem:collisionremoval} by
$W_{\rm col}=\sum_{t:n_t\ge2}(n_t-1)(n-n_t-N_t)$. Since $d'(o,x)=d(o,x)>0$ for every
$x\ne o$, no other label is mapped to $\phi(o)$.

For each collision vertex $t$, let $\mathcal M_t$ be a maximum matching of the labels in
$\phi^{-1}(t)$, of size $\lfloor n_t/2\rfloor$. The sets $\phi^{-1}(t)$ are disjoint, so
their matchings form a matching $\mathcal M=\bigcup_{t:n_t\ge2}\mathcal M_t$. Let $R_t$
denote the component of $T'-t$ containing $\phi(o)$. For $xy\in\mathcal M_t$, let
$A_{xy}$ consist of all labels $a$ mapped to components of $T'-t$ other than $R_t$ for
which $\{a,x\}\notin\Delta$ and $\{a,y\}\notin\Delta$.

We now use $W_{\rm col}$ to lower bound the number of four-point
violations in $d$.
\begin{lemma}\label{lem:matching}
  The matching $\mathcal M$ and the sets $A_{xy}$ have the following properties.
\begin{enumerate}
      \item For each $xy\in\mathcal M$ and each $a\in A_{xy}$, the quadruple
      $\{o,x,y,a\}$ violates the four-point condition for $d$.
      \item $\sum_{xy\in\mathcal{M}}|A_{xy}| \ge \frac{1}{2}W_{\rm col}-2|\Delta|$.
  \end{enumerate}
\end{lemma}
\begin{proof}
   Since $R_t$ contains at most $N_t$ labels, each pair in $\mathcal M_t$ has at least
   $n-n_t-N_t$ possible labels $a$ before we exclude the changed entries. Each pair in
   $\Delta$ excludes at most two choices of $(xy,a)$, since each of its endpoints
   belongs to at most one matching edge. Summing over all edges in $\mathcal{M}$, we get
   \[
    \begin{aligned}
      \sum_{xy\in\mathcal M}|A_{xy}| &\ge \sum_{t:n_t\ge2}\left\lfloor\frac{n_t}{2}\right\rfloor(n-n_t-N_t)-2|\Delta|\\
      &\ge \tfrac12 W_{\rm col}-2|\Delta|.
    \end{aligned}
   \]

   Next, let $xy\in\mathcal M_t$ and $a\in A_{xy}$. We have
   $d'(o,x)= d(o,x)= d'(o,y) = d(o,y) =A$. Also, $d'(a,x)=d'(a,y)=d(a,x)=d(a,y)=B$, as
   $\{a,x\}\notin \Delta$ and $\{a,y\}\notin \Delta$. Observe that $t$ lies on the path
   from $\phi(o)$ to $\phi(a)$ in $T'$. Therefore,
   $d(o,a)=d'(o,a)= d'(o,x)+ d'(x,a)= d'(o,y)+d'(y,a)=A+B$. The three matching sums are
   \[
    \begin{aligned}
      d(o,x)+d(a,y)=d(o,y)+d(a,x)&=A+B,\\
      d(o,a)+d(x,y)&=A+B+d(x,y).
    \end{aligned}
   \]
   Since $d(x,y)>0$, we have a unique maximum among the three sums, which is a violation.
\end{proof}

\subsection{Detecting four-point violations with a shared sample}

\begin{figure}[!htb]
 \centering
 \includegraphics[width=.96\linewidth]{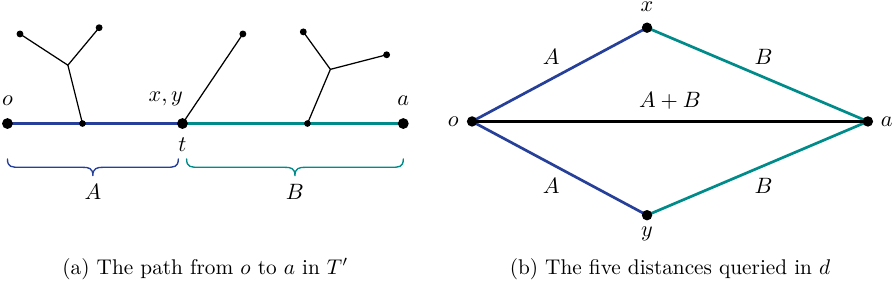}
 \caption{In (a) the labels $x$ and $y$ coincide on the path from $o$ to $a$.
 If the five distances in (b) agree with $d'$, then two matching sums equal $A+B$
 and the third is $A+B+d(x,y)$. Since $d(x,y)>0$, the tester detects a four-point
 violation without querying $d(x,y)$.}
 \label{fig:tree-five-distances}
\end{figure}

By \Cref{lem:matching}, it suffices to sample a pair $xy\in\mathcal M$
and a label $a\in A_{xy}$. The tester need not know $\mathcal M$ or the sets $A_{xy}$.
Strictness guarantees $d(x,y)>0$ without a query, so the five distances in
\Cref{fig:tree-five-distances} suffice. We sample a label $a$ and query
the distance $d(o,a)$ and the distances from $a$ and $o$ to a set $X$ of labels. To
limit the total number of labels sampled over all trials,
we first choose a random set $L$ and draw every $X$ from $L$.
Two trials can therefore succeed on the same pair more often than
they would with independent samples from $[n]$. We account for this
dependence in the variance calculation below.

A pair $xy\in\mathcal M$ may give a violation with as many as
$n-3$ different choices of $a$. Conversely, for a fixed label $a$,
how many pairs $xy$ can satisfy $a\in A_{xy}$? The vertices carrying
these pairs all lie on the path from $\phi(o)$ to $\phi(a)$ in $T'$.

\begin{lemma}\label{lem:treeancestors}
Let $M=\sum_{xy\in\mathcal M}|A_{xy}|$ and let $D_a$ be the number of
pairs $xy\in\mathcal M$ for which $a\in A_{xy}$. Then
$D_a^2\le M+3|\Delta|$ for every $a\in[n]$.
\end{lemma}
\begin{proof}
We root $T'$ at $\phi(o)$. For each collision vertex $t$, let
$w_t=|\mathcal M_t|=\lfloor n_t/2\rfloor$ and let $d_t$ be the number
of labels mapped to strict descendants of $t$. Before we exclude
the pairs in $\Delta$ in the definition of $A_{xy}$, there are
$\sum_t w_t d_t$ choices of $xy$ and $a$. Each entry in $\Delta$
excludes at most two such choices. Hence
\[
 \sum_t w_t d_t\le M+2|\Delta|.
\]

Let $P_a$ be the set of collision vertices that are strict ancestors
of $\phi(a)$. If $a\in A_{xy}$ and $xy\in\mathcal M_t$, then
$t\in P_a$. Writing $t\prec u$ if $t$ is a strict ancestor of $u$,
we have
\[
 D_a^2\le\left(\sum_{t\in P_a}w_t\right)^2
 =\sum_{t\in P_a}w_t^2+
   2\sum_{\substack{t,u\in P_a\\t\prec u}}w_tw_u .
\]
Since $d$ is a strict metric, all $\binom{n_t}{2}$ pairs of labels
mapped to $t$ belong to $\Delta$. This bounds the first sum by
$|\Delta|$, as $w_t^2\le\binom{n_t}{2}$. For the second sum, observe
that all $n_u\ge2w_u$ labels mapped to $u$ are counted in $d_t$
whenever $t\prec u$. This bounds the second term by
$\sum_t w_td_t\le M+2|\Delta|$, as required.
\end{proof}

\begin{figure}[H]
 \centering
 \includegraphics[width=.89\linewidth]{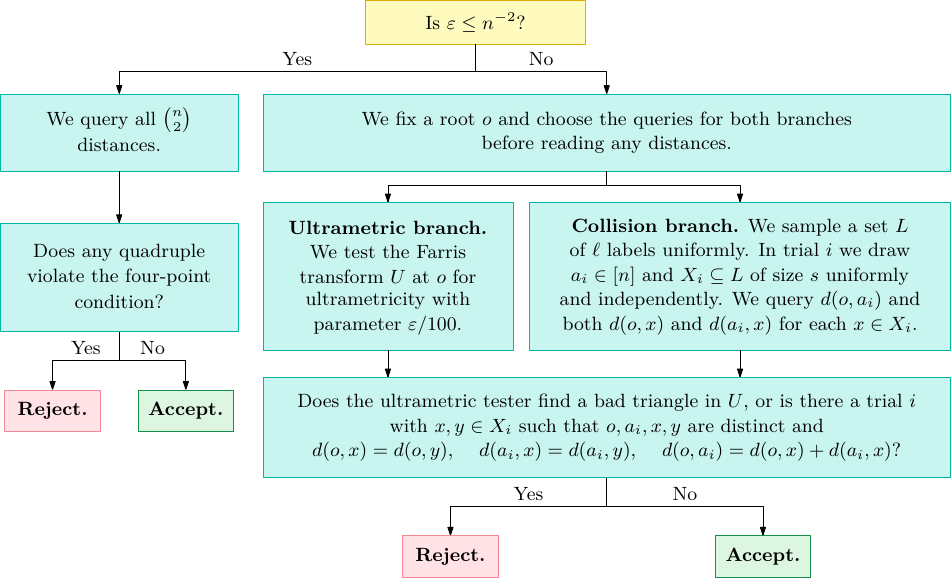}
 \caption{The flowchart shows how the strict tree-metric tester works for $n\ge4$. For
 $\eps>n^{-2}$ we choose the queries for both branches in advance. The $R$ trials share
 the same set $L$. Conditional on $L$, we draw the pairs $(a_i,X_i)$ independently.}
 \label{fig:tree-tester}
\end{figure}

\enlargethispage{\baselineskip}
\noindent\textbf{Tree metric tester.}
For $n\le3$ we \textbf{accept} since every strict metric on at most three points
satisfies the four-point condition. Otherwise we fix a root
$o\in[n]$. Let $C$ be a sufficiently large absolute constant and put
\[
 \ell=\min\{n,\lceil C\sqrt{n/\eps}\rceil\},\qquad
 s=\min\{n,\lceil\sqrt n\,\eps^{-1/4}\rceil\},\qquad
 R=\lceil C/\sqrt\eps\rceil .
\]
The tester is shown in \Cref{fig:tree-tester}. Since $0<\eps\le1$ and $C\ge1$, we have $s\le\ell$.
We choose all samples and queried pairs before reading any distances. We query only
pairs of distinct labels, each at most once.

\par\penalty0\relax
\ifdim\dimexpr\pagegoal-\pagetotal\relax<39\baselineskip\newpage\fi

\noindent The test ends as soon as we \textbf{accept} or \textbf{reject}.
\begin{enumerate}
\setlength{\itemsep}{1pt}\setlength{\parsep}{0pt}
\item If $\eps\le n^{-2}$, we query all distances. We \textbf{reject} if any quadruple
violates the four-point condition and \textbf{accept} otherwise.
\item We run the ultrametric branch with root $o$ and \textbf{reject} if it finds a bad triangle in $U$.
\item In the collision branch we sample a uniform subset $L$ of $\ell$ labels from $[n]$.
Conditional on $L$, the $R$ trials are independent. In each trial we proceed as follows.
\begin{enumerate}
\setlength{\itemsep}{1pt}\setlength{\parsep}{0pt}
 \item We sample a label $a$ uniformly from $[n]$ and, independently,
 a uniform subset $X$ of $s$ labels from $L$.
 \item We query $d(o,a)$ and both $d(o,x)$ and $d(a,x)$ for each $x\in X$.
 \item We \textbf{reject} if there exist $x,y\in X$ such that $o,a,x,y$ are
 distinct and
 \[
 d(o,x)=d(o,y),\qquad d(a,x)=d(a,y),\qquad
 d(o,a)=d(o,x)+d(a,x).
 \]
\end{enumerate}
\item We \textbf{accept} if the ultrametric test and all $R$ trials have passed.
\end{enumerate}

\begin{proof}[Proof of \Cref{sec3:thm:main}]
\noindent\textbf{Completeness.}
If the input is a tree metric, \Cref{prop:Uisultrametric} ensures
that the ultrametric branch does not reject. The three equalities checked
in the collision branch imply a four-point violation since
$d(x,y)>0$, so the tester always accepts a tree metric.

\noindent\textbf{Number of four-point violations.}
Suppose $d$ is $\eps$-far from $\cH_0$. If $\eps\le n^{-2}$, the tester
rejects in Step~1. Suppose $\eps>n^{-2}$. If $U$ is $c\eps$-far
from satisfying the ultrametric inequality, the ultrametric branch rejects
with probability at least $2/3$. Otherwise \Cref{prop:lift-repair} gives a tree pseudometric
$d'$ with $|\Delta|\le c\eps\binom n2$. By \Cref{lem:collisionremoval},
$W_{\rm col}\ge\eps\binom n2-|\Delta|$. With $c=1/100$, \Cref{lem:matching} gives
\[
 M\ge\tfrac12 W_{\rm col}-2|\Delta|
 \ge\tfrac{1-5c}{2}\eps\binom n2\ge\eps n^2/10.
\]
By \Cref{lem:treeancestors}, $D_a\le2\sqrt M$ for every $a$.

\noindent\textbf{Probability of sampling a violation.}
Let $a_i,X_i$ denote the label and set sampled in the $i$th trial.
Let $Z_i$ be the number of pairs $xy\in\mathcal M$ with
$a_i\in A_{xy}$ and $x,y\in X_i$, and let $Z=\sum_{i=1}^R Z_i$. If $Z>0$, then
the three equalities in Step~3(c) hold in some trial, as shown in the proof of
\Cref{lem:matching}, so the tester rejects. Write
\[
 h=\frac{\binom s2}{\binom n2},\qquad
 p=\frac{\binom\ell2}{\binom n2}.
\]
For a single trial, $X_i$ is a uniform subset of $[n]$ of size $s$
and is independent of $a_i$. Hence $\E Z_i=hM/n$. Since the pairs
of $\mathcal M$ are disjoint, the probability that $X_i$ contains
two specified distinct pairs is $\binom{s}{4}/\binom n4\le h^2$. Conditioning on $a_i$
and using $\sum_a D_a=M$, we obtain
\begin{equation}\label{eq:tree-trial-success}
 \E Z_i^2\le\frac{hM}n+\frac{h^2}n\sum_a D_a(D_a-1)
 \le\frac{hM}n+\frac{2h^2 M^{3/2}}n .
\end{equation}

It remains to bound the dependence between two trials due to the
choice of $L$. The number of choices of $xy\in\mathcal M$ and $a\in A_{xy}$
with $x,y\in L$ is
\[
 M_L=\sum_{\substack{xy\in\mathcal M\\x,y\in L}}|A_{xy}|.
\]
For any pair contained in $L$, the probability that we sample it
in $X_i$ is $h/p$, so $\E[Z_i\mid L]=hM_L/(np)$. Since the trials
are independent given $L$, for $i\ne j$ we have
\[
 \operatorname{Cov}(Z_i,Z_j)
 =\operatorname{Var}\bigl(\E[Z_i\mid L]\bigr)
 =\frac{h^2}{n^2p^2}\operatorname{Var}(M_L).
\]
Since the pairs of $\mathcal M$ are disjoint, $L$ contains two specified
pairs with probability $\binom{\ell}{4}/\binom n4\le p^2$.
The corresponding indicators have nonpositive covariance, so
\[
 \operatorname{Var}(M_L)
 \le p(1-p)\sum_{xy\in\mathcal M}|A_{xy}|^2
 \le p(1-p)nM .
\]
Together with \eqref{eq:tree-trial-success} and $\E Z=RhM/n$, this gives
\begin{equation}\label{eq:tree-trials}
 \Pr(Z=0)\le\frac{\operatorname{Var}(Z)}{(\E Z)^2}
 \le\frac{n}{RhM}+\frac{2n}{R\sqrt M}
       +\left(\frac1p-1\right)\frac nM .
\end{equation}
Since $\eps>n^{-2}$ in the sampling regime, $s\ge\sqrt n\,\eps^{-1/4}$ and
$h\ge s^2/(2n^2)\ge1/(2n\sqrt\eps)$. The first two terms are
therefore at most $20/C$ and $2\sqrt{10}/C$, respectively. If
$\ell=n$, the last term is zero. Otherwise
$p\ge\ell^2/(2n^2)\ge C^2/(2\eps n)$, so this term is at most
$20/C^2$. Taking $C=100$ gives $\Pr(Z=0)<1/3$.

\noindent\textbf{Query and sample complexity.}
Each of the $R$ trials uses at most $1+2s$ queries, so the collision branch
makes $O(Rs)=O(\sqrt n\,\eps^{-3/4})$ queries. All labels
occurring in these queries belong to $L\cup\{o,a_1,\ldots,a_R\}$,
so this branch samples at most $\ell+R+1=O(\sqrt{n/\eps})$ distinct labels.

The ultrametric branch makes $O(\eps^{-4/3})$ queries, each requiring
at most three entries of $d$. It uses $O(\min\{n,\eps^{-1}\})$ labels,
and $\min\{n,\eps^{-1}\}\le\sqrt{n/\eps}$. We query at most
$\binom n2$ pairs on at most $n$ labels. Finally, if
$\eps\le n^{-2}$, then $\eps^{-4/3}\ge n^2$ and
$\sqrt{n/\eps}\ge n$, so reading the full matrix also satisfies
both bounds.
\end{proof}

\subsection{Query and sample lower bounds for strict tree metrics}\label{sec:tree-lower}
The $\Omega(\eps^{-4/3})$ query lower bound for one-sided nonadaptive ultrametric
testing was proved in~\cite{BKW}. For constant $\eps$, Parnas and Ron~\cite{ParnasR03}
gave an $\Omega(\sqrt n)$ lower bound for testing strict tree metrics with two-sided
error, in a model allowing zero distances between distinct input labels. To prove our
query and sample lower bounds under the strict metric promise, we use two variants of a
path on which some vertices carry two labels. We call these vertices \defi{double
vertices}. A label that is the only one at its vertex is a \defi{singleton}. We place
the double vertices at the end of the path for the query lower bound and in the middle
for the sample lower bound.

\treelowerbound*

In each construction we compare two distributions on strict metrics. Every input drawn
from the \defi{YES distribution} is a tree metric. An input drawn from the \defi{NO
distribution} is $\eps$-far from every tree metric with probability at least $1-e^{-4}$.
We refer to the corresponding inputs as YES and NO inputs, respectively.

\begin{proof}
\noindent\textbf{The YES and NO distributions on paths.}
We first prove the query lower bound for $n^{-2}\le\eps\le\eps_0$.
Let $k=\lceil64\sqrt{\eps}\,n\rceil$, $m=2k$ and $b=n-2m$. For sufficiently small
$\eps_0$ and sufficiently large $n$ we have $b\ge m$. We place one label at each of the
first $b$ vertices of a path and two labels at each of the last $m$ vertices
$t_1,\ldots,t_m$, in path order (\Cref{fig:tree-hard}). Each path edge has length two.
We permute the $n$ labels uniformly.

\begin{figure}[!htb]
\centering
\includegraphics[page=1,width=.65\linewidth]{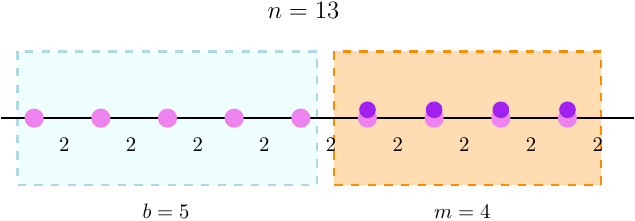}
\caption{In this example of the path used for the query lower bound, the first $b=5$
vertices carry one label each and the last $m=4$ carry two labels each. Each pair of
overlapping discs represents two labels.}
\label{fig:tree-hard}
\end{figure}

At each $t_i$ we subdivide the edge to its left at distance $1/2$ from $t_i$ and attach
a leaf there by an edge of length $1/2$. We assign a bit $\operatorname{bit}(u)$ to each
label $u$ at $t_i$ to determine its position. If $\operatorname{bit}(u)=0$, then $u$
stays at $t_i$. If $\operatorname{bit}(u)=1$, we move $u$ to the new leaf
(\Cref{fig:tree-split}).

At each double vertex we assign a fair bit to one of the two labels. We give the other
label the opposite bit in the YES distribution and the same bit in the NO distribution.
The choices are independent across vertices and independent of the permutation. In both
distributions we give the two labels from $t_i$ distance one. All other distances are
the corresponding tree distances.

\begin{figure}[!htb]
\centering
\includegraphics[page=2,width=.76\linewidth]{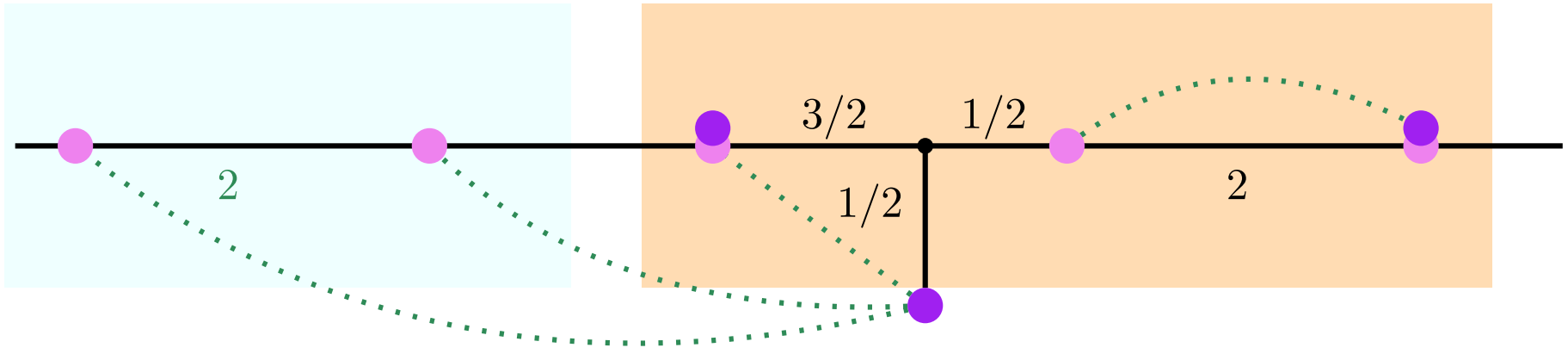}
\caption{In the YES distribution, the two labels at each double vertex receive opposite
bits. Moving one label to the pendant leaf preserves its distances to the left and
increases its distances to the right by one. None of the dotted queries joins the moved
label to a vertex on its right, so all their answers are preserved.}
\label{fig:tree-split}
\end{figure}

Every YES input is a strict tree metric. Every NO input is a strict metric because the
two labels from a common vertex have distance one and equal distances of at least two to
every outside label. Triples from distinct vertices inherit their tree distances.

\noindent\textbf{$\eps$-farness of a random NO input.} With probability at least
$1-e^{-k/16}$, at least $k/4$ of the first $k$ double vertices receive bits $(0,0)$ in a
random NO input, by the Chernoff bound for a binomial variable of mean $k/2$. Let $t_i$
be such a vertex with labels $x,y$, let $a$ be a singleton, and let $z$ be a designated
label at one of the last $k$ double vertices $t_j$. In the input,
\[
 d(a,x)=d(a,y),\qquad d(x,z)=d(y,z),\qquad d(a,z)=d(a,x)+d(x,z).
\]
Any strict tree metric preserving these five distances would place both $x$ and $y$ at
the same position on the path from $a$ to $z$. Hence at least one of the five entries
must change, regardless of the repaired distance on $xy$. There are at least $bk^2/4$
choices of $(a,i,j)$. A pair joining double vertices fixes $i,j$ and occurs in at most
$b$ choices. A pair incident with a singleton fixes $a$ and one index and occurs in at
most $m\le b$ choices. Consequently at least $k^2/4\ge\eps\binom n2$ entries must
change. Since $k\ge64$, a random NO input is $\eps$-far with probability at least
$1-e^{-4}$.

\noindent\textbf{When the answers have the same distribution.} Let $Q$ be the graph on
$[n]$ whose edges are the queried pairs. Since the tester is nonadaptive, $Q$ is
independent of the placement of the labels on the path and of the bits assigned to them.
We compare the answers in the two distributions for the same random choices of the
tester and the same placement of labels on the original path.

Suppose $u$ and $v$ were placed at $t_i$ and $t_j$, respectively, with $i<j$. Moving $v$
to its leaf does not change its distance to $u$, whereas moving $u$ to its leaf
increases this distance by one, so $d(u,v)=2(j-i)+\operatorname{bit}(u)$. Since all
singletons precede the double vertices, distances involving a singleton reveal no bit.
Neither does the distance within a double vertex.

Let $E_Q$ be the event that, at some double vertex, each of the two labels has a
neighbor in $Q$ at a later vertex of the path. Outside $E_Q$, the answers depend on at
most one bit per double vertex. These bits are independent and fair in both
distributions, so the conditional distributions of the answers agree. For fixed $Q$ the
rejection probabilities differ by at most $\Pr(E_Q)$, taken over the placement of the
labels.

\noindent\textbf{Bounding $\Pr(E_Q)$.} Let $f=m/n=\Theta(\sqrt{\eps})$ and $q=|E(Q)|$.
For each label $a$ of degree $d_a$ in $Q$, we first bound the probability that $a$ is a
common later neighbor of the two labels at some double vertex. This requires $a$ to
occupy a double vertex, which happens with probability $2f$. Conditional on its position
there, two specified neighbors occupy a common earlier vertex with probability at most
$2m/((n-1)(n-2))$. A union bound over neighbor pairs bounds the contribution of $a$ by
\[
 2f\min\{1,O(fd_a^2/n)\}=O(f^{3/2}d_a/\sqrt n).
\]
Here we used $\min\{1,z^2\}\le z$ for $z\ge0$. Summing over $a$ gives
$O(f^{3/2}q/\sqrt n)$. For distinct later neighbors, we consider two disjoint oriented
edges of $Q$. The probability that their tails share a double vertex and both heads lie
to its right is at most
\[
 \frac{2m}{n}\frac1{n-1}\frac{2m}{n-2}\frac{2m}{n-3}=O(f^3/n).
\]
There are at most $(2q)^2$ such ordered pairs of edges, so this case contributes
$O(f^3q^2/n)$. Adding the two bounds gives $\Pr(E_Q)=O(f^{3/2}q/\sqrt n+f^3q^2/n)$.

Averaging over the random choices of the tester gives the same bound
with $q$ the maximum number of queries. The tester rejects a YES input
with probability at most $1/3$ and a random NO input with probability
at least $(2/3)(1-e^{-4})$. It follows that $q=\Omega(\sqrt n/f^{3/2})=\Omega(\sqrt n\,\eps^{-3/4})$.
For $0<\eps<n^{-2}$ the bound $\Omega(n^2)$ follows from the case
$\eps=n^{-2}$, since every input that is
$n^{-2}$-far is also $\eps$-far.

\statementspace
\noindent\textbf{The sample lower bound.}
For $n^{-2}\le\eps\le\eps_0$, if a nonadaptive tester samples at most $s$ distinct
points, $E_Q$ requires both labels of some double vertex among them. For any fixed set
of queries, uniform relabeling gives $\Pr(E_Q)\le m\binom{s}{2}/\binom n2$. Since the
rejection probabilities differ by at least $(2/3)(1-e^{-4})-1/3$, we get
$s=\Omega(n/\sqrt m)=\Omega(\sqrt n\,\eps^{-1/4})$.
We can obtain a stronger bound by placing the double vertices in the
middle of the path. In this case each double vertex with bits $(0,0)$
gives a violation with every pair of singletons lying on opposite sides of it.
We can therefore use fewer double vertices and still ensure that a random NO
input is $\eps$-far with probability at least $1-e^{-4}$. The tester is then
less likely to sample both labels at any one of these vertices.

Let $m=\lceil64\max\{1,\eps n\}\rceil$, $b=\lfloor(n-2m)/2\rfloor$
and $b'=n-2m-b$.
We place one label at each of the first $b$ vertices, two labels at each
of the next $m$ vertices, and one label at each of the last $b'$
vertices. For sufficiently small $\eps_0$ and sufficiently large $n$,
we have $b'\ge b\ge n/3$ and $b\ge m$. We permute the labels uniformly and
apply the same subdivision and bit assignment at every double vertex.
The YES inputs are again strict tree metrics
and the NO inputs are strict metrics. Moving a label to the pendant leaf now also
increases its distances to the singletons to its right by one.

With probability at least $1-e^{-m/16}\ge1-e^{-4}$, at least $m/4$
double vertices receive bits $(0,0)$ in a random NO input. Fix such a vertex
with labels $x,y$. For each singleton $a$ to its left and each singleton
$z$ to its right, at least one of the five distances
\[
 d(a,x),\quad d(a,y),\quad d(x,z),\quad d(y,z),\quad d(a,z)
\]
must change, by the same four-point argument. There are at least
$bb'm/4$ such choices. A pair joining a singleton and a double vertex
occurs in at most $b'$ choices, and a pair of singletons occurs in at
most $m$ choices. Therefore at least $bm/4\ge\eps\binom n2$ entries
must change.

Consider a possibly adaptive tester that samples at most $s$ distinct labels. We run it on a YES and a NO input
using the same random choices. We may assign the labels to the path
as they first occur in queries, taking the next unused position in a uniformly
random ordering of the $n$ label positions, two at each double vertex.
When we first sample a label at a double vertex, we give it the same
independent fair bit in both inputs. We give the other label at this
vertex the opposite bit in the YES input and the same bit in the NO
input. Once we have sampled both labels at some double vertex,
we may complete the two runs separately. In each run the unassigned
positions are still uniformly permuted, and the first bits at double
vertices not yet visited are independent and fair.

Until both labels at some double vertex have been sampled, the positions
and bits of the sampled labels agree in both runs. Hence the tester
receives the same answers and queries the same pairs. The probability that both labels
of some double vertex occur among the
first $s$ positions is at most $m\binom{s}{2}/\binom{n}{2}$.
The difference in the two rejection probabilities is at most this
quantity and at least $(2/3)(1-e^{-4})-1/3$. It follows that
\[
 s=\Omega(n/\sqrt m)=\Omega\bigl(\min\{n,\sqrt{n/\eps}\}\bigr).\qedhere
\]
\end{proof}

\subsection{Tight query bounds for smaller inputs}\label{sec:tree-small}

The query lower bound of \Cref{thm:tree-lower} accounts for the collision
branch. For $\eps\le1/n$ we can improve the ultrametric branch by
querying all distances from a few randomly sampled labels.

\par\penalty0\relax
\ifdim\dimexpr\pagegoal-\pagetotal\relax<11\baselineskip\newpage\fi
\begin{corollary}\label{cor:tree-sharp}
For all sufficiently large $n$ and $0<\eps\le\eps_0$, where $\eps_0$
is a sufficiently small absolute constant, the nonadaptive query
complexity of testing strict tree metrics is
\[
 \begin{cases}
  \Theta(n^2), & 0<\eps\le n^{-2},\\
  \Theta((n/\eps)^{2/3}), & n^{-2}<\eps\le n^{-1},\\
  \Theta(\eps^{-4/3}+\sqrt n\,\eps^{-3/4}), & n^{-1}<\eps\le\eps_0.
 \end{cases}
\]
The bounds hold for both one-sided and two-sided error. The upper
bounds use $O(\min\{n,\sqrt{n/\eps}\})$ distinct points.
\end{corollary}

\begin{proof}
\noindent\textbf{The query upper bound for smaller inputs.}
By \Cref{sec3:thm:main}, it suffices to consider $n^{-2}<\eps\le n^{-1}$. Put
$r=\eps n^2$, so $1<r\le n$. For the ultrametric tester we take $C=2000$.
If $r\le C^3$ we query all pairs and check every triangle. Otherwise
we sample independent uniform subsets $X,Y,Z$ of $[n]$ of sizes
\[
 |X|=|Y|=\lceil Cn/r^{2/3}\rceil,\qquad
 |Z|=\lceil Cn/r^{1/3}\rceil .
\]
We query all pairs having an endpoint in $X\cup Y$ and all pairs
within $Z$. We \textbf{reject} if we find a bad triangle and \textbf{accept} otherwise.
This one-sided tester uses $O(n^2/r^{2/3})$ queries.

Suppose that the input is $\eps$-far from ultrametricity. By
\Cref{cor:ultra-packing}, there exists a family $\mathcal F$ of
$m\ge r/48$ edge-disjoint bad triangles. Let $D$ be the maximum number of triangles
of $\mathcal F$ containing a common label.

Suppose first that some label $v$ belongs to $D\ge r^{2/3}$ triangles.
As in the proof of \Cref{lem:ultra-bases}, we order these triangles by
the length of their longest edge. Each of the last $\lceil D/2\rceil$
triangles has an edge which forms a bad triangle with at least $D/7$
distinct labels. For each such edge we choose an endpoint different from $v$.
All the chosen endpoints are distinct, since the triangles in $\mathcal F$
through $v$ share no other label. The probability that $X$ contains
none of them is at most $e^{-C/2}$. Otherwise we fix one such endpoint
in $X$. Independently, $Y$ misses all the possible third labels for
its edge with probability at most $e^{-C/7}$. If we sample both
labels, we have queried all three entries of a bad triangle.

Suppose now that $D<r^{2/3}$. Let $Z_0$ be the number of triangles of $\mathcal F$ contained in $Z$. Write
$p=|Z|/n$ and $\pi=\binom{|Z|}{3}/\binom n3\ge p^3/2$, since $|Z|\ge6$.
Two label-disjoint triangles are both sampled with probability at most
$\pi^2$. Two distinct triangles sharing a label are both sampled
with probability at most $\pi p^2$, and there are at most $3mD$
ordered pairs of such triangles. Hence $\E Z_0=m\pi$ and
\[
 \Pr(Z_0=0)\le
 \frac{m\pi+3mD\pi p^2}{(m\pi)^2}
 \le\frac{96}{C^3}+\frac{288}{C}.
\]
For $C=2000$ the tester rejects with probability at least $2/3$ in either case.

We use this tester in the ultrametric branch of \Cref{sec3:thm:main}
on $n-1$ labels with parameter $c\eps$, reading the whole array if
$c\eps\le(n-1)^{-2}$. This changes the query bound by at most a
constant factor, since in the latter case $r\le(n/(n-1))^2/c$. The collision branch uses
$O(\sqrt n\,\eps^{-3/4})=O(n^2/r^{3/4})$ queries. The total is
therefore $O(n^2/r^{2/3})=O((n/\eps)^{2/3})$, and we may use all $n$
labels since $\eps\le1/n$.

\noindent\textbf{The query lower bound from random blocks.}
We use the random blocks of~\cite{BKW}, allowing some labels to
remain outside the blocks. Put
\[
 r=\max\{1,\eps n^2\},\qquad
 b=\lceil 2A\max\{1,\eps n\}\rceil,\qquad
 k=\lceil Ar/b^2\rceil
\]
for a sufficiently large absolute constant $A$. For sufficiently
large $n$ and sufficiently small $\eps_0$ we have $b\le n/2$.
Since $r\le n\max\{1,\eps n\}$, we have $kb\le Ar/b+b\le n$.

We choose $k$ disjoint blocks of $b$ labels uniformly at random.
For distinct labels $x,y$ in no common block, we set $d(x,y)=2$.
Within each block, the YES distribution assigns independent fair bits
to the labels and sets $d(x,y)=1$ for equal bits and $d(x,y)=2$ otherwise.
The NO distribution chooses each distance within a block independently and uniformly
from $\{1,2\}$. Every YES input is an ultrametric and every NO input is a strict metric.

To prove farness, we choose in each block a maximal family of quadruples
no two of which share a pair. Each
quadruple excludes at most $6\binom{b-2}{2}$ of the $\binom b4$
choices, so we obtain at least $b(b-1)/72$ quadruples per block.
For each quadruple we fix a perfect matching. In the NO distribution,
with probability $1/64$ both matched pairs have distance $2$ and the other
four pairs have distance $1$. The matching sums are then $4,2,2$. Since no pair
occurs twice, these events are independent. The expected number of such quadruples is at least
$kb(b-1)/(72\cdot64)\ge Ar/9216$.
For $A\ge40\cdot9216$ this expectation is at least $40r$. A Chernoff bound gives at least $r$
such quadruples with probability at least $1-e^{-5r}>0.99$. Each requires a separate
change, and $r\ge\eps\binom n2$, so on this event the input is $\eps$-far
from every strict tree metric.

\begin{samepage}
The query graph of a nonadaptive tester is independent of the blocks.
If the queried pairs form a forest in each block, the answers have the same
distribution in both cases. Indeed, in the YES distribution each assignment
of distances in $\{1,2\}$ to the edges of a tree determines all bits once
one vertex bit is given. All assignments are therefore equally likely, as in
the NO distribution (\Cref{fig:tree-block-queries}).\par
\end{samepage}

\begin{figure}[!htb]
 \centering
 \includegraphics[width=.94\linewidth]{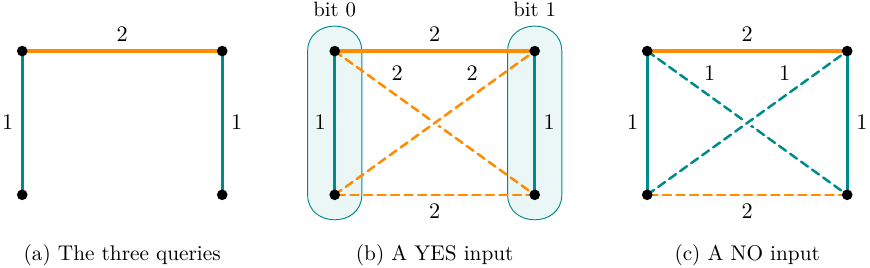}
 \caption{For four labels in the same block, the three queries in (a) give
 $1,2,1$ with probability $1/8$ in either distribution. In the YES distribution (b), these answers
 determine the bits up to exchanging $0$ and $1$, so all three remaining
 distances (dashed) equal $2$. In the NO input in (c), both diagonals have length one,
 giving matching sums $4,2,2$.}
 \label{fig:tree-block-queries}
\end{figure}

It remains to bound the probability that some block contains a cycle
of queried pairs. In a $q$-edge graph with adjacency matrix $F$, the number of simple
cycles of length $\ell\ge3$ satisfies
\begin{equation}\label{lem:query-cycles}
 \#\{\ell\text{-cycles}\}\le\frac{\operatorname{tr}(F^\ell)}{2\ell}
 \le\frac{(2q)^{\ell/2}}{2\ell}.
\end{equation}
Each cycle contributes $2\ell$ closed walks, and the eigenvalues satisfy
$\sum_i|\lambda_i|^\ell\le(\sum_i\lambda_i^2)^{\ell/2}=(2q)^{\ell/2}$.
A fixed cycle of length $\ell$ lies within one block with probability
at most $k(b/n)^\ell$. Summing over the cycles bounds the difference
in the two rejection probabilities by
\[
 k\sum_{\ell\ge3}\frac{1}{2\ell}
       \left(\frac{b\sqrt{2q}}{n}\right)^\ell .
\]
For $q\le c_1 n^2/(k^{2/3}b^2)$ with $c_1$ sufficiently small, this
is less than $1/4$ for every query graph. Yet the rejection probabilities
must differ by at least $0.99\cdot 2/3-1/3>1/4$.

Finally, $\max\{1,\eps n\}^2\le r$, so $b^2=O(r)$ and
$Ar\le kb^2\le Ar+b^2=O(r)$. Since $b=\Theta(\max\{1,\eps n\})$,
we obtain the following bound, which together with \Cref{thm:tree-lower} proves the corollary.
\[
 q=\Omega\left(\frac{n^2}{(kb^3)^{2/3}}\right)
   =\Omega\left(\min\{n^2,(n/\eps)^{2/3},\eps^{-4/3}\}\right).\qedhere
\]
\end{proof}

\clearpage
\part{Testing at a positive threshold}\label{part:positive}
\section{Metric repair at positive thresholds}\label{sec:completion}
Unless otherwise stated, the input $d$ in this part is a strict metric on a set $W$ of $N$
points. When a root $o$ is fixed, we write $V=W\setminus\{o\}$ and
$n=|V|=N-1$.

Even at fixed diameter, a metric of arbitrarily small positive
hyperbolicity can be far from every tree metric in Hamming distance.

\begin{proposition}[Small hyperbolicity and distance from tree metrics]\label{thm:phase}
For every $0<\tau\le1$ and every $m\ge2$, there is a $2m$-point strict metric $d$ with
$\delta(d)=\tau$ such that every tree metric differs from $d$ on at least $m^2/4$
unordered pairs. Consequently $\distH(d,\cH_0)>1/8$.
\end{proposition}

\begin{proof}
Let $X,Z$ be disjoint sets of size $m$. For distinct points we set
\[
 d(x,x')=2\tau\quad(x,x'\in X),\qquad
 d(x,z)=1\quad(x\in X,z\in Z),\qquad
 d(z,z')=2\quad(z,z'\in Z).
\]
For $0<\tau\le1$ this is a strict metric of diameter two. Among four
distinct points, if at least three lie in the same part, all three
matching sums are equal. On $\{x,x',z,z'\}$ the sums are $2\tau+2$, $2$ and $2$,
so the defect is exactly $\tau$.

There are $\binom m2^2$ quadruples with two points in each part.
To obtain a tree metric, we must change at least one entry of each such
quadruple. Since an entry belongs to at most $(m-1)^2$ of them, we
must change at least $\binom m2^2/(m-1)^2=m^2/4$ entries. Dividing by
$\binom{2m}{2}=m(2m-1)$ gives a ratio $m/[4(2m-1)]>1/8$.
\end{proof}

\subsection{Metric repair preserving specified distances}

A recurring problem in our analysis is to repair a metric $d$ while keeping
a set $E$ of entries fixed, given only an approximating pseudometric $m$.
Even an arbitrarily accurate approximation may differ from $d$ on every
entry of $E$, and each difference costs one edit in Hamming distance.
We approximate the specified distances from below, so that
$m|_E\le d|_E\le m|_E+\omega$. This allows us to keep the specified
distances by making the other edges long enough to rule out shortcuts
and then taking shortest paths. Such repairs are standard in the metric
repair literature~\cite{GilbertJ17,FanGRSV20}. Here we also need to control
the hyperbolicity of the repaired metric.
For $e=xy$ we write $d_e=d(x,y)$.

\begin{observation}[Increasing distances]\label{obs:band}
For symmetric arrays we define the defects using only quadruples of
distinct points. Let $h,h'$ be two such arrays on the same point set with
$h\le h'\le h+\omega$ on all pairs of distinct points, for some $\omega\ge0$. Then
$\delta(h')\le\delta(h)+\omega$. If $h$ and $h'$ agree on all distances from
the root $o$, then $\delta_o(h')\le\delta_o(h)+\omega/2$.
\end{observation}
\begin{proof}
Fix a quadruple, and let $A\ge B$ and $A'\ge B'$
be its two largest matching sums under $h$ and
$h'$, respectively. Since each matching sum
increases by at most $2\omega$, we have
$A'\le A+2\omega$ and $B'\ge B$, so $(A'-B')/2\le(A-B)/2+\omega$.
If the distances from $o$ are fixed and the quadruple contains
$o$, each matching sum has an unchanged term, so it increases
by at most $\omega$. The same argument
then gives an increase in defect of at most
$\omega/2$. Taking the maximum over the
respective quadruples proves both bounds.
\end{proof}

\begin{lemma}[Completing the metric by shortest paths]\label{lem:universal-buffer}
Let $d$ be a strict metric, $m$ a pseudometric on the same finite set $W$,
$E$ a set of entries (which we will fix to their values in $d$), and $\omega>0$. Suppose that
\[
 m_e\le d_e\le m_e+\omega \quad(e\in E).
\]
We assign every entry $e\in E$ the edge length $d_e$ and every other entry the
edge length $m_e+\omega$, and let $D$ be the shortest-path metric of the
resulting complete weighted graph on $W$. Then $D$ is a strict metric on $W$ with
\[
 D_e=d_e\ (e\in E), \qquad m\le D\le m+\omega,
 \qquad \delta(D)\le\delta(m)+\omega.
\]
If, for a root $o$, we also have $ox\in E$ and $m(o,x)=d(o,x)$ for every
$x\ne o$, then
$\delta_o(D)\le\delta_o(m)+\omega/2$.
\end{lemma}

\begin{proof}
By construction, every edge $xy$ has weight between
$m_{xy}$ and $m_{xy}+\omega$. Since $m$ is a
pseudometric, every path from $x$ to $y$ has
length at least $m_{xy}$. The direct edge between $x$ and $y$ has
weight at most $m_{xy}+\omega$, so
\begin{equation}\label{eq:completion-band}
m_{xy}\le D_{xy}\le m_{xy}+\omega.
\end{equation}
Now let $xy\in E$, and consider an $x$--$y$ path. If all its edges lie in $E$,
its length is at least $d_{xy}$ by the triangle inequality for $d$. Otherwise,
it uses an edge of weight $m_e+\omega$, so the path has length at least
$m_{xy}+\omega\ge d_{xy}$. No path is shorter
than the direct edge, so $D_{xy}=d_{xy}$ on $E$. All edge weights are positive, so
$D$ is a strict metric.

The bounds on the defects now follow from \eqref{eq:completion-band}
and \Cref{obs:band}, where for the rooted bound we use that the distances
from the root are fixed, so that $D(o,x)=d(o,x)=m(o,x)$.
\end{proof}

\subsection{Magnitude-weighted edits}
In this section we show that our testing results also apply when edits
are weighted according to their magnitude. More precisely, we compare
the average absolute change in the distances, normalized by the input
diameter, with the fraction of entries that must change.

\begin{lemma}[Hamming and diameter-normalized $\ell_1$ distances]
\label{lem:hamming-l1}
Let $d$ be a strict metric on $W$, where $N=|W|\ge2$, with diameter
$\Delta>0$. For a class $\mathcal A$ of distance arrays, we define the
\defi{diameter-normalized $\ell_1$ distance} by
\[
 \operatorname{dist}_{1,\Delta}(d,\mathcal A)
 :=\frac{1}{\Delta\binom N2}
   \inf_{D\in\mathcal A}\sum_{xy\in\binom W2}|d(x,y)-D(x,y)|.
\]
Let $\mathcal P_t$ be the class of $t$-hyperbolic
pseudometrics on $W$, and $\mathcal H_t\subseteq\mathcal P_t$
the subclass of strict metrics. For every $t\ge0$,
\[
 \operatorname{dist}_{1,\Delta}(d,\mathcal H_t)
 =\operatorname{dist}_{1,\Delta}(d,\mathcal P_t)
 \le 4\,\operatorname{dist}_{\mathrm H}(d,\mathcal P_t).
\]
\end{lemma}

\begin{proof}
Fix $P\in\mathcal P_t$ differing from $d$ on $k$ entries.
Some point $z$ is incident to at most $2k/N$ such entries.
Let $B$ be the set of their other endpoints, and
$G=W\setminus B$. Note that $z\in G$, $|B|\le2k/N$, and
$P(z,x)=d(z,x)\le\Delta$ for every $x\in G$.

We retain $P$ on $G$ and map every point of $B$ to $z$.
The pullback $Q$ is a pseudometric with $\delta(Q)\le t$, since its
matching sums are matching sums in $P$, possibly with repeated points.
For $x,y\in G$, the triangle inequality gives
\[
 Q(x,y)=P(x,y)\le P(x,z)+P(z,y)\le2\Delta.
\]
At most $k$ entries within $G$ differ from $d$. On every pair incident
with $B$, both $Q$ and $d$ take values in $[0,\Delta]$. Consequently
\[
 \sum_{xy\in\binom W2}|d(x,y)-Q(x,y)|
 \le 2\Delta k+\Delta N|B|\le4\Delta k.
\]

Minimizing over $P$ gives the bound for $\mathcal P_t$. For any
$P\in\mathcal P_t$, adding $\eta>0$ to the distance between each pair of distinct points gives
a strict metric with the same defects, since each matching sum on four
distinct points increases by $2\eta$. Its cost converges to that of $P$
as $\eta\downarrow0$. Together with $\mathcal H_t\subseteq\mathcal P_t$,
this proves equality of the infima.
\end{proof}

By \Cref{lem:hamming-l1}, $\eps$-farness in diameter-normalized $\ell_1$
distance implies $\eps/4$-farness in Hamming distance even from the target
pseudometrics. At a positive threshold, the subspace and sparse testers with parameter
$\eps/4$ therefore give the same asymptotic query and sample bounds
and the same relaxation factors. The matching lower bounds of
$\Omega(\eps^{-4/3})$ queries for nonadaptive testers and $\Omega(\eps^{-1})$ points, even
for adaptive testers, also persist (\Cref{sec:positive-lower}).

At threshold zero, the $\ell_1$ distances to strict tree metrics and
tree pseudometrics coincide. By \Cref{prop:lift-repair}, a repair of the Farris transform
gives a tree pseudometric without increasing the number of changed entries. Thus if $d$
is $\eps$-far in diameter-normalized
$\ell_1$ distance, we must change at least $(\eps/4)\binom N2$ of the
$\binom{N-1}{2}$ entries of the transformed array to make it ultrametric.
The ultrametric tester therefore yields an optimal nonadaptive
$O(\eps^{-4/3})$-query tester for strict tree metrics in diameter-normalized
$\ell_1$ distance without the collision branch.

At a fixed scale $L>0$, changing one distance can already make a tree
metric $\eps$-far from $\cH_t$. On $N\ge4$ points, we set the distance between every pair
of distinct points to $M>0$. We choose one pair uniformly at random and double
its distance. The result is still a metric. A quadruple containing this pair has defect $M/2$, so reducing
its defect to at most $t$ costs at least $M-2t$ in total absolute change.
Indeed, the gap between the originally largest matching sum and at least
one of the other sums must decrease by this much, and the sums involve
disjoint entries. Taking $M>2t+\eps L\binom N2$ therefore makes the
metric $\eps$-far from $\cH_t$ at scale $L$. Until the chosen pair is
queried, all answers are $M$, so even adaptive
testers require $\Omega(N^2)$ queries.

\section{The subspace tester}\label{sec:scaffold}
The subspace tester of \Cref{thm:subspace} is very simple. We sample
$O(1/\eps)$ points uniformly at random with replacement and query each
pair of distinct points in the sample once. We \textbf{reject} if the sample
contains a $\tau$-bad quadruple and \textbf{accept} otherwise.

More precisely, we make $p+h$ independent draws, where $p=\lceil 192/\eps\rceil$
and $h=\lceil 48/\eps\rceil$. If $N\le p+h$, we check the entire metric instead.

Following the scaffold approach of~\cite{ParnasR03,BKW}, we call a set
$S\subseteq W$ with $|S|\ge2$ and $\delta(d|_S)\le\tau$ a \defi{scaffold}. A point $x\in W$ is
\defi{consistent} with $S$ if $\delta(d|_{S\cup\{x\}})\le\tau$, and two points
$x,y$ are \defi{jointly consistent} with $S$ if
$\delta(d|_{S\cup\{x,y\}})\le\tau$, which is stronger than individual consistency.

\begin{figure}[!htbp]
\centering
\includegraphics[width=.99\linewidth]{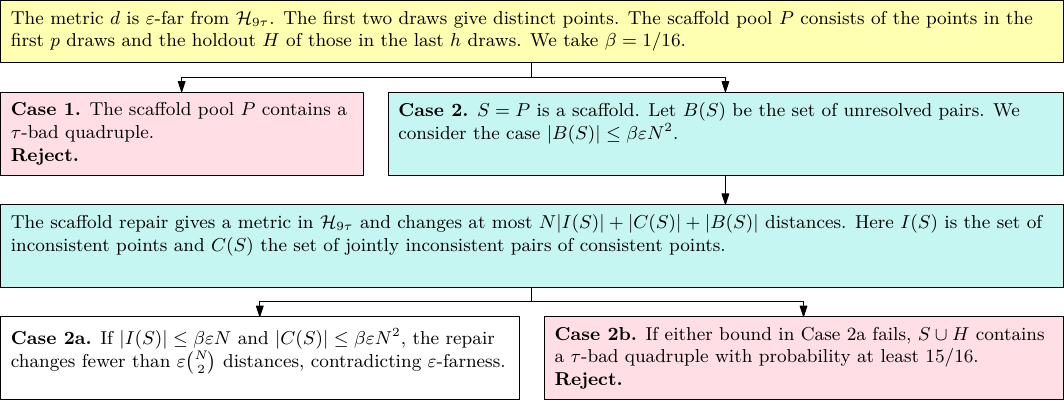}
\caption{The flowchart shows the soundness proof of the subspace tester for $N>p+h$.
The first two draws coincide with probability $1/N$. Given that they are distinct,
the probability that $P$ is a scaffold with more than $\beta\eps N^2$ unresolved pairs
is at most $1/12$ by \Cref{lem:dense9-drift} and Markov's inequality.
In Case~2a the repair of \Cref{thm:dense9-static} contradicts farness.
In Case~2b the holdout $H$ contains an inconsistent point or both endpoints
of a jointly inconsistent pair with probability at least $15/16$.}
\label{fig:geometric-soundness}
\end{figure}

To prove soundness for $N>p+h$, we divide the draws into two parts.
The points in the first $p$ draws form the \defi{scaffold pool} $P$,
and those in the last $h$ draws form the \defi{holdout} $H$. These sets may intersect.
Unless $P$ contains a $\tau$-bad quadruple or consists of a single point,
we take $S=P$ as our scaffold. If many points are inconsistent with $S$ or many
pairs of consistent points are jointly inconsistent with $S$, then $S\cup H$
is likely to contain a $\tau$-bad quadruple.
The proof has three parts (\Cref{fig:geometric-soundness}).
\begin{itemize}
\item The distances from each point to $S$ determine its distance profile.
In a tree, this profile tells us where the point attaches to the subtree
spanned by $S$ and how far it is from that subtree. For a general metric,
we use the profiles to construct a pseudometric $\widehat m_S$ with hyperbolicity at most $3\tau$
on the consistent points (\Cref{sec:profiles,sec:tight-span,sec:two-anchor}).
\item For two points $x,y$ consistent with $S$, each pair of distinct points
in $S$ gives a prediction for $d(x,y)$.
For the pairs $xy$ resolved by these predictions, we show that
$\widehat m_S(x,y)\le d(x,y)\le\widehat m_S(x,y)+6\tau$.
By \Cref{lem:universal-buffer}, we can preserve these distances in a
$9\tau$-hyperbolic repair (\Cref{sec:static-repair}).
\item With probability at least $5/6$, either we can repair $d$ into $\cH_{9\tau}$
by changing fewer than $\eps\binom N2$ entries or $P\cup H$ contains a
$\tau$-bad quadruple (\Cref{sec:geometric-sampling}).
This is the only probabilistic part of the argument.
\end{itemize}

\subsection{Distance profiles and the tree model}\label{sec:profiles}
\begin{figure}[!htbp]
\centering
\includegraphics[width=\linewidth]{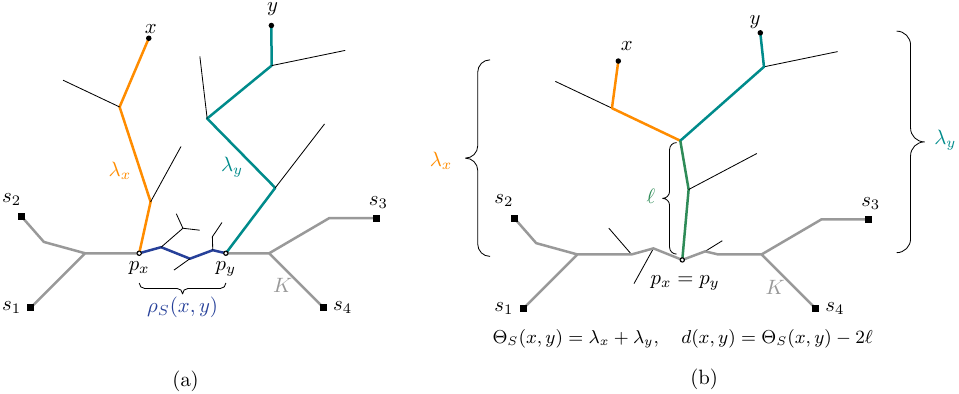}
\caption{(a)~In the tree model, the scaffold $S$ spans the thick subtree $K$.
The profile of $x$ records its attachment point $p_x$
and pendant height $\lambda_x$. (b)~If the paths from $x$ and $y$ to $K$
intersect in a segment of length $\ell>0$, then $p_x=p_y$ and
$d(x,y)=\lambda_x+\lambda_y-2\ell$.}
\label{fig:tree-model}
\end{figure}

Suppose that $d$ is the metric of a weighted tree and let $K$ be the subtree
spanned by $S$ (\Cref{fig:tree-model}). Let $p_x$ be the point of $K$ closest to $x$, and let
$\lambda_x=d(x,p_x)$. Then $d(x,s)=\lambda_x+d(p_x,s)$ for $s\in S$,
so the distances from $x$ to the points of $S$ are those from its
attachment point $p_x$, shifted by the length $\lambda_x$ of the path from $x$ to $K$.
To compare where two points attach, we have to remove this shift.

The tree model suggests how to do this in general. For each point $x\in W$, we define its
\defi{distance profile} by $f_x(s)=d(x,s)$ for $s\in S$. Each
triangle $xab$ with distinct $a,b\in S$ gives $f_x(a)+f_x(b)\ge d(a,b)$, and we can
lower all values of $f_x$ by a common amount $h$ without violating these
inequalities precisely if $2h\le f_x(a)+f_x(b)-d(a,b)$ for all $a\ne b$. The
largest such shift is the \defi{pendant height} $\lambda_x$, and the shifted
profile is the \defi{normalized profile} $g_x$
\[
 \lambda_x=\frac12\min_{a\ne b\in S}
 \bigl(d(x,a)+d(x,b)-d(a,b)\bigr),
 \qquad g_x(s)=d(x,s)-\lambda_x.
\]
In the tree model, choosing $a,b$ such that $p_x$ lies on the $a$--$b$ path
shows that $\lambda_x=d(x,p_x)$. Points of $S$ have pendant height zero.

To compare $f_x$ and $f_y$ independently of the pendant heights, we use
the sup norm modulo additive constants. The resulting distance is
\[
 \inf_{c\in\mathbb R}\max_{s\in S}|f_x(s)-f_y(s)-c|
 =\tfrac12\bigl(\max_s(f_x-f_y)-\min_s(f_x-f_y)\bigr),
\]
attained when $c$ is the midpoint of the extreme differences. We
define the \defi{profile distance}
\[
 \rho_S(x,y)
 =\frac12\left(\max_{s\in S}(g_x(s)-g_y(s))
                  -\min_{s\in S}(g_x(s)-g_y(s))\right),
\]
and this value does not change if we use the distance profiles $f_x,f_y$ in place of $g_x,g_y$. In the
tree model, $\rho_S(x,y)=d(p_x,p_y)$. Indeed, a path between two
scaffold points contains the path from $p_x$ to $p_y$, so the difference
of the two normalized profiles takes both values $\pm d(p_x,p_y)$.
Thus $\rho_S$ measures the distance between the attachment points,
independently of the pendant heights. It vanishes for distinct points
that attach at the same place.

\subsection{The tight span and the profile distance}\label{sec:tight-span}
\begin{figure}[!htbp]
\centering
\includegraphics{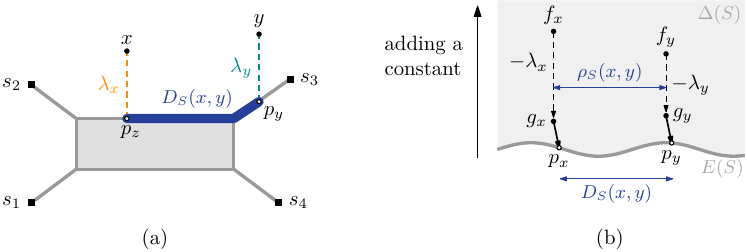}
\caption{(a)~For a scaffold $S=\{s_1,\ldots,s_4\}$ of four points in general position, the tight
span $E(S)$ is a rectangle with four legs, and the shorter side of the rectangle has length
$\delta(d|_S)$. We represent a point $x$ consistent with $S$ by suspending it
at height $\lambda_x$ above $p_x=R(g_x)$ in $E(S)$. This
reproduces its distances to $S$ up to an additive $2\tau$. Two attachment
points have distance $D_S(x,y)$ in $E(S)$. (b)~In the space of
profiles, the vertical direction adds constants, leaving the projective norm unchanged.
Subtracting the pendant height from the distance profile $f_x$ gives $g_x$. Passing from
$g_x$ to its representative $R(g_x)$
changes each coordinate by at most $2\tau$. We obtain
$D_S\le\rho_S\le D_S+2\tau$, and $\rho_S$ inherits the hyperbolicity of
$E(S)$ up to an additive $2\tau$ (\Cref{lem:dense9-core}).}
\label{fig:tight-span}
\end{figure}

For a general metric, we use the tight span of $S$ in place of the
subtree $K$ spanned by the scaffold in the tree model.
It provides attachment points for normalized profiles even when $S$ is only
$\tau$-hyperbolic. We recall the description of the tight
span~\cite{Isbell64,Dress84,Lang13} as a space of functions on $S$ given
in~\cite[Chapter~5]{DressHKMS12}.
A function $f:S\to\mathbb R_{\ge0}$ is a \defi{feasible profile} if
$f(a)+f(b)\ge d(a,b)$ for all $a,b\in S$. We denote their set by $\Delta(S)$.
Every distance profile belongs to $\Delta(S)$. So does every normalized
profile $g_x$, whether or not $x$ is consistent with $S$. Indeed, by
definition of $\lambda_x$, we have $g_x(a)+g_x(b)\ge d(a,b)$ for all
distinct $a,b\in S$, and the triangle inequality gives $\lambda_x\le d(x,a)$
for every $a\in S$, so $g_x\ge0$. Realization as distances to a
point also requires $|f(a)-f(b)|\le d(a,b)$ for all $a,b$, and positive
distances to $S$ if the new point is distinct in a strict metric. The \defi{Isbell conjugate} of $f\in\Delta(S)$,
\[
 f^*(a)=\max_{b\in S}\{d(a,b)-f(b)\},
\]
gives the lower bound $f(a)\ge f^*(a)$ imposed by feasibility at $a$. A feasible
profile is coordinatewise minimal precisely if $f=f^*$, and these
\defi{extremal} profiles form the \defi{tight span}
$E(S)=\{f\in\Delta(S):f=f^*\}$, equipped with the supremum distance.
Every extremal $f$ is $1$-Lipschitz, since $f^*$ is a maximum of
$1$-Lipschitz functions. By feasibility and the Lipschitz bound,
$\|f-d(s,\cdot)\|_\infty=f(s)$ for every $s\in S$.
In the tree model, the profiles of the points
of $K$ are extremal. Profiles are compared modulo additive constants using the \defi{projective norm}
\[
 \|h\|_{\rm pr}=\tfrac12(\max h-\min h).
\]
To bound the hyperbolicity of $\rho_S(x,y)=\|g_x-g_y\|_{\rm pr}$ on the
points consistent with $S$, we compare their normalized profiles with
their representatives in the tight span (\Cref{fig:tight-span}).
Following Dress~\cite[Section~1.9]{Dress84} and~\cite[Proposition~3.1]{Lang13},
we put
\[
 T(f)=(f+f^*)/2,\qquad R(f)=\lim_{k\to\infty}T^k(f)\qquad(f\in\Delta(S)).
\]
We show below that $R$ is a \defi{retraction} onto $E(S)$, that is, the limit
exists for every $f\in\Delta(S)$, belongs to $E(S)$ and equals $f$ for $f\in E(S)$.
We take
$p_x=R(g_x)$ as the attachment point of $x$ and write
$D_S(x,y)=\|p_x-p_y\|_\infty$ for the distance between the attachment points.

\begin{lemma}\label{lem:dense9-core}
The profile distance $\rho_S$ is a pseudometric on $W$ with $\rho_S\le d$.
Restricted to the points consistent with $S$, it satisfies $\delta(\rho_S)\le\delta(d|_S)+2\tau\le3\tau$.
\end{lemma}
\begin{proof}
For $f\in\Delta(S)$ we have
$-f\le f^*\le f$, so $0\le T(f)\le f$. Adding
$f^*(a)+f(b)\ge d(a,b)$ and $f(a)+f^*(b)\ge d(a,b)$ shows that
$T(f)\in\Delta(S)$. The iterates $T^k(f)$ decrease
coordinatewise to a limit $R(f)\le f$. By continuity, $T(R(f))=R(f)$.
The fixed points of $T$ are precisely the extremal profiles, so
$R(f)\in E(S)$ and $R(p)=p$ for all $p\in E(S)$. We also need that $R$ does not
increase projective distances. If
$f,g\in\Delta(S)$ satisfy $g+\alpha\le f\le g+\beta$, then
$g^*-\beta\le f^*\le g^*-\alpha$, since conjugation reverses the order and
negates constants. Therefore, every coordinate of $T(f)-T(g)$ lies in
$[(\alpha-\beta)/2,(\beta-\alpha)/2]$, and with $\alpha=\min(f-g)$ and
$\beta=\max(f-g)$, this gives $\|T(f)-T(g)\|_{\rm pr}\le\|f-g\|_{\rm pr}$.
Iteration and passage to the limit give the same inequality for $R$.

Now let $x\in W$ be consistent with $S$. We choose distinct $a,b\in S$ attaining
the minimum in the definition of $\lambda_x$, so that $g_x(a)+g_x(b)=d(a,b)$.
Since $p_x\le g_x$
and $p_x$ is feasible, equality on this pair forces
\[
  p_x(a)=g_x(a),\qquad p_x(b)=g_x(b).
\]
Feasibility of $p_x$ then implies, for every $s\in S$,
\[
  p_x(s)\ge
  \max\{d(s,a)-g_x(a),\,d(s,b)-g_x(b)\}.
\]
On the other hand, since $x$ is consistent with $S$,
the four-point inequality for $x,s,a,b$ gives
\[
  d(x,s)+d(a,b)
  \le
  \max\{d(x,a)+d(s,b),\,
         d(x,b)+d(s,a)\}+2\tau.
\]
Using $g_x(a)+g_x(b)=d(a,b)$ yields $g_x(s)\le
  \max\{d(s,a)-g_x(a),\,
         d(s,b)-g_x(b)\}+2\tau$, so $0\le g_x(s)-p_x(s)\le2\tau$ for $s\in S$.
Since equality $g_x=p_x$ holds at $a$ and $b$,
we also obtain $\|g_x-p_x\|_{\mathrm{pr}}\le\tau$.

For $p,q\in E(S)$ we have $\|p-q\|_\infty=\|p-q\|_{\rm pr}$
by~\cite[Lemma~5.1]{DressHKMS12}. Indeed,
$p\le q+c$ implies $p=p^*\ge q^*-c=q-c$, and conversely.
It follows that $\max(p-q)=-\min(p-q)$. Since $R$ does not increase projective distances, the triangle
inequality gives, for $x,y\in W$ consistent with $S$,
\[
D_S(x,y)
\le \rho_S(x,y)
\le D_S(x,y)+2\tau.
\]

By \cite[Proposition~1.3]{Lang13}, the tight span
$E(S)$ is $\delta(d|_S)$-hyperbolic. The same bound holds for $D_S$,
so \Cref{obs:band} gives $\delta(\rho_S)\le\delta(d|_S)+2\tau\le3\tau$.

Finally, $\rho_S$ is a pseudometric as the pullback of a norm distance
modulo constants. The triangle inequality gives
$|d(x,s)-d(y,s)|\le d(x,y)$ for every $s\in S$, so $\rho_S(x,y)\le d(x,y)$.
\end{proof}

\subsection{Two-anchor predictions and common branches}\label{sec:two-anchor}
In a tree, the profile distance measures the distance between the attachment points
of $x$ and $y$. To compare it with $d(x,y)$, we need constraints that involve both points and two distinct
scaffold points, which we call \defi{anchors}. For distinct $u,v\in S$, let
\[
 b_x^{uv}=\frac{d(x,u)+d(x,v)-d(u,v)}2,
 \qquad
 a_x^{uv}=\frac{d(x,u)+d(u,v)-d(x,v)}2.
\]
In a tree, $b_x^{uv}$ would be the distance from $x$ to the path $[u,v]$, and
$a_x^{uv}$ the position of the foot of $x$ on this path, measured from $u$.
In particular, $\lambda_x=\min_{u\ne v}b_x^{uv}$.
We also note for later use that
\begin{equation}\label{eq:rhoSalternative}
\rho_S(x,y)=\max_{u\ne v\in S}|a_x^{uv}-a_y^{uv}|,
\end{equation}
which follows from $ a_x^{uv}-a_y^{uv} =\frac12\bigl((d(x,u)-d(y,u))-(d(x,v)-d(y,v))\bigr)$.

The \defi{two-anchor predictor} of $d(x,y)$ is
\[
 T_{uv}(x,y)=\max\{d(x,u)+d(y,v),d(x,v)+d(y,u)\}-d(u,v)
 =b_x^{uv}+b_y^{uv}+|a_x^{uv}-a_y^{uv}|,
\]
the distance between $x$ and $y$ if both branched off the path
$[u,v]$ independently. If $\{x,y,u,v\}$ is $\tau$-good, the four-point
condition gives $d(x,y)\le T_{uv}(x,y)+2\tau$. Minimizing, we
obtain
\[
 \Theta_S(x,y)=\min_{u\ne v\in S}T_{uv}(x,y),
 \qquad d(x,y)\le\Theta_S(x,y)+2\tau
\]
for every pair $x,y$ that is jointly consistent with $S$.

The four-point expression underlying $T_{uv}(x,y)$
has previously been used to study partitionings of
finite metric spaces~\cite[Section~7.2]{DressHKMS12}.
Here, we use it to determine which distances we can recover from the distances to $S$.

The predictor can be used to upper bound the metric. We consider what can be said about
lower bounds next. Unfortunately, even in tree metrics, the predicted distance can be
far too large. Suppose, as in
\Cref{fig:tree-model}(b), that the paths from $x$ and $y$ to $K$ intersect in a
segment of length $\ell>0$. Then $\rho_S(x,y)=0$ and
$\Theta_S(x,y)=\lambda_x+\lambda_y$, whereas $d(x,y)=\lambda_x+\lambda_y-2\ell$.
The prediction $\Theta_S(x,y)$ overestimates the distance by $2\ell$.

We call a pair $xy$ \defi{unresolved} if it is jointly consistent with $S$ and
\[
 \Theta_S(x,y)-d(x,y)>2\tau.
\]
We call the other jointly consistent pairs \defi{resolved}.
Unresolved pairs require a separate argument. By joint consistency,
$S\cup\{x,y\}$ contains no $\tau$-bad quadruple. Adding points to $S$
may resolve the pair or give a $\tau$-bad quadruple. We allow the repair
to change the distances on the pairs that remain unresolved. The choice of $2\tau$ is
explained by \Cref{lem:dense9-wedge}.

\begin{figure}[!htbp]
\centering
\includegraphics{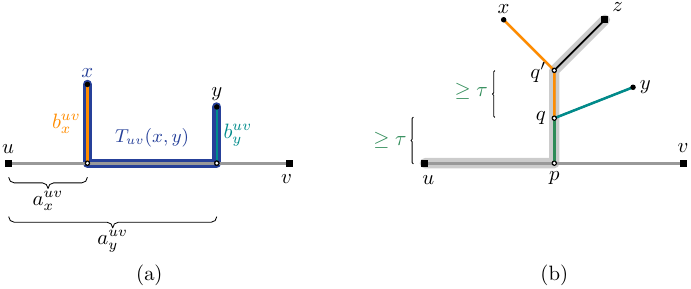}
\caption{(a)~In a tree, $b_x^{uv}$ is the distance from $x$ to the
path $[u,v]$ between two anchors $u,v\in S$, and $a_x^{uv}$
is the position of its foot measured from $u$. The predictor
$T_{uv}(x,y)=b_x^{uv}+b_y^{uv}+|a_x^{uv}-a_y^{uv}|$ is the length of the
dark blue path, which equals $d(x,y)$ if $x$ and $y$ have different
projections on $[u,v]$. (b)~Suppose the two marked lengths are strictly
greater than $\tau$. The paths from $x,y,z$ to the subtree spanned by $S$
share the segment from $p$ to $q$. The predictions for $xz$ and $xy$
exceed the corresponding distances by more than $2\tau$, so both pairs are unresolved.
Adding $z$ to the scaffold gives us
the anchors $u,z$. The projections $q'$ and $q$ of $x$ and $y$ on the
shaded path $[u,z]$ are distinct, so the pair $xy$ becomes resolved.
Observe that adding $y$ would not resolve $xz$, since $x$ and $z$ would
still share the branch from $q$ to $q'$.
This illustrates \Cref{lem:dense9-wedge}, which asserts that at least one
of the two additions resolves the opposite pair or makes it jointly inconsistent.}
\label{fig:anchors}
\end{figure}

\begin{lemma}\label{lem:dense9-theta}
For distinct points $x,y$, let
$m_S^0(x,y)=\lambda_x+\rho_S(x,y)+\lambda_y$, and set $m_S^0(x,x)=0$. Then
$ \lambda_x+\lambda_y\le\Theta_S(x,y)\le m_S^0(x,y)$.
\end{lemma}

\begin{proof}
Every $T_{uv}(x,y)$ is at least $b_x^{uv}+b_y^{uv}\ge\lambda_x+\lambda_y$,
which gives the lower bound (see also \Cref{fig:anchors}). For the upper bound, let $h_s=g_x(s)-g_y(s)$,
$M=\max_s h_s$ and $m=\min_s h_s$, so that $\rho_S(x,y)=(M-m)/2$. If $a,b$
realize the minimum that defines $\lambda_x$, then $g_x(a)+g_x(b)=d(a,b)$. Expanding yields
\[
 T_{ab}(x,y)=\lambda_x+\lambda_y-\min\{h_a,h_b\}
 \le\lambda_x+\lambda_y-m.
\]
Likewise, if $c,e$ attain the minimum that defines $\lambda_y$, then
\[
 T_{ce}(x,y)=\lambda_x+\lambda_y+\max\{h_c,h_e\}
 \le\lambda_x+\lambda_y+M.
\]
Since $g_y(a)+g_y(b)\ge d(a,b)$ and $g_x(c)+g_x(e)\ge d(c,e)$,
we have $h_a+h_b\le0\le h_c+h_e$, so $m\le0\le M$.
Therefore,
\[
 \Theta_S(x,y)-\lambda_x-\lambda_y
 \le\min\{M,-m\}\le\frac{M-m}{2}=\rho_S(x,y).
 \qedhere
\]
\end{proof}

Although $\Theta_S\le m^0_S$, the pseudometric $m^0_S$ can overestimate
resolved distances. To apply \Cref{lem:universal-buffer}, we need a
lower bound on these distances.
The next lemma bounds the excess by $3\tau$ and shows that shortening
every pendant height by at most $2\tau$ suffices. The resulting pendant model
is the pseudometric we use in the soundness proof.

\begin{lemma}\label{lem:projective-scaffold9}
Let $\tau\ge0$, let $S$ be a scaffold, and let $xy$ be a resolved pair. Then the residual
$r_{xy}=m_S^0(x,y)-d(x,y)$ satisfies
\begin{equation}\label{eq:dense9-residual}
 -2\tau\le r_{xy}\le
 \min\bigl\{3\tau,\ \lambda_x+\lambda_y,\ 2\tau+\min\{\lambda_x,\lambda_y\}\bigr\}.
\end{equation}
For $x\in W$, we put
\[
 c_x=\min\{\lambda_x,2\tau\},\qquad
 h_x=\lambda_x-c_x=(\lambda_x-2\tau)_+,
\]
with $u_+=\max\{0,u\}$, and define the \defi{pendant model} by $\widehat m_S(x,x)=0$ and
$\widehat m_S(x,y)=h_x+\rho_S(x,y)+h_y\quad(x\ne y)$.
Then $xy$ satisfies
\begin{equation}\label{eq:factor9-band}
 \widehat m_S(x,y)\le d(x,y)\le\widehat m_S(x,y)+6\tau.
\end{equation}
Moreover, $\widehat m_S$ is a pseudometric with hyperbolicity at most $\delta(d|_S)+2\tau\le3\tau$ on all points
consistent with $S$.
\end{lemma}

\begin{proof}
The lower bound in \eqref{eq:dense9-residual} follows
from joint consistency and \Cref{lem:dense9-theta}, since
$d(x,y)\le\Theta_S(x,y)+2\tau\le m_S^0(x,y)+2\tau$. The bound
$r_{xy}\le\lambda_x+\lambda_y$ is just $\rho_S(x,y)\le d(x,y)$
(\Cref{lem:dense9-core}). For the other two upper bounds, we distinguish
the cases $\rho_S(x,y)>\tau$ and $\rho_S(x,y)\le\tau$.

If $\rho_S(x,y)>\tau$, we choose distinct $u,v\in S$
such that $|a_x^{uv}-a_y^{uv}|=\rho_S(x,y)$,
as guaranteed by~\eqref{eq:rhoSalternative}. The matching sums $d(x,u)+d(y,v)$ and $d(x,v)+d(y,u)$ then
differ by $2|a_x^{uv}-a_y^{uv}|=2\rho_S(x,y)>2\tau$, so they cannot be the two
largest matching sums of a $\tau$-good quadruple. Hence
$d(x,y)+d(u,v)$ is at least the larger of these two sums minus $2\tau$, that is,
$d(x,y)\ge T_{uv}(x,y)-2\tau$. For this choice of $u,v$,
$T_{uv}(x,y)\ge\lambda_x+\lambda_y+\rho_S(x,y)=m_S^0(x,y)$, so
$r_{xy}\le2\tau$, which implies both remaining bounds.

If $\rho_S(x,y)\le\tau$, then, since $xy$ is resolved, the lower bound of
\Cref{lem:dense9-theta} gives
$d(x,y)\ge\Theta_S(x,y)-2\tau\ge\lambda_x+\lambda_y-2\tau$, and hence
$r_{xy}\le\rho_S(x,y)+2\tau\le3\tau$. Moreover, each function
$x\mapsto b_x^{uv}$ is $1$-Lipschitz, and hence so is their minimum
$x\mapsto\lambda_x$. Therefore, $\lambda_y-d(x,y)\le\lambda_x$, and
$r_{xy}\le2\lambda_x+\rho_S(x,y)\le2\lambda_x+\tau$. By symmetry, also
$r_{xy}\le\tau+2\min\{\lambda_x,\lambda_y\}$. Since
$\min\{3\tau,\tau+2\mu\}\le2\tau+\mu$ for every $\mu\ge0$, this proves
\eqref{eq:dense9-residual}.

To show~\eqref{eq:factor9-band}, observe that since $\widehat m_S(x,y)=m_S^0(x,y)-c_x-c_y$, we have
$d(x,y)-\widehat m_S(x,y)=c_x+c_y-r_{xy}$. The upper bound of
\eqref{eq:factor9-band} follows from $c_x,c_y\le2\tau$ and $r_{xy}\ge-2\tau$.
For the lower bound, we need $r_{xy}\le c_x+c_y$, and each of the three upper
bounds in \eqref{eq:dense9-residual} handles one case. If both heights are at
least $2\tau$, then $c_x+c_y=4\tau\ge3\tau$. If both are below $2\tau$, then
$c_x+c_y=\lambda_x+\lambda_y$. If, say, $\lambda_x\ge2\tau>\lambda_y$, then
$c_x+c_y=2\tau+\lambda_y$.

Adding a nonnegative pendant length at each point of a pseudometric preserves
the triangle inequality and adds the same amount to all matching sums of a
quadruple of distinct points. It leaves all defects unchanged, and
\Cref{lem:dense9-core} gives the hyperbolicity bound.
\end{proof}

\subsection{Repairing around a scaffold}\label{sec:static-repair}
For a scaffold $S$, we distinguish the following three sets.
\[
 \begin{split}
 I(S)&=\{x\in W: \delta(d|_{S\cup\{x\}})>\tau\},\\
 C(S)&=\{xy: x,y\notin I(S),\ \delta(d|_{S\cup\{x,y\}})>\tau\},\\
 B(S)&=\{xy: x,y\notin I(S),\ xy\notin C(S),\
                    \Theta_S(x,y)-d(x,y)>2\tau\}.
 \end{split}
\]
These are, respectively, the points that are inconsistent with $S$, the pairs of consistent points
that are jointly inconsistent with $S$, and the unresolved pairs.
By \eqref{eq:factor9-band}, the pendant model approximates $d$ from below on every
pair outside $C(S)\cup B(S)$ with both endpoints outside $I(S)$.
\begin{theorem}[Scaffold repair]\label{thm:dense9-static}
Let $\tau>0$ and let $S$ be a scaffold. There is a metric $D$ with
\[
 \delta(D)\le\delta(d|_S)+8\tau\le9\tau
\]
that differs from $d$ on at most $|I(S)|N+|C(S)|+|B(S)|$ entries.
\end{theorem}

\begin{proof}
On the points consistent with $S$, we keep all entries outside
$C(S)\cup B(S)$. The pendant model of \Cref{lem:projective-scaffold9} has
hyperbolicity at most $\delta(d|_S)+2\tau$ and satisfies \eqref{eq:factor9-band} on these resolved pairs.
Therefore, \Cref{lem:universal-buffer} with $\omega=6\tau$ yields a metric on
the consistent points that only changes entries in $C(S)\cup B(S)$ and has
hyperbolicity at most $\delta(d|_S)+8\tau$. The consistent points include
$S\neq \emptyset$, and we attach each inconsistent point
as a leaf, with positive leaf length, to an arbitrary consistent point. This
changes only entries incident with $I(S)$, and attaching leaves does not
increase the hyperbolicity.
\end{proof}

\subsection{Sampling the scaffold and holdout}\label{sec:geometric-sampling}
We first show how adding points to the scaffold reduces the number of
unresolved pairs.
Two unresolved pairs with a common endpoint form a \defi{wedge}.
At least one of the two other endpoints, when added to the scaffold,
resolves the opposite pair or makes it jointly inconsistent. Counting these wedges gives
a quadratic lower bound on the expected decrease in the number of unresolved pairs.

Two observations are immediate. First, a pair with an endpoint $x\in S$ is never
unresolved, since for any $v\in S\setminus\{x\}$, the anchors $(x,v)$ give
$T_{xv}(x,y)=d(x,y)$ by the triangle inequality. Second, enlarging the
scaffold can neither increase $\Theta_S$ nor restore joint consistency, so
$B(S')\subseteq B(S)$ whenever $S\subseteq S'$ are scaffolds.

The next lemma gives the argument illustrated in \Cref{fig:anchors}(b).

\begin{lemma}\label{lem:dense9-wedge}
If $i,j,k$ are distinct and $ij,ik\in B(S)$, then $ij\notin B(S\cup\{k\})$ or $ik\notin B(S\cup\{j\})$.
\end{lemma}
\begin{proof}
For $u\in S$, let $A^u_{xy}=d(x,y)-d(u,x)-d(u,y)$ be the Farris transform
at $u$. The three matching sums of $\{u,i,j,k\}$ equal
$A^u_{jk},A^u_{ik},A^u_{ij}$ up to the common additive constant
$d(u,i)+d(u,j)+d(u,k)$.

If $\{u,i,j,k\}$ is $\tau$-bad, then $i,j$ are not jointly consistent with
$S\cup\{k\}$ and $i,k$ are not jointly consistent with $S\cup\{j\}$.
Otherwise, the two largest of
$A^u_{ij},A^u_{ik},A^u_{jk}$ differ by at most $2\tau$, and therefore one of
\[
 \max\{A^u_{ik},A^u_{jk}\}-A^u_{ij},\qquad
 \max\{A^u_{ij},A^u_{jk}\}-A^u_{ik}
\]
is at most $2\tau$. Expanding the definitions shows that these are exactly
the prediction errors $T_{uk}(i,j)-d(i,j)$ and $T_{uj}(i,k)-d(i,k)$.
In the first case, adding $k$ makes $u,k$ available as anchors
and gives $\Theta_{S\cup\{k\}}(i,j)\le d(i,j)+2\tau$, so $ij$ is
resolved or jointly inconsistent. The second case is symmetric.
\end{proof}

\begin{lemma}[Expected decrease in the number of unresolved pairs]\label{lem:dense9-drift}
Let $M=|B(S)|$, and let $N_0\ge1$ be the number of points outside $S$. We add a
uniformly random point outside $S$ to the scaffold, and let $M'$ be the
resulting number of unresolved pairs, where we set $M'=0$ if the enlarged
scaffold is no longer $\tau$-hyperbolic. Then
\[
 \E[M-M'\mid S]\ge \frac{M^2}{N_0^2}.
\]
Now suppose we start with two distinct scaffold points and make independent
uniform draws from $W$ with replacement. We add each new point to the scaffold. Let
$M_j$ be the number of unresolved
pairs after $j$ draws, with $M_j=0$ once the scaffold contains a
$\tau$-bad quadruple or all points have been added. Then $\E M_j\le N^2/(j+2)$ for every $j\ge0$.
\end{lemma}
\begin{proof}
We call $(z,e)$ an \defi{incidence} if adding $z$ to the scaffold removes the
unresolved pair $e$. Both endpoints of each unresolved pair $ij$ give
incidences $(i,ij)$ and $(j,ij)$. By
\Cref{lem:dense9-wedge}, each wedge with center $i$ and leaves $j,k$ provides
one of the incidences $(j,ik)$ and $(k,ij)$, and each incidence $(z,ij)$ with
$z\notin\{i,j\}$ arises from at most two wedges, centered at $i$ and at $j$.
If there are $w$ wedges, we obtain at least $w/2$ further incidences.

Let $d_i$ be the number of unresolved pairs at $i\in W\setminus S$.
By Cauchy--Schwarz and $\sum_i d_i=2M$ we have
\[
w=\sum_i\binom{d_i}{2}=\frac12\left(\sum_i d_i^2-2M\right)
\ge\frac12\left(\frac{(2M)^2}{N_0}-2M\right)
=\frac{2M^2}{N_0}-M.
\] By monotonicity, adding a point creates no new unresolved pairs,
so $M-M'$ is at least the number of incidences of the added point.
Averaging over the $N_0$ choices gives
\[
 \E[M-M'\mid S]\ge\frac{2M+w/2}{N_0}
 \ge\frac{M^2}{N_0^2}.
\]

When sampling with replacement, the next point belongs to $W\setminus S$
with probability $N_0/N$ and is then uniform on this set. Otherwise the
scaffold does not change. The expected decrease in one draw, conditional
on $S$, is therefore at least
\[
 \frac{N_0}{N}\frac{M^2}{N_0^2}=\frac{M^2}{NN_0}\ge\frac{M^2}{N^2}.
\]
The last bound holds also after stopping, when $M=0$. Writing
$\mu_j=\E M_j$, we obtain $\mu_{j+1}\le\mu_j-\mu_j^2/N^2$ by Jensen's
inequality. If $\mu_{j+1}>0$, then
\[
 \frac1{\mu_{j+1}}\ge
 \frac1{\mu_j(1-\mu_j/N^2)}\ge\frac1{\mu_j}+\frac1{N^2}.
\]
Since $\mu_0\le\binom N2\le N^2/2$, iteration proves the claim.
Once an expectation is zero all subsequent counts vanish almost surely.
\end{proof}
A pair $xy$ may cease to be jointly consistent with $S$ before we have
sampled both $x$ and $y$. If $I(S)$ or $C(S)$ is large, we show that the
holdout $H$ is likely to contain a point of $I(S)$ or both endpoints of
a pair in $C(S)$.

\begin{proof}[Proof of \Cref{thm:subspace}]
The tester is nonadaptive and one-sided and has the stated complexity.
For $N\le p+h$ it checks the entire metric. Suppose $N>p+h$ and $d$ is
$\eps$-far from $\cH_{9\tau}$. Let $\beta=1/16$.

The first two draws coincide with probability $1/N$. Conditional on
their being distinct, we start the scaffold with these two points
and add the points in the next $p-2$ draws as in \Cref{lem:dense9-drift}.
If $P$ contains a $\tau$-bad quadruple, the tester rejects
(Case~1 of \Cref{fig:geometric-soundness}). Otherwise $S=P$ is a scaffold.
Since $\E M_{p-2}\le N^2/p$, Markov's inequality bounds the conditional
probability that $P$ is a scaffold with $|B(P)|>\beta\eps N^2$ by
$1/(\beta\eps p)\le1/12$.

Suppose $S=P$ is a scaffold with $|B(S)|\le\beta\eps N^2$. If also
$|I(S)|\le\beta\eps N$ and $|C(S)|\le\beta\eps N^2$, the scaffold repair
changes at most $3\beta\eps N^2<\eps\binom N2$ entries, contradicting
farness (Case~2a).

In Case~2b we use that the $h$ draws forming $H$ are independent of
$P$. If $|I(S)|>\beta\eps N$, the probability that none of them belongs
to $I(S)$ is at most $e^{-\beta\eps h}$. If $|C(S)|>\beta\eps N^2$,
we group the draws into $\lfloor h/2\rfloor$ disjoint pairs. Each pair
belongs to $C(S)$ with probability $2|C(S)|/N^2>2\beta\eps$, so the
probability that none does is at most $e^{-2\beta\eps\lfloor h/2\rfloor}$.
An inconsistent point or both endpoints of a pair in $C(S)$ suffice
for $S\cup H$ to contain a $\tau$-bad quadruple.

Since $2\eps\lfloor h/2\rfloor\ge48-\eps\ge47$, both failure probabilities
are at most $e^{-47/16}<1/16$. Counting even a repetition in the first
two draws as a failure, we obtain a total failure probability of at most
$1/N+1/12+1/16<1/6$, since $N>p+h\ge240$.
\end{proof}

\section{The sparse tester}\label{sec:sparse}
The subspace tester samples an optimal number of points and queries
every distance among them. The sparse tester of \Cref{thm:sparse}
checks quadruples through a common root $o$. For distinct
$x,y,z\in W\setminus\{o\}$, the defect
of $\{o,x,y,z\}$ is the gap between the two smallest Gromov products
$g_{xy},g_{xz},g_{yz}$ at $o$. If this gap exceeds $\tau$, the triangle
$xyz$ is $\tau$-bad.

Once the root distances and the distances among a set of anchors are
known, the distances from one further point to the anchors suffice to
check its triangle with every anchor pair. The sparse tester checks all
triangles within one sample and uses anchor pairs from that sample for
the remaining sampled points.

\begin{figure}[!b]
\centering\includegraphics[width=.83\linewidth]{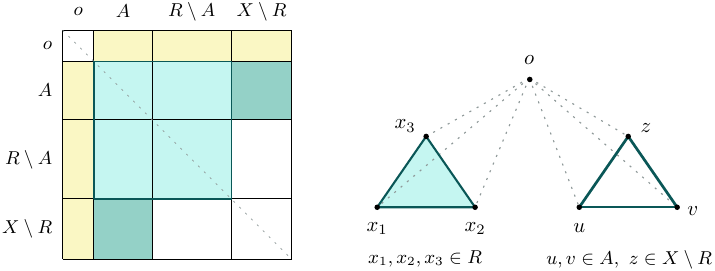}
\caption{The sparse tester queries the colored entries of the distance
matrix on the left and checks the two types of rooted quadruples on the right. Yellow
marks the distances from the root, light teal the
pairs within $R$, and dark teal the pairs between $A$ and $X\setminus R$.
Since both anchors belong to $R$, we know the distance between them.}
\label{fig:sparse-queries}
\end{figure}

\paragraph*{Sampling and distance queries.}
Let $\tau>0$ and $0<\eps\le1$. For $N<4$ we \textbf{accept}. Otherwise we fix a root $o\in W$.
Let $V=W\setminus\{o\}$, $n=N-1$ and $C=4000$. We set
\begin{equation}\label{eq:sparse-samples}
 r_A=\left\lceil\tfrac C2\eps^{-1/3}\right\rceil,\qquad
 r_R=\left\lceil C\eps^{-2/3}\right\rceil,\qquad
 r_X=\left\lceil C\eps^{-1}\right\rceil.
\end{equation}
If $r_R\ge n$, we read the whole metric and inspect every quadruple
through $o$. Otherwise we make $r_X$ independent uniform draws from $V$
with replacement. The sets of points in the prefixes of lengths
$r_A,r_R,r_X$ give $A\subseteq R\subseteq X$, respectively. We query
the distances from $o$ to $X$, the pairs in $R$, and the pairs between $A$
and $X\setminus R$ (\Cref{fig:sparse-queries}). The \defi{anchors} of the sparse tester
are the points of $A$. They serve as common reference points for the \defi{centers} in
$X\setminus R$. We inspect every quadruple formed by $o$ with three
distinct points of $R$ or with a center and two distinct anchors. In either case,
we \textbf{reject} if an inspected four-point defect exceeds $\tau$.
If all inspected quadruples are $\tau$-good, we \textbf{accept}.
The constructions below serve only to prove soundness.

Querying all pairs in $R$ allows us to detect $\tau$-bad triangles spread over
many points and pairs. If many $\tau$-bad triangles share a point, we can sample it
as a center and the other two points of one such triangle as anchors.
We query at most $r_A$ distances from each center to the anchors.
The three query sets are disjoint. We use $1+|X|$ points and make
\[
 |X|+\binom{|R|}{2}+|A|\,|X\setminus R|
 \ \le\ r_X+\binom{r_R}{2}+r_A(r_X-r_R)
\]
queries, since every point of $X\setminus R$ first appears after
position $r_R$. Both $r_R^2$ and $r_A r_X$ are of order $\eps^{-4/3}$.
For $n\le r_R$ we read the whole metric.

In either case we use $O(\min\{N^2,\eps^{-4/3}\})$ queries on
$O(\min\{N,\eps^{-1}\})$ points. The tester is nonadaptive and every
rejection exhibits a $\tau$-bad quadruple.

We query all distances in $R$, but using $R$ as the scaffold in
\Cref{thm:dense9-static} can leave too many unresolved pairs, even on a tree.
For integers $k,b\ge2$, we take $N=2kb$
leaves in $2k$ groups of $b$. We give every leaf a pendant edge of length one and join each group
vertex to a common central vertex by an edge of length $L>\tau$. A scaffold
with at most $k$ points misses at least $k$ groups. For two leaves $x,y$ in
a missed group, all their distances to the scaffold equal $2(L+1)$.
Since any two points of the scaffold are at distance at most $2(L+1)$, their predictor
exceeds $d(x,y)=2$ by at least $2L$. This leaves at least
$k\binom b2\ge N^2/(16k)$ pairs unresolved even on this tree.
For $k$ of order $\eps^{-2/3}$ this lower bound is of order
$\eps^{2/3}N^2$, whereas the scaffold argument would require
$O(\eps N^2)$ unresolved pairs. The larger sample $X$ has the right size for a
scaffold, but the tester does not query all distances needed to check
the hyperbolicity of $X$ or the consistency of its extensions.

For $N\ge4$, we will show that either the tester detects a $\tau$-bad triangle
with probability at least $11/12$ or we can obtain a metric in $\cH_{30\tau}$
by changing fewer than $\eps\binom N2$ distances.

We first specify a set $P\subseteq\binom V2$ of \defi{exceptional pairs}.
We allow the repair to change the entries on these pairs, although it
need not change all of them. We use the entries on the remaining pairs
$E=\binom V2\setminus P$ to construct the repair. We call these pairs
\defi{available}, and a triangle \defi{fully available} if all three
of its pairs lie in $E$.

Even when there are no fully available triangles, it may be impossible
to preserve every available entry. On four points $x,u,v,y$, let
$g_{xu}=g_{uv}=g_{vy}=L$ and $g_{xy}=0$, and let $P=\{xv,uy\}$.
A $\Gamma$-hierarchical completion $h$ preserving the three values $L$
satisfies $h_{xv}\ge L-\Gamma$ and then $h_{xy}\ge L-2\Gamma$.
For $L>2\Gamma\ge0$ it cannot preserve $g_{xy}$. Common heights
$2L$ and value zero on the two pairs in $P$ realize this example
by a metric, since all distances between distinct points are $2L$ or $4L$.

We therefore enlarge $P$ to a set $P_1$ and require the repair
to preserve every entry outside $P_1$. The following theorem bounds
the number of additional pairs needed.

\begin{theorem}[Repair of similarities and metrics]\label{thm:repair}
Let $V$ be a finite set with $n=|V|$. Let $g$ be a symmetric similarity
on $V$ satisfying, for prescribed heights $a_x\ge0$,
\begin{equation}\label{eq:box}
 g_{xx}=a_x,\qquad 0\le g_{xy}\le\min(a_x,a_y)\quad(x\ne y).
\end{equation}
Let $P\subseteq\binom V2$ be a set of exceptional pairs, $t\ge0$,
and $B$ a nonnegative integer. Suppose every pair outside $P$ lies
in at most $B$ $t$-bad triangles whose pairs all lie outside $P$.
There is a set $P_1\supseteq P$ with
\begin{equation}\label{eq:structural-support}
 |P_1|\le 5nB+9|P|
\end{equation}
and a $4t$-hierarchical similarity $h$ satisfying \eqref{eq:box} at the same heights,
agreeing with $g$ on the \defi{protected pairs}
$E_1=\binom V2\setminus P_1$. Suppose in addition that $t>0$ and
$g$ consists of the Gromov products of a strict metric $d$ on
$V\cup\{o\}$ at a root $o\notin V$, with $a_x=d(o,x)$. Then there is
a strict metric $D$ on this set with $D(o,x)=a_x$ for all $x\in V$,
$D=d$ on $E_1$, and $\delta_o(D)\le5t$.
\end{theorem}

The bound depends on $P$ only through $|P|$, even if all the
exceptional pairs share an endpoint. We construct the similarity $h$ in
\Cref{sec:hierarchy} and the metric $D$ in \Cref{sec:metric}.

\begin{figure}[!t]
\centering\includegraphics[width=.99\linewidth]{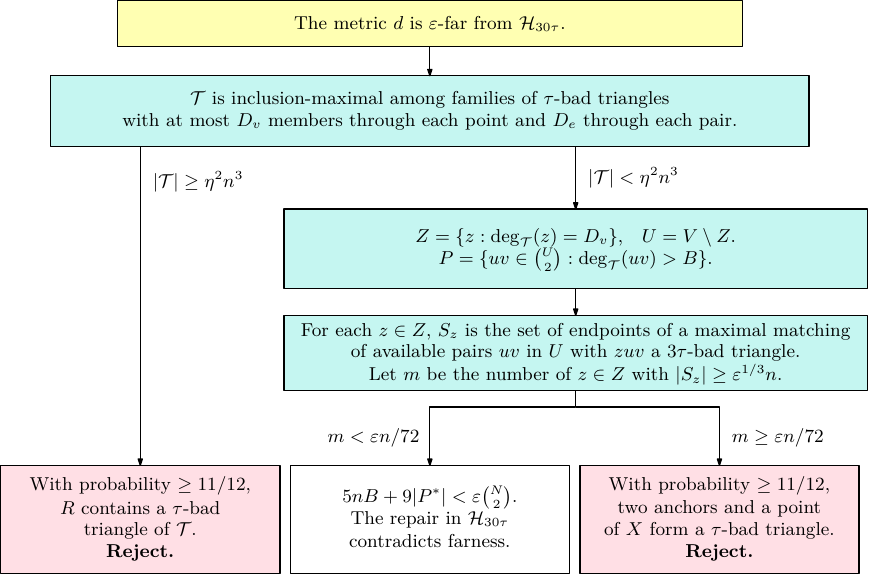}
\caption{The flowchart shows the soundness proof of the sparse tester for $r_R<n$.
For a point or pair, $\deg_{\mathcal T}$ is the number of triangles of $\mathcal T$
containing it. Here $\eta=\eps/1000$, $B=\lfloor\eta n\rfloor$ and $D_v,D_e$
are given in~\eqref{eq:sparse-degrees}. We obtain $P^*$ from $P$ by adding all pairs
in $Z$ and all pairs $zu$ with $z\in Z$ and $u\in S_z$.
If $|\mathcal T|<\eta^2n^3$ and $m<\eps n/72$, the repair of \Cref{thm:repair}
contradicts farness. In either of the other cases the tester finds a $\tau$-bad
triangle with probability at least $11/12$.}
\label{fig:sparse-soundness}
\end{figure}

For the soundness proof when $r_R<n$, we put $\eta=\eps/1000$ and fix an inclusion-maximal family $\mathcal T$
of distinct $\tau$-bad triangles with at most $D_v$ triangles through
each point and at most $D_e$ through each pair, where
$D_v=\lceil\eta^{4/3}n^2\rceil$ and $D_e=\lceil\eta^{2/3}n\rceil$
(\Cref{fig:sparse-soundness}). Every $\tau$-bad triangle outside
$\mathcal T$ contains a point or pair already at its bound. If
$|\mathcal T|\ge\eta^2n^3$, then $R$ contains a triangle of $\mathcal T$ with
probability at least $11/12$. Otherwise few points attain their bound. Let $Z$ be
the set of these points and put $U=V\setminus Z$. Let $P$ consist of
the pairs in $U$ that occur in more than $B$ triangles of $\mathcal T$,
where $B=\lfloor\eta n\rfloor<D_e$. Every fully available $\tau$-bad triangle in $U$ then
belongs to $\mathcal T$, so each available pair in $U$ lies in at most
$B$ such triangles.

For each $z\in Z$, we consider the available pairs $uv$ in $U$ for which
$zuv$ is $3\tau$-bad. We take a maximal matching of these pairs and let
$S_z$ be its set of endpoints. Every such pair meets $S_z$. We enlarge
$P$ to $P^*$ by adding the pairs from each $z$ to $S_z$ and all pairs
within $Z$. Every $3\tau$-bad triangle avoiding $P^*$ now lies in $U$,
so each pair outside $P^*$ belongs to at most $B$ such triangles.
Applying \Cref{thm:repair} at $t=3\tau$ gives a metric of rooted
hyperbolicity at most $15\tau$, hence global hyperbolicity at most
$30\tau$ by the base-point lemma (\Cref{lem:rootcompare}).

We call the matching at $z$ \defi{large} if $|S_z|\ge\eps^{1/3}n$.
In the case $|\mathcal T|<\eta^2n^3$, if $d$ is $\eps$-far from $\cH_{30\tau}$, the bound on the number of
changed entries implies that at least $\eps n/72$ points $z\in Z$ have
a large matching. For each such $z$, we show that at least $|S_z|^2/16$
pairs in $S_z$ form a $\tau$-bad triangle with $z$. It suffices for
$X$ to contain $z$ and for $A$ to contain both endpoints of one of these pairs.

\subsection{Sampling the \texorpdfstring{$\tau$}{tau}-bad triangles}\label{sec:sparse-test}
The following estimate applies to triples among the first $r_R$ draws
and pairs among the $r_A$ anchor draws. Its triangle case uses the
second-moment argument of~\cite{BKW}.
Overlaps in one or two draw positions account for the incidence
bounds at points and pairs.

\begin{lemma}\label{lem:sparse-iid}
Let $\mathcal F$ consist of $M>0$ distinct $j$-element subsets of an
$n$-point set, where $j\ge1$. For $1\le i\le j$, suppose each
$i$-element set lies in at most $\Delta_i$ members, with $\Delta_j=1$.
After $b\ge j$ independent uniform draws, the probability that the
sample contains no member is at most
\[
 \frac1M\sum_{i=1}^j\binom ji\Delta_i
              \left(\frac{n}{b-j+1}\right)^i .
\]
\end{lemma}
\begin{proof}
Let $Y$ be the number of $j$-element sets of draw positions at which the
sampled points form a member of $\mathcal F$. Then $\E Y=\binom bj j!M/n^j$, and the indicators for
disjoint sets of positions are independent. Suppose the points drawn at the
positions in $I$ form a member of $\mathcal F$. There are $\binom ji\binom{b-j}{j-i}$ sets
$J$ sharing exactly $i\ge1$ positions with $I$. The points at the shared positions
are distinct, so at most $\Delta_i$ members contain them. The
conditional probability that the points at the positions in $J$ also form a
member is therefore at most $(j-i)!\Delta_i/n^{j-i}$. The variance of $Y$
is at most the sum, over overlapping $I,J$, of the probabilities that both
sets of positions give members of $\mathcal F$. Using
$\binom{b-j}{j-i}\le\binom{b-i}{j-i}$ gives
\[
 \Prb(Y=0)\le\frac{\operatorname{Var}Y}{(\E Y)^2}
 \le \frac1M\sum_{i=1}^j\binom ji\frac{\Delta_i n^i}{b(b-1)\cdots(b-i+1)}.
\]
Each factor in the denominator is at least $b-j+1$.
\end{proof}

\begin{figure}[!htbp]
\centering\includegraphics[width=.86\linewidth]{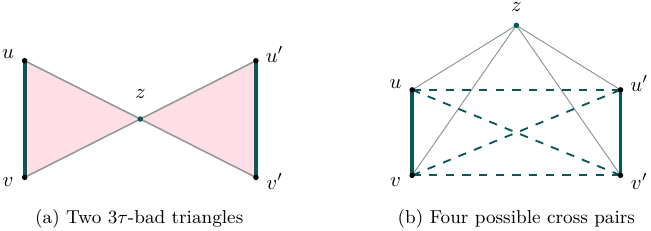}
\caption{The shaded triangles on the matching edges $uv,u'v'$ are
$3\tau$-bad. If the four triangles among their endpoints are
$\tau$-good, at least one dashed cross pair on the right forms a
$\tau$-bad triangle with $z$.}
\label{fig:sparse-witnesses}
\end{figure}

For $z\in Z$, each matching edge gives a $3\tau$-bad triangle.
A \defi{cross pair} of two matching edges has one endpoint on each edge.
If all four triangles among the endpoints are $\tau$-good, at least one of
the four cross pairs forms a $\tau$-bad triangle with $z$ (\Cref{fig:sparse-witnesses}).

\begin{lemma}\label{lem:twomargin}
Let $z,u,v,u',v'$ be distinct and $\tau\ge0$. If $zuv$ and $zu'v'$
are $3\tau$-bad and all triangles on $u,v,u',v'$ are $\tau$-good,
some pair in $\{u,v\}\times\{u',v'\}$ forms a $\tau$-bad triangle
with $z$.
\end{lemma}
\begin{proof}
Let $f_w=g_{zw}$ for the four endpoints. Suppose all four
triangles formed by $z$ and a cross pair are $\tau$-good. We can label
the edges and their endpoints so that $f_u$ is the smallest of the
four values. The triangles $zuu',zvu'$ give
$g_{uu'},g_{vu'}\ge f_u-\tau$, and $uvu'$ then gives
$g_{uv}\ge f_u-2\tau$, so $g_{uv}$ cannot be the smallest entry
of the $3\tau$-bad triangle $zuv$. Its smallest entry is $f_u$, so
$f_v,g_{uv}>f_u+3\tau$.

For $w\in\{u',v'\}$, if $f_w>f_u+3\tau$, the $\tau$-good
triangles $zuw,zvw$ give $g_{uw}\le f_u+\tau$ and $g_{vw}>f_u+2\tau$.
Since $uvw$ is $\tau$-good, we would have $g_{uw}>f_u+\tau$. Thus
$f_{u'},f_{v'}\in[f_u,f_u+3\tau]$. Since $f_v$ exceeds both,
\[
 g_{u'v'}\ge\min(g_{vu'},g_{vv'})-\tau
          \ge\min(f_{u'},f_{v'})-2\tau .
\]
If $g_{u'v'}$ is smallest, the gap is at most $2\tau$. Otherwise
it is at most $|f_{u'}-f_{v'}|\le3\tau$. Both contradict the choice of
$zu'v'$.
\end{proof}

\begin{corollary}\label{cor:matching-witnesses}
Let $U\subset V$, $z\in V\setminus U$ and $P\subseteq\binom U2$.
Suppose each available pair in $U$ is in at most $B$ fully available
$\tau$-bad triangles in $U$. Let $\mathcal M$ be a maximal matching
in the graph on $U$ whose edges are the available pairs $uv$ for which
$zuv$ is $3\tau$-bad. If $|\mathcal M|=\mu$, its endpoints cover the graph and span at least
\begin{equation}\label{eq:row-count}
 \mu+\binom{\mu}{2}-|P|-\mu B
\end{equation}
distinct available pairs that form a $\tau$-bad triangle with $z$.
\end{corollary}
\begin{proof}
The endpoints of a maximal matching form a vertex cover. Among the
$\binom\mu2$ pairs of matching edges, at most $|P|$ have a cross pair in
$P$, since each cross pair determines its two matching edges. For each
remaining pair of edges, all six pairs of endpoints are available.
A $\tau$-bad triangle among the four endpoints contains a matching edge,
and its third point determines the other edge. This excludes at most
$\mu B$ further pairs of matching edges. By \Cref{lem:twomargin}, each
remaining pair of edges gives a distinct available cross pair forming a
$\tau$-bad triangle with $z$. The $\mu$ matching edges also form
$\tau$-bad triangles with $z$.
\end{proof}

The factor three in \Cref{lem:twomargin} cannot be decreased. In units of
$\tau>0$, we take disjoint pairs $u_i v_i$ with $g_{zu_i}=0$ and
$g_{zv_i}=g_{u_i v_i}=3$. We set $g_{v_i v_j}=2$ for $i\ne j$ and all
other similarities between distinct endpoints to one. Every
triangle among the endpoints is $1$-good. The only $1$-bad triangles
through $z$ use matching edges and have gap three. Common heights of
six realize these products by a metric, since all distances between distinct points other than the root lie in
$[6,12]$.

\begin{proof}[Proof of \Cref{thm:sparse}]
We use $C=4000$ in \eqref{eq:sparse-samples} and put $\eta=c\eps$ with
$c=1/1000$. We verify the numerical estimates together below.
Suppose $d$ is $\eps$-far from $\cH_{30\tau}$. We may assume
$r_R<n$, since acceptance after reading the whole metric gives
$\delta(d)\le2\delta_o(d)\le2\tau$ by the base-point lemma.
Let $\mathcal T$ be an inclusion-maximal family
of $\tau$-bad triangles with at most $D_v$ members
through each point and at most $D_e$ through each pair, where
\begin{equation}\label{eq:sparse-degrees}
 D_v=\lceil\eta^{4/3}n^2\rceil,\qquad
 D_e=\lceil\eta^{2/3}n\rceil .
\end{equation}
We choose $\mathcal T$ and all matchings below independently of the
sample and put $M=|\mathcal T|$.

First suppose $M\ge\eta^2n^3$. Put $u=\eta^{2/3}n$ and
$K=Cc^{2/3}$. Then $M\ge u^3$ and $u>r_R\eta^{2/3}\ge K$.
The ceilings give $D_v\le(1+1/K)u^2$, $D_e\le(1+1/K)u$.
Also $(r_R-2)\eta^{2/3}\ge K-2c^{2/3}\ge K-1$.
Applying \Cref{lem:sparse-iid} to the first $r_R$ draws with $j=3$
and incidence bounds $D_v,D_e,1$, we obtain
\[
 \Prb(R\text{ contains no member of }\mathcal T)
 \le (1+1/K)\bigl[(1+1/(K-1))^3-1\bigr].
\]

Now let $M<\eta^2n^3$. Let $Z$ consist of the points in exactly
$D_v$ triangles of $\mathcal T$, and put $U=V\setminus Z$. Let
$P$ consist of the pairs in $\binom U2$ that occur in more than
$B=\lfloor\eta n\rfloor$ triangles of $\mathcal T$. Each triangle
has three points and three pairs, giving
\begin{equation}\label{eq:sparse-core}
 |Z|\le 3M/D_v<3\eta^{2/3}n,\qquad
 |P|\le 3M/(B+1)<3\eta n^2 .
\end{equation}
In $U$, every fully available $\tau$-bad triangle belongs to $\mathcal T$.
Its points have degree below $D_v$ and its pairs have degree at most
$B<D_e$, so inclusion-maximality forces its membership.
Each available pair in $U$ therefore belongs to at most $B$ such triangles.

For each $z\in Z$, let $S_z$ be the endpoints
of a maximal matching of the available pairs $uv$ in $U$ for which
$zuv$ is $3\tau$-bad.
We add to $P$ all pairs within $Z$ and the pairs $zu$ for $u\in S_z$.
The resulting set $P^*$ has size
\begin{equation}\label{eq:sparse-covers}
 |P^*|=|P|+\binom{|Z|}{2}+\sum_{z\in Z}|S_z|.
\end{equation}
Every $3\tau$-bad triangle with all three pairs outside $P^*$ lies
in $U$. Indeed, a triangle through two points of $Z$ contains a pair
in $\binom Z2$. For a $3\tau$-bad triangle meeting just $z\in Z$,
the opposite edge either lies in $P$ or meets $S_z$. In the latter
case the pair joining $z$ to that endpoint lies in $P^*$. Within $U$,
every $3\tau$-bad triangle is $\tau$-bad, so each pair outside $P^*$
lies in at most $B$ $3\tau$-bad triangles avoiding $P^*$.

Let $m$ be the number of points $z\in Z$ with a large matching,
that is, with $|S_z|\ge\eps^{1/3}n$.
Their endpoint sets contribute at most $mn$ to \eqref{eq:sparse-covers}.
The smaller sets contribute at most
$|Z|\eps^{1/3}n\le3c^{2/3}\eps n^2$. Applying \Cref{thm:repair} at
$t=3\tau$ with $P^*$ as the set of exceptional pairs gives a
metric $D$ with the original distances from $o$ and
$\delta_o(D)\le5t=15\tau$. Hence $D\in\cH_{30\tau}$ by
\Cref{lem:rootcompare}. By \eqref{eq:sparse-core} and \eqref{eq:sparse-covers},
using $\eps\le1$, the number of changed distances is at most
\[
 5nB+9|P^*|\le 9mn+
 \left(32c+27c^{2/3}+\tfrac{81}{2}c^{4/3}\right)\eps n^2 .
\]
The coefficient in parentheses is less than $5/16$. Farness requires at
least $\eps\binom N2$ changes. For the later application to similarities
on $V$, we use only the weaker lower bound $\eps\binom n2$.
Since $n>r_R\ge C\ge8$, even this is at least $7\eps n^2/16$.
It follows that $m\ge\eps n/72$.

Let $H=C/2-1$. From the prefix lengths and $\eps\le1$ we have
$\eps(r_X-r_A)\ge H$ and $\eps^{1/3}(r_A-1)\ge H$.
The probability that the draws after the anchor prefix miss all $m$
points of $Z$ with large matchings is therefore at most
$e^{-(r_X-r_A)m/n}\le e^{-H/72}$.
Otherwise let $z$ be the first of those points sampled after the
anchor prefix. Its choice depends only on these later draws, so
conditional on $z$ the anchor draws remain independent and uniform.

Put $k=|S_z|\ge\eps^{1/3}n$. Since $k\le n$ and $\eps n^2\le k^2$,
the bounds on $|P|$ and $B$ give $|P|+kB/2\le4c\eps n^2\le k^2/16$.
The matching has $\mu=k/2$ edges, with $\mu+\binom{\mu}{2}\ge k^2/8$.
By \eqref{eq:row-count} there are at least $k^2/16$ pairs in $S_z$
that form $\tau$-bad triangles with $z$. Their graph has maximum
degree at most $k$. Since $(r_A-1)k/n\ge H$, \Cref{lem:sparse-iid}
with $j=2$ bounds the conditional probability that $A$ contains
none of these pairs by
\[
 16\left(\frac{2n}{(r_A-1)k}+\frac{n^2}{(r_A-1)^2k^2}\right)
 \le 16(2/H+1/H^2).
\]
If $A$ contains such a pair, its endpoints lie in $U$ and are distinct from $z$.
If $z\in R$, all three pairs lie in $R$. Otherwise
$z\in X\setminus R$, and its two distances to the anchors were
queried. The tester therefore checks the $\tau$-bad quadruple through $o$.

For the stated constants, $K=40$, $H=1999$, $2c^{2/3}\le1$ and
$4c<1/16$. The coefficient of $\eps n^2$ in the bound on the number of changes is
$32/1000+27/100+81/20000<5/16$. For $M\ge\eta^2n^3$ the failure probability is at most
$(41/40)[(40/39)^3-1]<1/12$. For $M<\eta^2n^3$ it is at most
$e^{-H/72}+16(2/H+1/H^2)<1/12$.
\end{proof}

\subsection{Repairing the similarities}\label{sec:hierarchy}
We construct the $4t$-hierarchical similarity $h$ of \Cref{thm:repair} for $t\ge0$. Let
$P$ be the set of exceptional pairs and $E=\binom V2\setminus P$ the
set of available pairs. Each edge of the graph $(V,E)$ belongs to
at most $B$ $t$-bad triangles in this graph. We call two points
\defi{available neighbors} if their pair lies in $E$, and write
$p_x$ for the degree of $x$ in $(V,P)$, that is, the number of
exceptional pairs incident with $x$. For $n<3$ there are no
triples of distinct points in $V$ and both assertions follow by
keeping the input. Assume $n\ge3$.

In a $t$-hierarchical similarity, a common neighbor $w$ gives
$g_{xy}\ge\min(g_{xw},g_{wy})-t$. In the input, at most $B$ common
available neighbors can violate this inequality on an available pair $xy$.
If $B+1$ of them have $g_{xw},g_{wy}\ge\lambda$, then
$g_{xy}\ge\lambda-t$. To ensure that we have enough such neighbors,
we choose a \defi{cap} $c_x$ at each point $x$
and clip each similarity $g_{xy}$ for $x\ne y$ to $\min(g_{xy},c_x,c_y)$.
If $c_x>0$, we require at least $K_x$ available neighbors $w$ for which
the clipped similarity equals $c_x$.

To choose $K_x$, we consider a walk of at most four available edges.
Let $x$ be a point where
$p_x$ is maximal on the walk. Each edge rules out at most $B$ neighbors
by $t$-bad triangles, and each other point $y$ on the walk rules out at
most $p_y\le p_x$ neighbors $w$ for which $yw\in P$. To leave $B+1$
choices we take
\begin{equation}\label{eq:K}
 K_x=(B+1)+4(B+p_x).
\end{equation}
Starting with $V$, we process zero and the distinct positive similarities
on $E$ in increasing order. At level $\lambda$ we retain only the available
edges of similarity strictly greater than $\lambda$. As long as some point $x$
has fewer than $K_x$ remaining neighbors, we remove it and set $c_x=\lambda$.
We proceed to the next level with the remaining points. This is the deletion
procedure for degree cores~\cite{MatulaB83,Seidman83}, with a degree requirement
depending on the point. The last level removes every remaining point. We put
\begin{equation}\label{eq:clipping}
 s_{xy}=\min(g_{xy},c_x,c_y)\quad(x\ne y),\qquad s_{xx}=a_x .
\end{equation}
If $s_{xy}<\min(s_{xz},s_{zy})-t$, then $s_{xy}$ is below both
endpoint caps, so $s_{xy}=g_{xy}$. Since $g_{xz}\ge s_{xz}$ and
$g_{zy}\ge s_{zy}$, this triangle was already $t$-bad in $g$.
The bound $B$ therefore holds for the clipped similarities on $E$.

\begin{figure}[!b]
\centering\includegraphics[width=.93\linewidth]{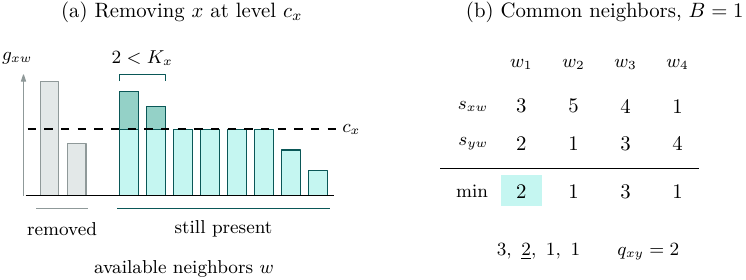}
\caption{(a) The bars give $g_{xw}$ on available pairs incident with
$x$. Only the two dark tips correspond to pairs counted when
$x$ is removed. (b) Each column gives $s_{xw}$ and $s_{yw}$ for one
common neighbor $w$. With $B=1$, the second-largest column minimum gives $q_{xy}=2$.}
\label{fig:cores}
\end{figure}

\begin{lemma}\label{lem:caps}
If $c_x>0$, at least $K_x$ available neighbors $w$ have $s_{xw}=c_x$.
Moreover, $P_1=P\cup\{xy\in E:s_{xy}<g_{xy}\}$ satisfies
\eqref{eq:structural-support}.
\end{lemma}
\begin{proof}
Just before the positive level $c_x$ is processed, $x$ has at least
$K_x$ remaining neighbors. Their edge values are at least $c_x$ and
their caps will also be at least $c_x$. This proves the first assertion
and gives $c_x\le a_x$ by the height bound on $g_{xw}$.

We count each available pair $xy$ with $s_{xy}<g_{xy}$ when its first
endpoint is removed, using the removal order even when the caps are
equal. If this endpoint is $x$, then $y$ was still present and
$g_{xy}>c_x$. Fewer than $K_x$ such neighbors remained when $x$
was removed (\Cref{fig:cores}(a)). Pairs joining $x$ to previously
removed points were already counted at those points.
Since $\sum_x p_x=2|P|$, this gives
\begin{equation}\label{eq:cap-support}
 |P_1|\le |P|+\sum_x(K_x-1)=5nB+9|P|.
\end{equation}
\end{proof}

On the protected pairs $E_1=\binom V2\setminus P_1$ the clipped
similarity still equals $g$. To determine $h_{xy}$ for $xy\in P_1$, we use the
clipped values on all of $E$. Write $N[x]$ for $x$ together with its
available neighbors. For $x\ne y$, let $q_{xy}$ be the largest
level $\lambda\ge0$ at which $s_{xw},s_{yw}\ge\lambda$ for at least
$B+1$ distinct $w\in N[x]\cap N[y]$, or zero if this intersection
has at most $B$ points. In other words,
\begin{equation}\label{eq:pivots}
 q_{xy}=\ord_{B+1}\bigl\{\min(s_{xw},s_{yw}):w\in N[x]\cap N[y]\bigr\},
\end{equation}
the $(B+1)$st largest value, counting ties with multiplicity
(\Cref{fig:cores}(b)).

On an available pair, $q_{xy}>s_{xy}+t$ would give $B+1$ fully
available $t$-bad triangles. For $w=x$ or $w=y$, the minimum in
\eqref{eq:pivots} is $s_{xy}$.
It follows that $q_{xy}-t\le s_{xy}=g_{xy}$ on every protected
pair. With $u_+=\max\{u,0\}$, we put $h_{xx}=a_x$ and set
\begin{equation}\label{eq:h}
 h_{xy}=
 \begin{cases}
 g_{xy}=s_{xy}, &xy\in E_1,\\
 (q_{xy}-t)_+, &xy\in P_1 .
 \end{cases}
\end{equation}
For $x\ne y$, every minimum in \eqref{eq:pivots} is bounded by
both endpoint caps, even when $w=x$ or $w=y$. Hence
\begin{equation}\label{eq:uniform-consensus-lower}
 q_{xy}-t\le h_{xy}\le\min(c_x,c_y)\qquad(x\ne y).
\end{equation}

We use a walk from $x$ to $y$ to find $B+1$ points $w\in N[x]\cap N[y]$ for
which we can bound $s_{xw}$ and $s_{yw}$ from below. The improved
estimate for walks of length four will be used in \Cref{sec:metric}
to bound $\delta_o(D)$.

\begin{lemma}\label{lem:retained-walk}
Let a walk in $(V,E)$ from $x$ to $y\ne x$ have $\ell\le4$ edges of
clipped similarity at least $u>0$. Then
\begin{equation}\label{eq:walkq}
 q_{xy}\ge u-\ell t .
\end{equation}
For $\ell=4$ the bound improves to $u-3t$ if the maximum of $p_i$
over points $i$ on the walk is attained at an interior point. The same
improvement holds if $p_x$ is maximal and the first edge has clipped
similarity at least $u+t$, or if $p_y$ is maximal and the last edge does.
\end{lemma}
\begin{proof}
We start at an occurrence of a point $i$ with $p_i$ maximal on the walk,
choosing the indicated occurrence for the improved bound. Its cap is at
least $u$. Of its $K_i$ neighbors $w$ at the cap, at most $\ell p_i$
satisfy $jw\in P$ for some other point $j$ of the walk. Among the remaining neighbors at most
$\ell B$ give a $t$-bad triangle in $s$ with a walk edge. At least
$B+1$ choices remain. For each such $w$, we start with $s_{iw}=c_i$
and follow the walk in each direction from $i$. On a step from $j$
to $k$ we have
\begin{equation}\label{eq:walk-step}
 s_{kw}\ge\min(s_{jw},s_{jk})-t .
\end{equation}
The height bounds give the same inequality for $w=j$ or $w=k$.
Since each edge has clipped similarity at least $u$, induction gives
$s_{jw}\ge u-dt$ at the point $j$ after $d$ steps from $i$.
In particular, $s_{xw},s_{yw}\ge u-\ell t$ for at least $B+1$ choices of $w$.
From an interior occurrence on a four-edge walk each endpoint is at
most three steps away.
In the endpoint case we orient the walk from the specified endpoint.
If $ij$ is the first edge, then $s_{iw}=c_i\ge s_{ij}\ge u+t$,
so $s_{jw}\ge u$ by \eqref{eq:walk-step}. The remaining three steps
give the bound $u-3t$ at the other endpoint.
\end{proof}

To show that $h$ is $4t$-hierarchical, we take distinct $x,z,y$ and put
$v=\min(h_{xz},h_{zy})$. It suffices to consider $v>4t$. For each of
the pairs $ij\in\{xz,zy\}$, if $ij\in E_1$, then $s_{ij}=h_{ij}\ge v$.
If $ij\in P_1$, then $q_{ij}\ge v+t$ by \eqref{eq:h}, so some
$w\in N[i]\cap N[j]$ satisfies $s_{iw},s_{wj}\ge v+t$.
Joining the two walks and omitting any diagonal steps gives a walk
of length at most three with clipped similarities at least $v$ if
either pair is protected. If both pairs lie in $P_1$, the walk has
length at most four with clipped similarities at least $v+t$. In both
cases \eqref{eq:walkq} gives $q_{xy}\ge v-3t$, and
\eqref{eq:uniform-consensus-lower} gives $h_{xy}\ge v-4t$.
Thus $h$ is $4t$-hierarchical. It agrees with $g$ on $E_1$ by
construction and satisfies \eqref{eq:box} at the original heights since $c_x\le a_x$.

\subsection{Realizing the protected distances}\label{sec:metric}
The similarity $h$ preserves the original heights and the products
on the protected pairs $E_1$. The height bounds and the hierarchical inequality
alone do not ensure that the inverse distance array is a metric. For example,
the similarities $3/2,3/2,1/2$ at common height two form a $1$-good triangle,
but the corresponding distances $1,1,3$ violate the triangle inequality.

Suppose $g$ comes from a strict metric $d$, with $a_x=d(o,x)$. We give the
protected pairs and all pairs incident with $o$ their lengths in $d$, and let
$d^0$ be the shortest-path metric on this graph. The triangle
inequality for $d$ gives $d^0=d$ on every edge. Any metric preserving
these lengths is at most $d^0$, since each path bounds the distance
between its endpoints. Since the distances from $o$ are fixed, the Gromov
products of any such metric are at least the corresponding products
$g^0_{xy}=(a_x+a_y-d^0(x,y))/2$ of $d^0$ at $o$.
For $\Gamma\ge0$, a \defi{$\Gamma$-hierarchical majorant} of $g^0$ is
a $\Gamma$-hierarchical similarity $b$ with $b_{xx}=a_x$ and
$b_{xy}\ge g^0_{xy}$ for all $x,y$. We seek such a majorant agreeing
with $g^0$ on $E_1$. If one exists, the least one at this threshold
also agrees on $E_1$. Its inverse will give a pseudometric, and a
strict metric if the threshold is positive.

Let $b$ be the least $\Gamma$-hierarchical majorant of $g^0$.
Equivalently, $-2b$ is the
greatest minorant of $-2g^0$ with diagonal $-2a_x$
satisfying the ultrametric inequality with additive error $2\Gamma$
(see~\cite[Theorem~10.4]{DressHKMS12}). We give the construction
and the proof of metricity in terms of Gromov products
(see also~\cite{Dress02}).

We start with $b^0=g^0$ and, for all $x,y\in V$, set
\begin{equation}\label{eq:envelope}
 b^{j+1}_{xy}=\max\left\{b^j_{xy},\,
 \max_{z\in V}\bigl(\min(b^j_{xz},b^j_{zy})-\Gamma\bigr)\right\}.
\end{equation}
The entries never decrease and satisfy \eqref{eq:box} at every step.
In fact, the iteration stabilizes, since every entry is an initial
value minus a nonnegative integer multiple of $\Gamma$, and only
finitely many such values lie in the prescribed bounds. At this
stage the hierarchy inequalities hold. Conversely, every
$\Gamma$-hierarchical majorant with diagonal $a_x$ dominates the
iterates by induction, since terms with $z=x$ or $z=y$ cannot increase
$b^j_{xy}$ for $x\ne y$. The iteration therefore gives $b$.

\begin{lemma}\label{lem:envelope}
The inverse distance array of $b$ with the prescribed root distances is
a pseudometric of rooted hyperbolicity at most $\Gamma$, and a strict
metric if $\Gamma>0$. If a $\Gamma$-hierarchical majorant of $g^0$
agrees with $g^0$ on $E_1$, then this inverse preserves every
protected distance.
\end{lemma}
\begin{proof}
Let $u_{xx}=a_x$ and
$u_{xy}=\max\{g^0_{xy},\min(a_x,a_y)-\Gamma\}$ for $x\ne y$.
This majorizes $g^0$ and satisfies \eqref{eq:box}. For distinct $x,y,z$, its height bounds
give
\[
 \min(u_{xz},u_{zy})\le\min(a_x,a_y)\le u_{xy}+\Gamma .
\]
Thus $u$ is $\Gamma$-hierarchical, and $g^0\le b\le u$ gives the
height bounds and diagonal for $b$.

To prove the triangle inequalities inside $V$, we first show
\begin{equation}\label{eq:envtransport}
 b_{xy}\ge b_{xz}+g^0_{zy}-a_z .
\end{equation}
Fix $z,y$ and put $\eta=g^0_{zy}-a_z\le0$. The inequality for
$b^0=g^0$ is the triangle inequality for $d^0$. If it holds at
stage $j$ for every $x$, then for each $w$,
\[
 \min(b^j_{xw},b^j_{wy})
 \ge\min(b^j_{xw},b^j_{wz}+\eta)
 \ge\min(b^j_{xw},b^j_{wz})+\eta.
\]
Comparing the updates for $xy$ and $xz$ proves the induction step
and hence \eqref{eq:envtransport}.

We need $b_{xy}\ge b_{xz}+b_{zy}-a_z$. If either of the two terms
$b_{xz},b_{zy}$ is unchanged from $g^0$, we use \eqref{eq:envtransport},
interchanging $x$ and $y$ if needed. If both entries have increased, $b\le u$ bounds both
terms by $a_z-\Gamma$, so
\[
 b_{xz}+b_{zy}-a_z\le\min(b_{xz},b_{zy})-\Gamma\le b_{xy}.
\]
This proves the triangle inequalities inside $V$. Those through $o$ follow from
$0\le b_{xy}\le\min(a_x,a_y)$, and the hierarchy of $b$ gives the rooted bound. For $x\ne y$,
\[
 a_x+a_y-2b_{xy}\ge
 \min\{d^0(x,y),\,|a_x-a_y|+2\Gamma\}.
\]
The right-hand side is positive for $\Gamma>0$, as are all
distances from $o$ to $V$. Finally $b$ lies between $g^0$ and any $\Gamma$-hierarchical
majorant of $g^0$, so it agrees on every pair where the two agree.
\end{proof}

In fact, there is a pseudometric of rooted hyperbolicity at most
$\Gamma$ preserving $E_1$ and the root distances if and only if $b=g^0$
on $E_1$. Indeed, the products of any such completion
majorize $g^0$ and hence $b$. Conversely, if $b=g^0$ on $E_1$,
\Cref{lem:envelope} gives a completion, and the same comparison shows
that its distances are pointwise largest among all such completions.
At $\Gamma=0$, a strict completion therefore exists precisely when
this criterion holds and the inverse of $b$ is positive on pairs of distinct points.

To exhibit a $5t$-hierarchical majorant agreeing on $E_1$, we shall
use $\max(h,g^0)$. For $x\ne y$, a positive entry $h_{xy}$ is represented by at most
two available edges. A shortest path giving $g^0_{xy}>0$ may have
arbitrarily many edges. We use one edge of this path to find $B+1$
points $w\in N[x]\cap N[y]$ with $s_{xw},s_{yw}\ge g^0_{xy}-t$, regardless of
the number of edges. Recall that $p_x$ is the degree of $x$ in
$(V,P)$ and $s_{xy}$ is clipped at $c_x,c_y$.

\begin{figure}[!b]
\centering\includegraphics[width=.98\linewidth]{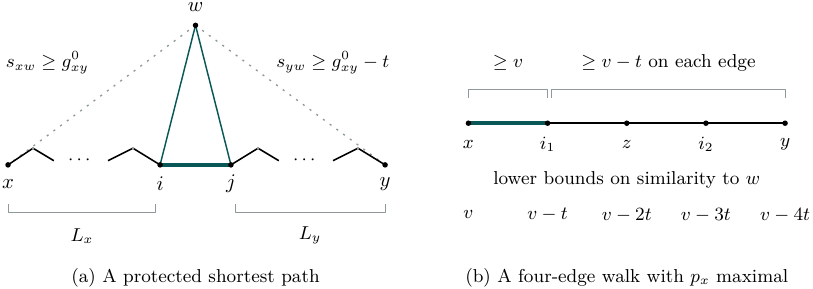}
\caption{(a) The edge $ij$ lies on a shortest path from $x$ to $y$
consisting of protected pairs. The subpaths of lengths $L_x,L_y$ may have
any number of edges, including zero. If $s_{iw}\ge g_{ij}$ and
$s_{jw}\ge g_{ij}-t$, then $g_{xw}\ge g^0_{xy}$ and $g_{yw}\ge g^0_{xy}-t$.
(b) Each edge of the walk has clipped similarity at least $v-t$.
When $p_x$ is maximal and the first edge has clipped similarity at least $v$,
we can choose $w$ with $s_{xw}\ge v$.
The lower row gives the successive lower bounds from \eqref{eq:walk-step}.}
\label{fig:sparse-paths}
\end{figure}

\begin{lemma}\label{lem:pathdom}
Let $x,y\in V$ be distinct with $g^0_{xy}>0$ and $p_x\ge p_y$.
Then $g^0_{xy}\le\min(c_x,c_y)$, and at least $B+1$ points
$w\in N[x]\cap N[y]$ satisfy
\begin{equation}\label{eq:pathdom}
 s_{xw}\ge g^0_{xy},\qquad s_{yw}\ge g^0_{xy}-t .
\end{equation}
\end{lemma}
\begin{proof}
A shortest $x$--$y$ path for $d^0$ avoids $o$, since its length is
less than $a_x+a_y$. For any edge $ij$ along it, let $L_x,L_y$ be
the lengths before and after $ij$ (\Cref{fig:sparse-paths}(a)).
Using $a_x\le L_x+a_i$ and $a_y\le L_y+a_j$ in the formula for
$g^0_{xy}$ gives $g^0_{xy}\le g_{ij}=s_{ij}$. The first and last
edges therefore give $c_x,c_y\ge g^0_{xy}$. More generally, for every $w\in V$,
\[
 g_{xw}-g^0_{xy}\ge g_{iw}-g_{ij},\qquad
 g_{yw}-g^0_{xy}\ge g_{jw}-g_{ij}.
\]
Indeed, twice the difference between the two sides of the first
inequality is $(L_x+d(i,w)-d(x,w))+(L_y+a_j-a_y)\ge0$. Reversing
the path gives the second.

We choose $i$ with $p_i$ maximal along the path, with $i\ne y$ since
$p_x\ge p_y$, and let $j$ follow $i$. Of the $K_i$ neighbors $w$
at the positive cap $c_i$, at most $3p_i$ have $xw$, $jw$ or $yw$
in $P$. Of the others at most $B$ give a $t$-bad triangle with $ij$.
By \eqref{eq:K} at least $B+1$ remain. For them $s_{iw}=c_i\ge g_{ij}$
and $s_{jw}\ge g_{ij}-t$. For $w=j$ the latter follows from the
height bound $s_{jj}=a_j\ge g_{ij}$. The displayed comparisons now give
$g_{xw}\ge g^0_{xy}$ and $g_{yw}\ge g^0_{xy}-t$. These bounds survive
clipping since $c_w\ge c_i\ge g^0_{xy}$ and both endpoint caps
are at least $g^0_{xy}$.
\end{proof}

\begin{proof}[Proof of \Cref{thm:repair} for metrics]
Let $H=\max(h,g^0)$ entrywise. It satisfies \eqref{eq:box} and agrees with $g$ on
$E_1$. Fix distinct $x,z,y$ and put $v=\min(H_{xz},H_{zy})$.
It suffices to consider $v>5t$. We represent each of $xz,zy$ by at most
two available edges. For a value from $h$, each edge has clipped similarity at least $v$
by the construction of $h$ in \Cref{sec:hierarchy}. For a value from $g^0$, \Cref{lem:pathdom}
gives clipped similarities at least $v-t$ on both edges and at least $v$
on the edge incident with the endpoint of larger degree in $(V,P)$.
In a tie we choose $x$ for $xz$ and $y$ for $zy$.

We join the walks, omitting diagonal steps, and put $u=v-t$. With at most
three edges, \eqref{eq:walkq} gives $q_{xy}\ge u-3t$. With four,
\Cref{lem:retained-walk} gives the same bound if $p_i$ is maximal
at an interior point $i$. Otherwise a maximizing endpoint, say $x$,
has $p_x\ge p_z$, so the first edge has clipped similarity at least $v=u+t$
(\Cref{fig:sparse-paths}(b)). The stronger endpoint estimate again
gives $q_{xy}\ge u-3t$. Hence $H_{xy}\ge h_{xy}\ge q_{xy}-t\ge v-5t$.

Thus $H$ is a $5t$-hierarchical majorant of $g^0$ agreeing on $E_1$.
Since $t>0$, \Cref{lem:envelope} at $\Gamma=5t>0$ gives a strict
metric with these protected distances, the original root distances and
rooted hyperbolicity at most $5t$. Only pairs in $P_1$ can change,
and \eqref{eq:cap-support} bounds their number.
\end{proof}

\subsection{The cost of a strict metric repair at threshold zero}
\begin{remark}\label{rem:fixed-distances}
Suppose $g$ comes from a metric $d$. At $t=0$, the inverse of the
similarity $h$ in \Cref{thm:repair} is a tree pseudometric with the
original root distances and at most $5nB+9|P|$ changes. Indeed,
$h_{xy}\ge\min\{h_{xz},h_{zy}\}\ge h_{xz}+h_{zy}-a_z$
gives the triangle inequalities for the inverse array, and
\Cref{lem:rootcompare} gives hyperbolicity zero.

For a strict repair at threshold zero, preserving all distances from
the root can force arbitrarily many changes even for $B=0$ and $|P|=1$. On $o,x,y,w_1,\ldots,w_m$ with $m\ge1$,
we set the distance between any two distinct points to one except for $d(o,w_i)=2$.
Then $g_{xw_i}=g_{yw_i}=1$ and $g_{w_iw_j}=3/2$ for $i\ne j$.
With $P=\{xy\}$ every fully available triangle is $0$-good.
A strict metric $D$ retaining the distances from $o$ has product
$1-D(x,y)/2<1$ on $xy$. For $D$ to be a tree metric, at least one of
$xw_i,yw_i$ must therefore change for each $i$, giving at least $m$ changes.

Changing only $d(o,x)$ to two gives a tree metric.
We join each point of $V$ to a common point by an edge of length $1/2$,
and join $o$ to $y$ by an edge of length one.
\end{remark}

If instead $d(w_i,w_j)=2$ for $i\ne j$, even changing all distances from $o$ need not suffice.

\begin{proposition}[The cost of separating two labels]\label{thm:strict-obstruction}
For every integer $m\ge2$ there is a strict metric $d$ on
$W=\{o,x,y,w_1,\ldots,w_m\}$ such that changing only $d(x,y)$ to
zero gives a tree pseudometric. In particular, every quadruple
that does not contain both $x$ and $y$ has four-point defect zero.
Every strict tree metric on $W$ differs from $d$ on at least $m-1$
pairs among
\[
 xw_i,\quad yw_i\quad (1\le i\le m),\qquad
 w_iw_j\quad (1\le i<j\le m).
\]
This holds even if all distances from $o$ and the distance between
$x$ and $y$ may change.
\end{proposition}

\begin{proof}
On $o,x,y,w_1,\ldots,w_m$ we choose $0<\lambda\le2$ and set
\[
 d(o,x)=d(o,y)=1,\qquad d(o,w_i)=2,\qquad d(x,y)=\lambda,
\]
\[
 d(x,w_i)=d(y,w_i)=1,\qquad d(w_i,w_j)=2\quad(i\ne j).
\]
This is a strict metric. Its Gromov products at $o$ are
\[
 g_{xy}=1-\lambda/2,\qquad
 g_{xw_i}=g_{yw_i}=g_{w_i w_j}=1\quad(i\ne j).
\]
If we exclude the single pair $xy$, the three products on
every remaining triangle are equal. In the notation of \Cref{thm:repair},
we can take the exceptional set $P=\{xy\}$ and $B=t=0$.
Changing only $d(x,y)$ to zero gives a tree pseudometric. We identify
$x$ and $y$ at the center of a star with unit edges to $o,w_1,\ldots,w_m$.

Let $D$ be any strict tree metric.  Fix $i<j$.  If none of the five
entries $xw_i,xw_j,yw_i,yw_j,w_iw_j$ changes, the three matching
sums on $\{x,y,w_i,w_j\}$ are $D(x,y)+2$, $2$ and $2$.
Strictness gives $D(x,y)>0$, so the first is uniquely largest,
contradicting $0$-hyperbolicity. For every pair $\{i,j\}$ at
least one of those five entries changes.

Let $k$ be the number of indices $i$ for which at least one of
$xw_i,yw_i$ changes. For every two of the remaining $m-k$ indices
the entry $w_iw_j$ must change. Hence the number of changed pairs
in the statement is at least $k+\binom{m-k}{2}\ge m-1$.
\end{proof}

\section{Consequences and running times}\label{sec:extensions}
The proof of \Cref{thm:sparse} also gives testers for rooted hyperbolicity
with prescribed root distances and for approximate ultrametricity.
We then show how the subspace and sparse testers can sample from
a nonuniform distribution and how to combine the sparse tester with a
test for metricity. Finally, we bound the running times of the two testers
and show how to use a single sample for all positive thresholds.

\subsection{Testing rooted hyperbolicity with prescribed root distances}
The repair in the proof of \Cref{thm:sparse} preserves all distances from the root.
Fix a root $o\in W$ and positive heights $a_x$ for $x\in W\setminus\{o\}$.
Let $\cH^o_t(a)$ consist of the metrics $D$ with $D(o,x)=a_x$ for all
$x\ne o$ and $\delta_o(D)\le t$.

\begin{corollary}[Preserving the distances from the root]\label{cor:rooted36}
Let $\tau>0$ and $0<\eps\le1$. On metrics $d$ with $d(o,x)=a_x$ for
all $x\ne o$, the sparse tester always accepts if $\delta_o(d)\le\tau$
and rejects, with probability at least $2/3$, if $d$ is $\eps$-far
from $\cH^o_{15\tau}(a)$. It uses $O(\min\{N^2,\eps^{-4/3}\})$
distance queries on $O(\min\{N,\eps^{-1}\})$ points.
\end{corollary}
\begin{proof}
For $N<4$ the tester accepts. For $N\ge4$ it inspects only quadruples
containing $o$, so it accepts if $\delta_o(d)\le\tau$. If $r_R\ge N-1$ it
inspects all such quadruples. Otherwise the repair at $t=3\tau$
in the proof of \Cref{thm:sparse} has rooted hyperbolicity at most
$15\tau$ and preserves the prescribed distances. If $d$ is $\eps$-far from
$\cH^o_{15\tau}(a)$, this repair must differ from $d$ on at least
$\eps\binom N2$ pairs. The estimates in \Cref{sec:sparse-test} give a rejection probability greater than $11/12$.
\end{proof}

\subsection{Testing approximate ultrametricity}
The construction of $h$ in \Cref{thm:repair} does not require the metric
promise. Let $V$ be a set of $n$ points. For prescribed heights $a_x\ge0$
and $t\ge0$, let
$\mathcal A_t(a)$ consist of the $t$-hierarchical similarities with
$g_{xx}=a_x$ and $0\le g_{xy}\le\min(a_x,a_y)$ for $x\ne y$.
We measure the Hamming distance to $\mathcal A_t(a)$ as in \Cref{sec:repairs}.

\begin{theorem}\label{thm:boxed24}
Let $\tau\ge0$ and $0<\eps\le1$. For symmetric similarities $g$
satisfying \eqref{eq:box} with the prescribed heights $a$,
there is a nonadaptive, one-sided tester that always accepts
$g\in\mathcal A_\tau(a)$ and rejects, with probability at least $2/3$,
every $g$ that is $\eps$-far from $\mathcal A_{12\tau}(a)$. It uses
$O(\min\{n^2,\eps^{-4/3}\})$ queries on
$O(\min\{n,\eps^{-1}\})$ points.
\end{theorem}
\begin{proof}
For $n<3$ we accept. When $r_R\ge n$, we query all pairs and
reject if any triangle is $\tau$-bad. Otherwise we take the same nested
prefixes from $V$ as in \eqref{eq:sparse-samples}. We query the pairs
within $R$ and those between $A$ and $X\setminus R$, and reject if
these pairs contain a $\tau$-bad triangle. This gives one-sidedness.

We choose $\mathcal T$ as in the proof of \Cref{thm:sparse}, with
$\eta=c\eps$ and $c=1/1000$. If $|\mathcal T|\ge\eta^2n^3$, the same
bound on the probability that $R$ contains no member of $\mathcal T$ applies, since
it uses only the incidences of $\tau$-bad triangles. Otherwise we take $P^*$ as
in \eqref{eq:sparse-covers} and $B=\lfloor\eta n\rfloor$. At $t=3\tau$,
\Cref{thm:repair} gives a $4t$-hierarchical similarity $h$, hence a
repair in $\mathcal A_{12\tau}(a)$
with at most $5nB+9|P^*|$ changes. Farness requires at least
$\eps\binom n2$ changes. As in the metric case, this implies that
at least $\eps n/72$ points of $Z$ have large matchings.
The estimates in \Cref{sec:sparse-test} for the anchors and the draws after position $r_A$
give rejection probability greater than $11/12$. The argument also covers $\tau=0$, when the
target is a $0$-hierarchical similarity.
\end{proof}

The same tester applies to the symmetric real arrays $M$ of
\Cref{sec:Ultrametric}, with the relaxed inequalities
$M_{xy}\le\max(M_{xz},M_{zy})+t$ on distinct triples. For $n\ge3$,
let $\ell,b$ be the smallest and largest values of $M_{xy}$ for $x\ne y$.
We set $g_{xy}=b-M_{xy}$ for $x\ne y$ and $g_{xx}=a_x=b-\ell$.
The gap between the largest two entries on each triple of $M$ is the
gap between the smallest two in $g$. Every $h\in\mathcal A_t(a)$ gives
an array repair $b-h_{xy}$ changing the same pairs. Conversely, any array repair
can first be clipped to $[\ell,b]$. Clipping preserves the relaxed
inequalities by monotonicity and $1$-Lipschitz continuity, and fixes
every retained input entry. The two Hamming distances therefore agree for
each $t$. The tester checks the gaps in $M$ directly, without computing $\ell$ or $b$.

\subsection{Nonuniform sampling distributions}\label{sec:nonuniform}
Suppose independent labels can be drawn from a distribution $\mu$ on
$W$. We measure the \defi{weighted Hamming distance} between two metrics by the probability
that they disagree on a pair of independently drawn labels.
\[
 \operatorname{dist}_{\mathrm H,\mu}(d,\cH_t)
 =\min_{D\in\cH_t}\sum_{x,y\in W}\mu_x\mu_y
                   \mathbf 1_{\{d(x,y)\ne D(x,y)\}}.
\]
For the uniform distribution on $N\ge2$ points this gives
$(1-1/N)\distH(d,\cH_t)$, since the two draws may coincide.
The tester need not know the masses $\mu_x$.

\begin{corollary}[Testing under a nonuniform sampling distribution]\label{cor:weighted-geometric}
For $\tau>0$ and $0<\eps\le1$, the testers of
\Cref{thm:subspace,thm:sparse} extend to this weighted Hamming distance
with their respective relaxation factors $9$ and $30$, one-sided error and
rejection probability at least $2/3$ on far inputs. Both are nonadaptive
and use $O(\min\{N,\eps^{-1}\})$ distinct labels. The subspace tester makes
$O(\min\{N^2,\eps^{-2}\})$ queries and the sparse tester makes
$O(\min\{N^2,\eps^{-4/3}\})$ queries.
\end{corollary}
\begin{proof}
For $N<4$ both testers accept. Otherwise we draw the labels independently
from $\mu$, using the sample sizes for $\eps/2$ without capping them at $N$.
For the sparse tester we fix any root and use the nested prefixes of
\eqref{eq:sparse-samples}, allowing draws of the root. We check the quadruples
specified by each tester, omitting those with repeated labels. We query each
distance only once. If a label drawn after position $r_R$ belongs to $R$,
we already know its distances to all anchors. This gives the stated bounds and one-sidedness.

To apply the soundness proof for uniform sampling, we make copies of
the labels so that a uniform draw among the copies approximates a draw
from $\mu$.
We replace each label $x$ by $m_x\ge1$ copies, write $M=\sum_xm_x$, and
put $\nu_x=m_x/M$. We give copies of distinct labels their original
distance and distinct copies of the same label distance $\xi$, where
$0<\xi\le\min\{2\tau,\min_{x\ne y}d(x,y)\}$. This is a strict metric.
Four distinct original labels have their original defect. A quadruple
with two copies of $x$ and two other, distinct labels $y,z$ has two
equal matching sums $d(x,y)+d(x,z)$, and the third is
$\xi+d(y,z)\le\xi+d(x,y)+d(x,z)$. Its defect is at most $\xi/2\le\tau$.
The remaining repetition patterns have defect zero. A quadruple is
therefore $\tau$-bad exactly when its projection is $\tau$-bad.

Fix $C=9$ or $30$. From any repair of the enlarged metric into
$\cH_{C\tau}$, we choose one representative of each label independently
and uniformly among its copies. The restricted metric belongs to
$\cH_{C\tau}$. If the repair changed $K$ unordered entries, the expected
$\nu$-weighted Hamming distance from $d$ to this restriction is at most $2K/M^2$. Indeed,
each changed pair joining two different sets of copies contributes
$2/M^2$ in expectation. Consequently
\[
 K\ \ge\ \tfrac12 M^2\,\operatorname{dist}_{\mathrm H,\nu}(d,\cH_{C\tau}).
\]
We choose multiplicities with $M\to\infty$ and $\nu\to\mu$, keeping
at least one copy even of labels of zero mass. For any repair, the
two weighted Hamming distances from $d$ differ by at most
$\sum_{x,y}|\nu_x\nu_y-\mu_x\mu_y|\to0$. This bound also holds for
the minimum over repairs. Hence if $d$ is $\eps$-far under $\mu$, the
enlarged metric is $\eps/2$-far for all sufficiently large $M$, with the
usual normalization by $\binom M2$.

We apply the uniform testers to the enlarged metric with parameter
$\eps/2$. For sufficiently large $M$ both testers use their sampling
procedures. For the subspace tester, independent uniform draws from
the $M$ copies give independent draws from $\nu$ on the original labels.
For the sparse tester we fix one copy of the root $o$. The probability
that $r_X$ independent uniform draws from all $M$ copies include this
copy is at most $r_X/M$. Conditional on missing it, the draws have the
distribution used by the sparse tester. For fixed $\eps$ the number of draws
is fixed, so the projected draws of both testers converge in distribution to
independent draws from $\mu$. Rejection depends only on the projected labels,
so its probability in the limit is at least $2/3$.
\end{proof}

The guarantee of \Cref{cor:rooted36} also holds under the sampling distribution of
\Cref{cor:weighted-geometric}. In this case we choose the designated root
as the representative of $o$. Its distances
to all other representatives are preserved, so we need only count
changes between the independently chosen representatives of nonroot labels.

\subsection{Removing the metric promise}\label{sec:arbitrary}
Suppose the input is a symmetric array $d'$ with $d'(x,x)=0$ and $d'(x,y)>0$ for
$x\ne y$, without the promise that it satisfies the triangle
inequality. We still measure Hamming distance on the $\binom N2$
unordered pairs. If the array differs from a metric on few entries,
we can include each such pair not incident with the root among the
exceptional pairs in \Cref{thm:repair}. A change to the distance
from the root to $x$ can affect every triangle of Gromov products
through $x$. For this
reason we choose the root uniformly at random.

\begin{theorem}\label{thm:arbitrary}
Let $Q_{\mathrm{met}}(N,\alpha)$ be the query bound of any one-sided
nonadaptive tester for strict metricity with parameter $\alpha$ on these
arrays. For $\tau>0$ and $0<\eps\le1$, there is a one-sided nonadaptive
tester for $\cH_\tau$ with relaxation factor $30$ using
\[
 Q_{\mathrm{met}}(N,10^{-6}\eps)
 +O\bigl(\min\{N^2,\eps^{-4/3}\}\bigr)\text{ queries.}
\]
\end{theorem}
\begin{proof}
Let $n=N-1$. If $N<4$ or $r_R\ge n$, we check the whole array for
membership in $\cH_\tau$. Otherwise we run the metricity tester with
parameter $10^{-6}\eps$ and the sparse tester with parameter $\eps$
in parallel. We choose the root uniformly before drawing the sparse sample
and reject if either tester rejects. This gives one-sidedness and the stated query bound.

Let the input $d'$ be $\eps$-far from $\cH_{30\tau}$. If it is
$10^{-6}\eps$-far from every strict metric, the metricity tester rejects
with probability at least $2/3$. Otherwise there is a strict metric $d$ with
$F=\supp(d'-d)$ of size less than $10^{-6}\eps\binom N2$.
For $V=W\setminus\{o\}$ we put $H_o=\{x\in V:ox\in F\}$. Since
$\E_o|H_o|=2|F|/N<10^{-6}\eps n$, with probability at least $0.99$
we have $|H_o|\le10^{-4}\eps n$. Suppose the root satisfies this bound. Let $P_0$ consist
of all pairs in $F\cap\binom V2$ and all pairs in $\binom V2$ meeting
$H_o$. This set has size at most
$|F|+n|H_o|\le101\cdot10^{-6}\eps n^2$. For the Gromov products
of $d$ at $o$, every $\tau$-bad triangle avoiding $P_0$ forms a
$\tau$-bad quadruple with $o$ in $d'$, since all six pairs lie outside $F$.

As in the proof of \Cref{thm:sparse}, we put $\eta=c\eps$ with $c=1/1000$,
but form $\mathcal T$ only from $\tau$-bad triangles avoiding $P_0$.
If $|\mathcal T|\ge\eta^2n^3$, the bound on the probability that $R$
contains no member of $\mathcal T$ is unchanged. Otherwise we define $Z,U,P,B$
as in \Cref{sec:sparse-test}, so \eqref{eq:sparse-core} still bounds $|Z|$ and $|P|$.
By maximality, each pair in $U$ outside $P_0\cup P$
lies in at most $B$ $\tau$-bad triangles in $U$ avoiding $P_0\cup P$.
For each $z\in Z$ we take a maximal matching as in \Cref{cor:matching-witnesses}
on $U_z=\{u\in U:zu\notin P_0\}$ with exceptional pairs
$P_z=(P_0\cup P)\cap\binom{U_z}2$. Its endpoints $S_z$ meet every pair $uv$
in $U$ for which $zuv$ is $3\tau$-bad and avoids $P_0\cup P$.

Thus the set $P_0\cup P^*$, with $P^*$ as in \eqref{eq:sparse-covers},
satisfies the incidence bound in \Cref{thm:repair} at $t=3\tau$.
Let $m$ be the number of points $z\in Z$ with $|S_z|\ge\eps^{1/3}n$.
The resulting metric $D\in\cH_{30\tau}$ satisfies
\[
 |\supp(D-d')|\le |F|+9|P_0|+9mn+0.30605\eps n^2
 <9mn+\tfrac5{16}\eps n^2 .
\]
Hence farness again forces $m\ge\eps n/72$. For
$k=|S_z|\ge\eps^{1/3}n$ we have
$|P_z|+kB/2\le(3c+101\cdot10^{-6}+c/2)\eps n^2\le k^2/16$.
The proof of \Cref{cor:matching-witnesses}
excludes every pair of matching edges with a cross pair in $P_z$, so
\eqref{eq:row-count} gives at least $k^2/16$ available pairs in
$S_z$ forming $\tau$-bad triangles with $z$, all avoiding $P_0$.
The estimates of \Cref{sec:sparse-test} for the anchors and the draws after position $r_A$ apply. In either case the
conditional rejection probability exceeds $11/12$, giving overall
rejection probability at least $0.99\cdot11/12>2/3$.
\end{proof}

\subsection{Running times of the subspace and sparse testers}\label{sec:computing}
We bound the time needed by each tester to sample the points, query the
distances and compute the largest four-point defect among the quadruples
it inspects. Since the choice of quadruples is independent of $\tau$,
a single run suffices for all positive thresholds.

Let $m=\min\{N,\eps^{-1}\}$ and $\alpha=(3+\omega)/2$, where $\omega$
is an admissible exponent for matrix multiplication. We count a distance
query, an arithmetic operation, a comparison or a uniform draw as one step.
On $s$ points, the algorithm of~\cite{FournierIV15} computes the
hyperbolicity at a fixed root in $O(s^\alpha)$ time by a $(\max,\min)$
matrix product.

\paragraph*{The subspace tester.}
Let $s=\min\{N,p+h\}=O(m)$. For $N>p+h$, we sort the $s$ draws
in $O(s\log(2s))$ time to obtain the set $S$ of distinct points.
Otherwise $S=W$. If $|S|<4$, we can accept immediately.
We query all distances among the points of $S$.
Taking the maximum over all roots in $S$ gives $\delta(d|_S)$ in time
$O(s^{\alpha+1})=O(m^{\alpha+1})$ for relaxation factor $9$.

Allowing a larger relaxation factor, we can use just one root $o\in S$.
By \Cref{lem:rootcompare}, $\delta_o(d|_S)\le\delta(d|_S)\le2\delta_o(d|_S)$.
Rejecting when $\delta_o(d|_S)>\tau$ therefore detects every sample with
$\delta(d|_S)>2\tau$. Applying \Cref{thm:subspace} at $2\tau$ gives a
relaxation factor of $18$ in $O(m^\alpha)$ time.
Alternatively, the quadratic-time estimate $D$ of~\cite{FournierIV15}
satisfies $\delta(d|_S)\le D\le(2\log_2 s)\delta(d|_S)$ since $|S|\le s$. Rejecting when
$D>(2\log_2 s)\tau$ gives a relaxation factor of $18\log_2 s$ in $O(m^2)$ time.

\paragraph*{The sparse tester.}
If $r_R\ge N-1$, we compute $\delta_o(d)$ in $O(N^\alpha)$ time.
Otherwise, we compute $\delta_o(d|_{\{o\}\cup R})$ and check each
$x\in X\setminus R$ with all pairs of anchors in $A$
(\Cref{fig:sparse-queries}). Sorting the draws to identify distinct
points takes $O(r_X\log r_X)$ time. By \eqref{eq:sparse-samples},
$r_Xr_A^2=O(r_R^{5/2})$ and $\alpha\ge5/2$, so the total time in this
case is $O(r_R^\alpha+r_Xr_A^2)=O(r_R^\alpha)$. For relaxation factor $30$
the running time is $O(\min\{N^\alpha,\eps^{-2\alpha/3}\})$.

The matrix multiplication bound $s^{9/4+o(1)}$ of~\cite{MMNineFourths26}
gives $\alpha=21/8+o(1)$. For relaxation factors $9$ and $30$ this gives
running times of $(1/\eps)^{29/8+o(1)}$ and $(1/\eps)^{7/4+o(1)}$, respectively.

\paragraph*{A single sample for all positive thresholds.}
For either tester, let $v$ be the largest defect among the quadruples it inspects,
or zero if it inspects no quadruple. The tester rejects precisely for
$\tau<v$. For $N\ge2$, let $t_\eps$ be the infimum of $\delta(D)$ over
strict metrics $D$ obtained by changing fewer than $\eps\binom N2$
entries of $d$. Let $K=9$ for the subspace tester
and $K=30$ for the sparse tester. We always have $v\le\delta(d)$, and with
probability at least $2/3$ we have $t_\eps\le Kv$.
Indeed, if $t_\eps>0$, then $d$ is $\eps$-far from $\cH_{Kt}$ for
every $0<t<t_\eps/K$. By soundness, $\Prb(v\le t)\le1/3$.
Since we use the same sample for all $t$, letting $t$ increase to
$t_\eps/K$ gives $\Prb(v<t_\eps/K)\le1/3$.

Consequently, with probability at least $2/3$, for every $t>v$ we can
obtain a metric in $\cH_{Kt}$ by changing fewer than $\eps\binom N2$
entries. Even if $t_\eps=0$, a repair into $\cH_0$ need not exist
with so few changes. For example, we take the six-point metric of
\Cref{thm:strict-obstruction} with $m=3$ and put $\eps=2/15$, so that we may change
at most one distance. Setting $d(x,y)=\eta$ for $0<\eta\le2$ gives a
strict metric of hyperbolicity $\eta/2$, whereas every strict tree
metric requires at least two changes.

\section{Lower bounds}\label{sec:lower-bounds}
We prove the lower bounds of \Cref{sec:contribution} for positive thresholds.
In \Cref{sec:exact-lower} we show that a one-sided tester whose query
complexity is independent of $N$ needs a relaxation factor greater than
one (\Cref{thm:relax-one}). \Cref{sec:gap-lower} shows that a tester
using polynomially many queries in $1/\eps$ needs a relaxation factor
of at least $3/2$ (\Cref{thm:relax-two}).
In \Cref{sec:positive-lower} we prove the query and sample lower bounds
of \Cref{cor:transfer} and a slightly stronger query lower bound
(\Cref{prop:small-gap-query}).

\subsection{One-sided testing with relaxation factor \texorpdfstring{$1+\gamma$}{1 + gamma}}\label{sec:exact-lower}
We prove \Cref{thm:relax-one} in three steps. First, we reduce one-sided
testers to testers that inspect a random induced submetric and can only
reject if it contains a $\tau$-bad quadruple (\Cref{lem:canonical}). Second,
we construct the logarithmic lines and show that they have few $\tau$-bad
quadruples (\Cref{lem:logline-defects,lem:logline-few}). Third, we show that
they are nevertheless far from $\cH_{(1+\gamma)\tau}$
(\Cref{lem:logline-far}).

\paragraph*{Reduction to canonical testers.}
A \defi{canonical tester} samples a uniformly random set of labels,
queries all distances among them and bases its decision on the
induced submetric and possibly on $N$. We use the random relabeling argument
of Goldreich and Trevisan~\cite{GoldreichT03}. A one-sided canonical tester
must accept every sample whose submetric extends to an $N$-point
metric in $\cH_\tau$. The following observation shows that this is
the case for every $\tau$-hyperbolic submetric.

\begin{observation}[Extending a submetric]\label{obs:twins}
A metric on a finite set extends to any finite superset
without increasing its hyperbolicity.
\end{observation}
\begin{proof}
We attach each new point by a pendant edge of positive length to the
same old point. In the three matching sums on distinct points, the pendant
lengths contribute the same total. The remaining sums are those of the
attachment points, possibly with repetitions. The empty metric can be
extended by any tree metric.
\end{proof}

\begin{lemma}[A necessary condition for one-sided rejection]\label{lem:canonical}
Suppose a one-sided tester for $\cH_\tau$ makes at most $q$ queries and
rejects a uniformly random relabeling of an $N$-point metric $d$ with
probability at least $2/3$. A uniform set of $\min\{N,2q\}$ points of $d$
then contains a $\tau$-bad quadruple with probability at least $2/3$.
\end{lemma}
\begin{proof}
When a label first occurs in a query, we assign it the next unused point
in a uniformly random ordering of the input. This gives a uniform
relabeling even for adaptive queries and uses at most the first
$\min\{N,2q\}$ points. If the submetric on these points is
$\tau$-hyperbolic, \Cref{obs:twins} gives an $N$-point metric in
$\cH_\tau$ with the same answers to all queries. A one-sided tester
rejects this metric with probability zero. For fixed $d$ there are only
finitely many partial relabelings, so the probability of rejecting
without a $\tau$-bad quadruple among these points is zero.
\end{proof}

\begin{figure}[!htbp]
\centering
\includegraphics{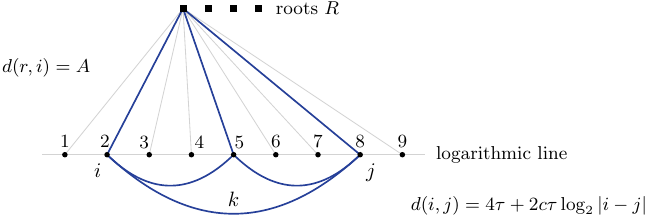}
\caption{The figure illustrates the logarithmic line on nine points.
All roots are at the same distance $A$ from every point of the line.
The distance between two points on the line grows with the logarithm of their
index difference. Since $c>1$, a three-term arithmetic progression $(i,k,j)$,
such as $(2,5,8)$, forms a $\tau$-bad quadruple of defect $c\tau$ with every root.
A small random sample is unlikely to contain both a root and all three points
of such a progression.}
\label{fig:logline}
\end{figure}

\paragraph*{The logarithmic lines.}
Fix $N\ge40$, $\tau>0$ and $0\le\gamma\le1/8$. In this construction
$n=\lfloor N/2\rfloor$ denotes the number of points on the line.
The labels are the points $P=\{1,\ldots,n\}$ of the line and a set
$R$ of $N-n$ roots (\Cref{fig:logline}). Let $c=(1+\gamma)(1+2/N)$,
so that $0<c-1\le\gamma+(1+\gamma)/n<1/4$. We set
\[
 d(i,j)=4\tau+2c\tau\log_2|i-j|\quad(i\ne j\in P),\qquad
 d(r,i)=A:=3\tau+2c\tau\log_2n\quad(r\in R,\ i\in P),
\]
and $d(r,r')=2\tau$ for distinct $r,r'\in R$.

\begin{lemma}[Defects of the logarithmic line]\label{lem:logline-defects}
The array $d$ is a metric with aspect ratio $O(\log N)$. A quadruple formed by
a root $r$ and three points $i<k<j$ of $P$ has defect
$c\tau\bigl(\log_2(j-i)-\log_2\max\{k-i,j-k\}\bigr)\le c\tau$, with equality if
and only if $k$ is the midpoint of $i$ and $j$. Every other quadruple has
defect at most $c\tau$, so $\delta(d)\le c\tau=(1+\gamma)(1+2/N)\tau$.
\end{lemma}
\begin{proof}
All distances lie between $2\tau$ and $2A$, so the aspect ratio is
$O(\log N)$. The triangle inequality holds within $P$, since for $i<k<j$ with
gaps $a=k-i$ and $b=j-k$, we have $a+b\le2ab$, hence
$\log_2(a+b)\le1+\log_2a+\log_2b$, and $2c\tau\le4\tau$. The triangle inequality also
holds for a triangle containing a root,
since either all three distances are equal or two are $A$ and the third is at most $2A$.

For four points $x_1<x_2<x_3<x_4$ of $P$ with gaps $a,b,e$, let
$p=ae$, $q=b(a+b+e)$ and $f(u)=8\tau+2c\tau\log_2 u$. The matching
sums are $f(p)$, $f(q)$ and $f((a+b)(b+e))=f(p+q)$. The last is the
largest, so the defect is
\begin{equation}\label{eq:logline-four}
 c\tau\log_2\bigl((p+q)/\max\{p,q\}\bigr)\le c\tau.
\end{equation}
For a root and three points $i<k<j$, the matching sums are
$A+d(i,k)$, $A+d(k,j)$ and $A+d(i,j)$, which gives the stated defect. For two roots and two
points $i,j$, the matching sums are $2\tau+d(i,j),2A,2A$.
Since $2\tau+d(i,j)\le2A$, the defect is zero. Quadruples with three or four
roots have defect zero as well.
\end{proof}

\begin{lemma}[Counting $\tau$-bad quadruples in the logarithmic line construction]\label{lem:logline-few}
The metric $d$ has at most $12(\gamma+1/n)n^4$ quadruples of defect greater
than $\tau$.
\end{lemma}
\begin{proof}
Let $x=1-1/c$, so that $0\le x\le c-1<1/4$. We use
$2^x\le1+x$ and $2^{-x}\ge1-x$. By \Cref{lem:logline-defects},
a $\tau$-bad quadruple contains at most one root.

For a root and three points $i<k<j$ of $P$, let $\ell=j-i$ and
$M=\max\{k-i,j-k\}\ge\ell/2$. The quadruple is $\tau$-bad if and only if
$M<\ell\cdot2^{-1/c}=\tfrac\ell2\cdot2^{x}\le\tfrac\ell2(1+(c-1))$. In particular, the
integer $2M$ lies in $[\ell,\ell+(c-1)\ell)$, which leaves at most $(c-1)\ell+1$
values for $M$ and at most $2(c-1)\ell+2$ values for $k$. Summing over the
pairs $i<j$ and the $|R|$ roots, using $\sum_{i<j}(j-i)=(n^3-n)/6$,
gives at most $|R|((c-1)n^3/3+n^2)$ $\tau$-bad quadruples of this type.
For $\gamma=0$, we have $(c-1)\ell<1$, so $2M=\ell$. These are exactly
the quadruples formed by a root and a three-term arithmetic progression.

For four points $x_1<x_2<x_3<x_4$ of $P$ with gaps $a,b,e$, put
$p=ae$ and $q=b(a+b+e)$ as in \eqref{eq:logline-four}. A $\tau$-bad quadruple requires
$(p+q)/\max\{p,q\}>2^{1/c}=2\cdot2^{-x}\ge2-2(c-1)$ by
\eqref{eq:logline-four}, so $\min\{p,q\}/\max\{p,q\}>1-\vartheta$ with
$\vartheta=2(c-1)<1/2$. This gives $|p-q|<\vartheta\max\{p,q\}$, and hence
$|p-q|<2\vartheta p$. For fixed $a$ and $e$, the function
$b\mapsto q-p=b^2+b(a+e)-ae$ is increasing with slope at least $a+e$, so the
real numbers $b\ge0$ with $|q-p|<2\vartheta ae$ form an interval of length less
than $4\vartheta ae/(a+e)\le4\vartheta n=8(c-1)n$, which contains at most
$8(c-1)n+1$ integers. With at most $n$ choices for each of $x_1$, $a$ and $e$,
there are at most $8(c-1)n^4+n^3$ $\tau$-bad quadruples of this type. In total, using
$|R|\le n+1\le1.05n$ and $c-1\le\gamma+1.125/n$, there are at most
$8.4(c-1)n^4+2.1n^3\le12(\gamma+1/n)n^4$ $\tau$-bad quadruples.
\end{proof}

\begin{lemma}[$1/30$-farness of the logarithmic line from $\cH_{(1+\gamma)\tau}$]\label{lem:logline-far}
The logarithmic line satisfies $\distH(d,\cH_{(1+\gamma)\tau})>1/30$.
\end{lemma}
\begin{proof}
Let $D\in\cH_{(1+\gamma)\tau}$ be any repair. Let $F$ be the set of entries
within $P$ that $D$ changes, and for $r\in R$, let $S_r$ be the set of points
$x\in P$ with $D(r,x)\ne d(r,x)$. For every root $r$ and every three-term
progression $(i,k,j)$, the quadruple $\{r,i,k,j\}$ has defect
$c\tau>(1+\gamma)\tau$ in $d$ by \Cref{lem:logline-defects}, so $D$ changes
at least one of its entries. Either $F$ contains one of the pairs $ik,kj,ij$, or $S_r$
contains one of $i,k,j$. Fix $r$ with $|S_r|$ minimal. Each pair of points
lies in at most three progressions, and each point in at most $n-1$, so the
number $T$ of progressions satisfies $T\le3|F|+(n-1)|S_r|$. Hence
\[
 |\supp(D-d)|\ge|F|+\sum_{r'\in R}|S_{r'}|\ge|F|+n|S_r|\ge\frac T3.
\]
There are $T=\lfloor(n-1)^2/4\rfloor$ progressions, by summing
$\min(k-1,n-k)$ over midpoints $k$. Thus $T/3\ge n(n-2)/12>
\binom{2n+1}{2}/30\ge\binom N2/30$ for $n\ge20$, as required.
\end{proof}

\begin{proof}[Proof of \Cref{thm:relax-one}]
Let $N\ge40$, and consider a one-sided tester with $q$ queries. By
\Cref{lem:logline-far}, it must reject each relabeling of the logarithmic line
with probability at least $2/3$, so by \Cref{lem:canonical}, a uniformly random set of
$s=\min\{N,2q\}$ labels contains a $\tau$-bad quadruple with probability at
least $2/3$. A fixed quadruple lies in such a set with probability at most
$(s/N)^4\le s^4/(16n^4)$, so by \Cref{lem:logline-few}, the expected number of
$\tau$-bad quadruples in the set is at most
$12(\gamma+1/n)n^4\cdot s^4/(16n^4)\le1.5\max\{\gamma,1/n\}s^4$. Since the sample
contains at least one such quadruple with probability
at least $2/3$, the expectation is at least $2/3$. It follows that
$s^4\ge\tfrac49\min\{n,1/\gamma\}$. Hence
$q\ge s/2=\Omega(\min\{N,1/\gamma\}^{1/4})$.
\end{proof}

\begin{corollary}[The exact positive threshold]\label{cor:exact-third}
At $\gamma=0$ the query lower bound of \Cref{thm:relax-one}
improves to $\Omega(N^{1/3})$ under the same assumptions.
\end{corollary}
\begin{proof}
In the logarithmic line we take $c=1+1/(10n^3)$. Every three-term
arithmetic progression still has defect $c\tau>\tau$ with every root,
so the count in the proof of \Cref{lem:logline-far} gives $\distH(d,\cH_\tau)>1/30$.
For a quadruple with one root, the ratio inside the logarithm in its
defect formula is $(a+b)/\max\{a,b\}$, with $a,b$ the two gaps.
For a quadruple on the line it is $(p+q)/\max\{p,q\}$, with
$p=ae$ and $q=b(a+b+e)$ for consecutive gaps $a,b,e$.
In both cases the two arguments of the maximum are positive integers
at most $n^2$. If they differ, the ratio is at most $2-1/n^2$,
whereas $2^{1/c}\ge 2(1-(1-1/c))>2-1/n^2$. The defect therefore exceeds
$\tau$ precisely when $a=b$ in the first case or $p=q$ in the second.

There are $O(n^2)$ arithmetic progressions. For four points on the
line, $ae=b(a+b+e)$ implies $a,e>b$ and
$(a-b)(e-b)=2b^2$. For each $b$ the number of ordered possibilities
for $a,e$ is at most the number of positive divisors of $2b^2$,
which is $O(b^{2/3})$. Indeed, an integer $m$ has $O(m^{1/3})$
positive divisors. A prime power $p^j$ contributes $j+1\le p^{j/3}$
when $p\ge8$, and for each of the four smaller primes
$\sup_{j\ge0}(j+1)p^{-j/3}<\infty$. Summing over $b$ and translating
the left endpoint gives $O(n^{8/3})$ $\tau$-bad quadruples on the line.

If a uniform $s$-point sample contains a $\tau$-bad quadruple with a root, it
contains the three points of a progression. Its probability of
containing any $\tau$-bad quadruple is therefore at most
\[
 O\!\left(n^2(s/N)^3+n^{8/3}(s/N)^4\right)
 = O\!\left(s^3/n+s^4/n^{4/3}\right).
\]
We apply \Cref{lem:canonical} with $s=\min\{N,2q\}$. For $q$ smaller than
a sufficiently small constant times $n^{1/3}$, this probability is
less than $2/3$.
\end{proof}

\subsection{A relaxation factor of at least 3/2 for polynomial query complexity}\label{sec:gap-lower}

We prove \Cref{thm:relax-two} by a reduction from testing triangle-freeness
in dense graphs, whose query complexity is superpolynomial in
$1/\eps$~\cite{Alon02}. The lower bound holds even for two-sided
testers. It applies only to relaxation factors $\rho<3/2$, since all
the metrics in the construction are $3\tau/2$-hyperbolic
(\Cref{lem:triangle-metric}).

\begin{figure}[!htbp]
\centering
\includegraphics[width=0.62\textwidth]{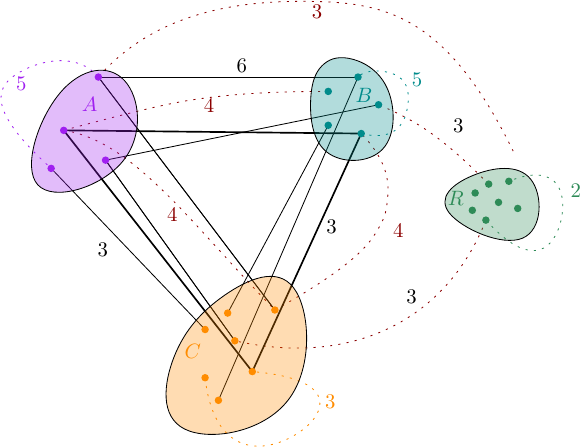}
\caption{The figure shows the five-valued metric $d_G$ for a tripartite graph $G$ with parts
$A,B,C$ and the auxiliary set $R$, with distances in units of $\tau$. Solid
segments are edges of $G$. Dark red dotted curves join non-adjacent points of
different parts (distance $4\tau$) or join $R$ to the other parts (distance
$3\tau$), and the colored dotted curves indicate the distances within each
part. The thick segments form a triangle of $G$, which spans a quadruple of
defect $3\tau/2$ with every point of $R$.}
\label{fig:lower-metric}
\end{figure}

\paragraph*{A five-valued metric encoding triangles.}
Let $G$ be a tripartite graph with parts $A,B,C$ of size $m\ge1$ each, and
let $R$ be a set of $m$ further, auxiliary points. We define a distance array
$d_G$ on $A\cup B\cup C\cup R$ by the following table, in units of $\tau$.
The diagonal entries are zero. \Cref{fig:lower-metric} illustrates the
construction.
\begin{center}
\renewcommand{\arraystretch}{1.15}
\begin{tabular}{c|c|c}
Pair type & edge of $G$ & non-edge of $G$\\ \hline
$A$--$B$ & $6$ & $4$\\
$A$--$C$ or $B$--$C$ & $3$ & $4$\\ \hline
within $A$ or within $B$ & \multicolumn{2}{c}{$5$}\\
within $C$ & \multicolumn{2}{c}{$3$}\\
$R$--$(A\cup B\cup C)$ & \multicolumn{2}{c}{$3$}\\
within $R$ & \multicolumn{2}{c}{$2$}
\end{tabular}
\end{center}
Each distance query costs at most one adjacency query to $G$.
A triangle $abc$ of $G$ has side lengths $6,3,3$ in units of $\tau$.
Together with any $r\in R$, it gives a quadruple with matching sums
$9,6,6$ in the same units.
If there were only one auxiliary point $r$, changing the $3m$ distances
from $r$ would change an entry of every such quadruple, however many
triangles $G$ contains.

\begin{lemma}[Metric encoding and its defects]\label{lem:triangle-metric}
For every $G$, the array $d_G$ is a metric with $\delta(d_G)\le3\tau/2$. If $G$
is triangle-free, then $\delta(d_G)\le\tau$. Every triangle $abc$ of $G$ and
every $r\in R$ span a quadruple $\{a,b,c,r\}$ of defect exactly $3\tau/2$.
\end{lemma}
\begin{proof}
We scale to $\tau=1$. All distances outside $R$ lie in $[3,6]$, so every
triangle outside $R$ satisfies the triangle inequality. A triangle with one
point of $R$ has two sides of length $3$ and a third side in $[3,6]$, and the
triangles with more points of $R$ are metric as well.

For a quadruple with two points of $R$ and two points $x,y$ outside $R$, the matching sums are
$2+d_G(x,y),6,6$, so its defect is at most $1$, and with three or four points
of $R$, it is zero. With exactly one point of $R$ and three other points
$x,y,z$, the sums are $3+d_G(x,y)$, $3+d_G(y,z)$ and $3+d_G(x,z)$.
The largest distance among $x,y,z$ exceeds the middle one by more than
$2$ only for distances $6,3,3$,
which occur precisely for a triangle of $G$. The matching sums are then
$9,6,6$.

It remains to consider quadruples outside $R$. If three of their points lie in
one part, the matching sums differ by at most $2$. For the remaining types,
up to exchanging $A$ and $B$, the table gives the possible matching sums.
\begin{center}
\renewcommand{\arraystretch}{1.15}
\begin{tabular}{c|c|c}
Type & one matching sum & the other two sums lie in\\ \hline
$AABB$ & $10$ & $\{8,10,12\}$\\
$AACC$ & $8$ & $\{6,7,8\}$\\
$AABC$ & $8$ or $9$ & $\{7,8,9,10\}$\\
$ABCC$ & $7$ or $9$ & $\{6,7,8\}$
\end{tabular}
\end{center}
In the first three rows, the largest matching sum exceeds the middle one by at
most $2$. In the last row, a larger gap only occurs for the sums $9,6,6$,
which require the $AB$ edge and all four edges from its endpoints to the two
points of $C$, and hence a triangle of $G$.
\end{proof}

Suppose $1\le\rho<3/2$. Given a repair of $d_G$ into $\cH_{\rho\tau}$,
we use the auxiliary points to find a set of edges whose deletion makes
$G$ triangle-free. We delete at most one edge per changed distance.

\begin{proposition}[Exact preservation of repair distance]\label{lem:triangle-farness}
Let $t(G)$ be the minimum number of edges whose deletion makes $G$
triangle-free. For every $1\le \rho<3/2$,
\[
 \distH(d_G,\cH_{\rho\tau})
 =\distH(d_G,\cH_\tau)
 =\frac{t(G)}{\binom{4m}{2}}.
\]
These equalities remain valid after adding a common constant $M\ge0$ to every distance $d_G(x,y)$ with $x\ne y$.
\end{proposition}
\begin{proof}
Deleting a minimum triangle-deletion set from $G$ changes exactly $t(G)$
entries of $d_G$ and, by \Cref{lem:triangle-metric}, yields a metric in
$\cH_\tau\subseteq\cH_{\rho\tau}$. It remains to show that every repair
$D\in\cH_{\rho\tau}$ changes at least $t(G)$ entries. Let $F$ be the set of
edges of $G$ whose entries change, and for $r\in R$, let
\[
 S_r=\{x\in A\cup B\cup C:D(r,x)\ne d_G(r,x)\}.
\]
Every triangle of $G-F$ meets every $S_r$. Otherwise, all six
distances among the vertices of the triangle and $r$ are unchanged,
and $D$ contains a quadruple of defect
$3\tau/2>\rho\tau$.

We choose $r$ with $|S_r|$ minimal, and delete from $G$ the edges in $F$ and, for
each $x\in S_r$, all edges from $x$ to one of the two other parts. The latter
are at most $m$ edges per point, and they meet every triangle through $x$, so
the resulting graph is triangle-free. Hence
\[
 t(G)\le |F|+m|S_r|
 \le |F|+\sum_{u\in R}|S_u|
 \le |\supp(D-d_G)|,
\]
where the last step uses that no pair counted in $F$ has an endpoint in $R$.
Note that the argument allows arbitrary real-valued repairs. Adding
a common constant to all distances between distinct points preserves metricity and all
defects, so both directions apply verbatim to the shifted metric.
\end{proof}

\begin{proof}[Proof of \Cref{thm:relax-two}]
Testing triangle-freeness of a graph on $m$ vertices with parameter $\alpha$
requires $(1/\alpha)^{\Omega(\log(1/\alpha))}$ queries~\cite{Alon02}, even for
adaptive testers with two-sided error~\cite[Theorems~1 and~4]{AlonShapira},
since induced $K_3$-freeness is triangle-freeness.
To apply \Cref{lem:triangle-farness}, we first need a tripartite graph. Given a graph
$F$ on $m$ vertices, let $G$ be
the tripartite graph on three copies $A,B,C$ of its vertex set in which two
copies in different parts are adjacent if and only if the original vertices
are adjacent in $F$. Then $G$ is triangle-free if and only if $F$ is, and
each query to $G$ costs at most one query to $F$. Moreover, $t(G)\ge t(F)$, because
projecting a triangle-deletion set of $G$ to $F$ gives a triangle-deletion set
of $F$ that is no larger. Indeed, a surviving triangle of $F$ would keep
all its copies in $G$.

If $F$ is $\alpha$-far from triangle-free, that is, $t(F)\ge\alpha m^2$, then
\Cref{lem:triangle-farness} shows that $d_G$ requires at least $\alpha m^2$ changes
to enter $\cH_{\rho\tau}$, so it is $\alpha/8$-far from $\cH_{\rho\tau}$, as
$\binom{4m}{2}<8m^2$. If $F$ is triangle-free, then $d_G\in\cH_\tau$ by
\Cref{lem:triangle-metric}. A tester for our problem with parameter $\alpha/8$
yields a triangle-freeness tester with parameter $\alpha$ using at most
as many queries. All inputs $d_G$ have at most five positive distances and
$\delta(d_G)\le3\tau/2$. Adding a large constant $M$ to all distances
between distinct points preserves metricity, all defects and, by
\Cref{lem:triangle-farness}, the minimum number of entries that must change. It makes the aspect ratio
at most $(M+6\tau)/(M+2\tau)\le1+\kappa$ for any prescribed $\kappa>0$.
\end{proof}

\begin{remark}
The reduction requires $\rho<3/2$, since every metric $d_G$
lies in $\cH_{3\tau/2}$ (\Cref{lem:triangle-metric}). For one-sided nonadaptive testers,
\Cref{prop:small-gap-query} gives a further lower bound for relaxation factors below two.
\end{remark}

\subsection{Query and sample lower bounds for a fixed relaxation factor}\label{sec:positive-lower}

For \Cref{cor:transfer} we adapt the random blocks of~\cite[Section~6.2]{BKW}
for the query bound and the construction of~\cite[Section~6.1]{BKW} for the sample bound.

\begin{proof}[Proof sketch for \Cref{cor:transfer}]
Let $L>2\rho\tau$. For the query bound we use the construction in the proof of
\Cref{cor:tree-sharp} with $n=N\ge1/\eps$ and multiply all distances by $L$.
There are $k=\Theta(1/\eps)$ blocks of $b=\Theta(\eps N)$ points each.
The YES inputs remain ultrametrics. With probability at least $0.99$ a NO input
has at least $\eps N^2$ quadruples sharing no pair, each with matching sums
$4L,2L,2L$. Each has defect $L>\rho\tau$ and requires a separate change,
so the input is $\eps$-far from $\cH_{\rho\tau}$.
The answer distributions agree if the queried pairs form a forest within each
block. The cycle count \eqref{lem:query-cycles} then gives
$\Omega(\eps^{-4/3})$ queries for nonadaptive testers even with two-sided error.

For the sample lower bound, we choose a uniformly random set $B$ of
$\lfloor\theta N\rfloor$ points, where $\theta=C\eps\le1/2$.
Write $x_1,\ldots,x_r$ for the remaining points. We set $d(x_i,y)=(2N+i)L$ for $y\in B$
and all other distances between distinct points to $2NL$. These distances
lie in $[2NL,3NL]$, so the triangle inequality holds. A point of $B$ and three
distinct $x_i,x_j,x_\ell$ give matching sums $(4N+i)L,(4N+j)L,(4N+\ell)L$,
and hence defect at least $L/2>\rho\tau$. For large $N$ there are
$\Omega(\theta N^4)$ such quadruples and each pair is in at most $N^2$
of them. For $C$ sufficiently large this gives $\eps$-farness.
Using the same random choices, we run an adaptive tester on $d$ and on the
ultrametric with all distances between distinct points equal to $2NL$.
The answers agree until a query involves a point of $B$.
For a tester using at most $s$ points this happens with probability at
most $s\theta$, since its queries on the ultrametric are independent of $B$.
The rejection probabilities differ by at least $1/3$, so $s=\Omega(1/\eps)$
even for two-sided testers.
\end{proof}

At $\tau=0$ this proves the bounds of \Cref{thm:ultrametric-lower-bound} for arbitrarily
large $N$ even with two-sided error. The bounds of \Cref{cor:transfer} also hold
for the diameter-normalized $\ell_1$ distance of \Cref{lem:hamming-l1}, including
at $\tau=0$. On a quadruple of defect
$\delta>\rho\tau$, reducing its defect to $\rho\tau$ costs at least
$2(\delta-\rho\tau)$ in total absolute change on its six pairs, by comparing
the largest matching sum with the other two. In the block construction
this costs at least $L$ per selected quadruple. In the second construction,
$i<j\le r/4$ and $\ell\ge3r/4$ give $\Omega(\theta N^4)$ quadruples of defect
at least $rL/4$, a constant fraction of the diameter for large $N$.
The same counts give normalized costs $\Omega(1/k)$ and $\Omega(\theta)$,
respectively, so it suffices to adjust $\eps$ by a constant factor.

\begin{proposition}[A one-sided query lower bound for relaxation factors below two]
\label{prop:small-gap-query}
For $\tau>0$ and $1\le \rho<2$, a nonadaptive one-sided tester
distinguishing $\cH_\tau$ from $\eps$-farness to $\cH_{\rho\tau}$ needs
$\Omega(\eps^{-3/2})$ distance queries for sufficiently small $\eps$ and
arbitrarily large $N$.
\end{proposition}
\begin{proof}
We use the NO distribution on random blocks from the proof of \Cref{cor:transfer}
with $L=2\tau$. With probability at least $0.99$ there are at least $\eps N^2$
quadruples sharing no pair, each of defect $2\tau>\rho\tau$. This gives $\eps$-farness.
We complete the answers to $q$ queries by assigning $4\tau$ to every unqueried pair.
The resulting array is a metric. A defect greater than $\tau$ requires matching sums
$8\tau,4\tau,4\tau$, so the four pairs at distance $2\tau$ must form a cycle of
queried pairs in a single block. In the absence of such a cycle the
completion is in $\cH_\tau$ and one-sidedness forces acceptance.
By \eqref{lem:query-cycles}, the query graph has at most $(2q)^2/8$ four-cycles.
It is independent of the blocks, so each cycle lies in a single block
with probability at most $k(b/N)^4\le k^{-3}$, since $kb\le N$.
By a union bound the rejection probability is at most $q^2/(2k^3)$.
Since the tester rejects every far input with probability at least $2/3$,
we have $0.99\cdot 2/3\le q^2/(2k^3)$ and hence $q=\Omega(k^{3/2})=\Omega(\eps^{-3/2})$.
\end{proof}

In Hamming distance the query and sample lower bounds of \Cref{cor:transfer}
and the query lower bound of \Cref{prop:small-gap-query} hold even for metrics
of aspect ratio at most $1+\kappa$, for any $\kappa>0$. Adding a large enough
constant to all distances between distinct points preserves all defects and
shifts every answer and every completion by that constant.

\clearpage
\pdfbookmark[1]{References}{paper-bibliography}

\par\bigskip
\begin{samepage}
\pdfbookmark[1]{AI Statement}{ai-statement}
\section*{AI Statement}
The authors developed the subspace theorem and its geometric construction, including
the use of the tight span, without AI assistance. The zero-threshold argument began
with the authors' approach based on the Farris transformation. AI tools helped
improve its sampling bounds and streamline the proofs. The development of the sparse tester and its soundness proof
involved AI assistance. The authors also used AI tools to examine arguments and
improve the manuscript. They take responsibility for the mathematical content
and its verification.
\end{samepage}

\end{document}